\documentclass[a4paper,11pt]{article}
\ifdefined\XeTeXversion
  \PassOptionsToPackage{xetex}{hyperref}
\else
  \pdfoutput=1
  \usepackage[utf8]{inputenc}
\fi

\IfFileExists{ancillary.aux}{%
  \usepackage{xr}%
  \externaldocument[other-]{ancillary}%
}{}
\newcommand{\OtherRef}[2]{\ifcsname r@other-#1\endcsname\ref*{other-#1}\else#2\fi}
\newcommand{\OtherEq}[2]{\textup{(\OtherRef{#1}{#2})}}

\usepackage{jheppub}
\usepackage[T1]{fontenc}
\usepackage{lmodern}
\usepackage{booktabs}
\usepackage{microtype}

\renewcommand{\afterTocRuleSpace}{\clearpage}
\hypersetup{pdftitle={Wrapped D3-branes and Pfaffian cohomology in orthogonal Yang-Mills theory},pdfauthor={Zheng Miao, Yuezhang Tang}}

\newcommand{\Pf}{\operatorname{Pf}}
\newcommand{\tr}{\operatorname{tr}}
\newcommand{\Img}{\mathrm{Im}}
\newcommand{\GM}{\mathrm{GM}}
\newcommand{\cX}{\mathcal X}
\newcommand{\bM}{\mathbb M}
\newcommand{\Q}{\mathbb Q}
\newcommand{\C}{\mathbb C}
\newcommand{\so}{\mathfrak{so}}
\newcommand{\Om}{\mathcal O_{24}^{-}}
\newcommand{\sltr}{\mathfrak{sl}_3}

\title{Wrapped D3-branes and Pfaffian cohomology in orthogonal Yang--Mills theory}

\author[a]{Zheng Miao}
\author[b,c]{and Yuezhang Tang}

\affiliation[a]{Department of Physics, Lehigh University,\\16 Memorial Drive East, Bethlehem, PA 18015, USA}
\affiliation[b]{Interdisciplinary Center for Theoretical Study, University of Science and Technology of China,\\Hefei, Anhui 230026, China}
\affiliation[c]{Peng Huanwu Center for Fundamental Theory,\\Hefei, Anhui 230026, China}

\emailAdd{zhm323@lehigh.edu}
\emailAdd{yuezhangtang@ustc.edu.cn}

\abstract{We construct a basis of reflection-odd BPS cohomology in four-dimensional maximally supersymmetric Yang--Mills theory with gauge group $\mathrm{SO}(2N)$. At fixed excitation above a scalar Pfaffian we give a sufficient rank at which deformed Pfaffian coefficients and trace gravitons exhaust the classical cohomology. Including holomorphic derivatives, the Pfaffian modes reproduce the graded spectrum of a D3-brane wrapped on real projective three-space. Cartan restriction separates the basis and all possible perturbative targets. This establishes survival to all orders in the holomorphic twist, with equal simple-factor couplings for $\mathrm{SO}(4)$. The interpretation for physical operators assumes that twisting commutes with quantisation of composite operators. At arbitrary rank we give a second construction in the classical complex. One auxiliary colour vector for the volume tensor and one pair per unit of total angular momentum suffice to represent every odd class. A family of products of three Pfaffians requires exactly three vectors at every rank. In the even sector of $\mathrm{SO}(8)$, coupling two vectors recovers a singlet inaccessible to products of separately closed colour-singlet integrals.}


\preprint{USTC-ICTS/PCFT-26-114}

\begin{document}
\setcounter{tocdepth}{1}
\hypersetup{bookmarksdepth=2}
\maketitle

\section{Introduction}

A bosonic wave and a fermionic wave on a wrapped D3-brane cancel in the superconformal index. Do they combine into a long multiplet, or does each still saturate the Bogomolny--Prasad--Sommerfield (BPS) bound? We construct the operators dual to the pair~\eqref{eq:brane-pair} and show that both survive perturbatively in the holomorphic twist. The same construction gives the reflection-odd spectrum at any fixed excitation above the wrapped brane once the gauge group has sufficiently high rank.

We study $1/16$-BPS operators in four-dimensional $\mathcal N=4$ super Yang--Mills theory with gauge group $\mathrm{SO}(2N)$. The chosen supercharge $Q$ squares to zero on gauge invariants. Its cohomology consists of closed operators modulo $Q$-exact ones. A reflection of one colour direction measures the topological $\mathbb Z_2$ charge of a brane wrapped on $\mathbb{RP}^3\subset\mathbb{RP}^5$~\cite{Witten:1998xy}. Choosing one of the three complex skew scalars, $\phi_1$, fixes the orientation of the ground state
\begin{equation*}
    \Pf\phi_1=\frac{1}{2^N N!} \epsilon_{i_1\ldots i_{2N}}\,\phi_1^{i_1 i_2} \cdots\phi_1^{i_{2N-1}i_{2N}}\,.
\end{equation*}
Here $\epsilon_{1\ldots 2N}=1$. Each index pair is a \emph{slot}, and the denominator accounts for the two orders within each pair and the permutations of the slots. Reflection reverses the volume tensor and preserves traces. A single excited Pfaffian, its products with bulk gravitons and a product of three Pfaffians therefore all have odd parity.

Pfaffian correlators probe the string expansion about the brane~\cite{Aharony:2002nd}, and half- and quarter-BPS counting isolates the sector with one volume tensor~\cite{Lewis-Brown:2018dje}. The giant-graviton expansion~\cite{Imamura:2021ytr,Gaiotto:2021xce,Murthy:2022ien} incorporates the orientifold projection~\cite{Imamura:2016abe,Arai:2019xmp}. Localisation identifies the half-BPS contributions of topologically stable branes~\cite{Eleftheriou:2025lac}. To resolve cancellations at lower supersymmetry we count individual cohomology classes.

We specify the excitation by a window $W=(t_1,t_2,t_3;n_+,n_-)_l$. It fixes the Taylor degrees in three odd and two even coordinates relative to the ground state, and the excess $l$ of the letter count over $N$. Each letter other than $\phi_1$ costs at least one unit of $B=t_2+t_3+n_++n_-$. Fixing $l$ also limits the length of pure traces. For $l\ge0$ and
\begin{equation}
 N\ \ge\ B+\lfloor l/2\rfloor
 \label{eq:main-threshold}
\end{equation}
the classical reflection-odd cohomology in $W$ has the Fock basis~\eqref{eq:fock} of wrapped-brane modes and trace gravitons. It vanishes for odd $l$. All basis classes survive to every perturbative order in the holomorphic twist. At fixed physical charges we apply the bound separately in each contributing window before summing (section~\ref{sec:window}). Rank one is free, and we take equal couplings for the two simple factors of $\mathrm{SO}(4)$ to preserve reflection. The interpretation for physical composite operators assumes that quantisation commutes with twisting~\cite{Li:2026eub}.

In the derivative-free Berenstein--Maldacena--Nastase (BMN) sector~\cite{Berenstein:2002jq,Choi:2023znd}, the baryonic construction of ref.~\cite{Choi:2026faq} led to a rank-independent Pfaffian complex, the trace separation bound $d+r$ and a restriction between neighbouring ranks~\cite[sections~6.2--6.4]{Miao:2026zyl}. That work also exhibited the family $\cX_N$, counted the 180 stable states in its window and established perturbative survival of the family for $N\ge4$~\cite[section~8.5]{Miao:2026zyl}. Here we compute the insertion cohomology with gauginos and arbitrary holomorphic derivatives. Its two mode families match the projected Maxwell multiplet. A single wave replaces one ground slot by a word whose variation can be absorbed by a colour rotation. With several waves the rotation acts on the other insertions as well. Two simultaneous deformation equations supply the compensating terms in a single Pfaffian (sections~\ref{sec:results}--\ref{sec:threshold}).

For example, the pair~\eqref{eq:brane-pair} contributes $y^2z(1-\sqrt{uv/(xyz)})$ to the signed character, with angular fugacities $u,v$ and R-charge fugacities $x,y,z$. Setting $uv=xyz$ erases this contribution~\cite{Fujiwara:2023bdc}. Different transverse flavour spins forbid a direct pairing but leave open mixing with other states. All classes in the two windows~\eqref{eq:pair-windows} survive at every rank. Their dimensions stabilise at $N=4$, with fourteen fermionic and eight bosonic classes (table~\ref{tab:pair}). The first-order vanishing also follows from ref.~\cite[section~8.4]{Miao:2026zyl}.

Li, Liu and Chang showed that perturbative differential images in the multi-trace sector vanish on the Cartan subalgebra~\cite{Li:2026eub}. Multiplying by a scalar Pfaffian reduces the odd sector to this case, since contracting two volume tensors gives a sum of trace products. Ref.~\cite[section~8]{Miao:2026zyl} used this argument at first order and Li extended it to all orders~\cite{QuantumLifts}. At finite rank, ref.~\cite{FiniteOrthogonal} treats the four reflection-odd half-BPS states of scalar charge eleven in $\mathrm{SO}(6)$ and four specified polarised descendants. Here we prove that the same rank bound ensures Cartan injectivity in the initial window and in every possible target. In the former it excludes incoming differentials that could make a class exact. In the latter it removes the obstructions to extending a closed representative (section~\ref{sec:survival}).

The lightest three-Pfaffian product has $l=2N$ and escapes the fixed-excitation limit. For a given prescription for varying rank, a class that continues to higher rank is monotone. A class whose closure relies on a finite-rank identity may be fortuitous. The choice of prescription thus matters for the proposed relation to black hole microstates~\cite{Chang:2024zqi}.

Adapting the determinant construction of Budzik and Gaiotto~\cite{Budzik:2026lky}, we represent a volume tensor by integration over an anticommuting colour vector. We require the integrand to close before finite-colour identities are imposed. Let $H_N^\pm$ denote the two reflection sectors of classical cohomology. Each vector contributes an orientation sign, so closed integrands on $k$ vectors have image $\Img_N^{(k)}\subseteq H_N^{(-1)^k}$. One vector suffices in the stable odd sector by~\eqref{eq:bridge}. At arbitrary rank, fix absolute Taylor multidegree $\Gamma$ and length $L$, and set $p=|\Gamma|-L=J_1+J_2$. We prove
\begin{equation}
 \Img_N^{(2p+\varepsilon)}=H_N^{(-1)^\varepsilon}\,,
 \qquad \varepsilon\in\{0,1\}\,,\qquad N\ge1\,.
 \label{eq:intro-surj}
\end{equation}
Each classical variation splits a letter and lowers $p$ by one. We use the polynomial homotopy of refs.~\cite{LLCbranes,BGtwo} for narrow diagrams. For wider diagrams a determinantal resolution controls the one-sided join homology through the last required correction. One auxiliary pair per step suffices, independently of the scalar charge. The construction proves surjectivity and leaves the kernel undetermined.

Sections~\ref{sec:setting}--\ref{sec:two} determine when fewer vectors suffice. Every odd class at $p=1$ needs only one. At $p=3$ the three-Pfaffian product $F_N$ of~\eqref{eq:FNthree} needs exactly three at every rank. Coupling the vectors also matters. At $\Phi=(3,3,3)$ and $p=1$ in $\mathrm{SO}(8)$, trace gravitons and Pfaffian pairs account for 144 of 145 even classes~\cite[section~7.3]{Miao:2026zyl}. Ref.~\cite[section~7.6]{Miao:2026zyl} excluded contractions in which every volume index meets a letter. We construct a two-vector lift of the remaining $\mathrm{SU}(3)_R$ singlet and show that every such lift contains an antifield-free term with at least two direct contractions between the vectors. Section~\ref{sec:discussion} discusses the physical interpretation of the minimum vector count. The ancillary material gives the finite-rank calculations, the triality and flavour analyses, and further results on weak stability and field-strength powers. References prefixed by S refer to that document.

\section{The wrapped-brane spectrum and its gauge-theory grading}
\label{sec:results}

We match the charges, multiplicities and statistics of the linearised Maxwell multiplet on one wrapped brane to the classical gauge-theory cohomology. The comparison is local to a choice of ground state and leaves the operator inner product undetermined.

In $S^5\subset\C^3$ the section $X=0$ gives $|Y|^2+|Z|^2=1$. The antipodal map $(Y,Z)\sim(-Y,-Z)$ gives $\mathbb{RP}^3$ and acts on fields together with an internal orientifold transformation. Primes denote worldvolume quantities, with spins for rotations of $Y,Z$. Our running example consists of two waves,
\begin{equation}
    D'_+ F'\,,\qquad (D'_+)^2\Lambda'_-\,.
    \label{eq:brane-pair}
\end{equation}
Their spins are $(2,1)$ and $(\tfrac32,\tfrac12)$. Indeed $F'$ has spins $(1,1)$, $\Lambda'_\pm$ have spins $\pm(\tfrac12,-\tfrac12)$ and R-charges $(\tfrac12,\tfrac12,\tfrac12)$, and $D'_\pm$ raise the respective spins by one. Up to spinor phases the Weyl equation identifies the second wave with $D'_+D'_-\Lambda'_+$. The oscillator count implements such relations automatically.

\subsection{Harmonic oscillators on \texorpdfstring{$\mathbb{RP}^3$}{RP3}}
\label{sec:oscillators}

Measure boundary energy $H$, spins $J_1,J_2$ and phase charges $R_x,R_y,R_z$ of $X,Y,Z$ relative to $\Pf\phi_1$, whose only nonzero charges are $H_{\rm abs}=R_{x,\rm abs}=N$. The worldvolume map~\cite[eqs.~(4.23)--(4.26)]{Arai:2019xmp} is
\begin{equation}
    (H',J'_1,J'_2\mid R'_x,R'_y,R'_z)=(H-2R_x,R_y,R_z\mid -R_x,J_1,J_2)\,.
    \label{eq:wrapped-charges}
\end{equation}
This exchanges the role of spins and transverse R-charges while preserving the BPS gap $H-J_1-J_2-R_x-R_y-R_z$. Normalise this operator to $\{Q,Q^\dagger\}$ in radial quantisation. Its expectation in a normalised state $\alpha$ is $\|Q\alpha\|^2+\|Q^\dagger\alpha\|^2$. Zero-gap states are harmonic, and a closed eigenstate of gap $E>0$ equals $Q(Q^\dagger\alpha/E)$. Thus only harmonic oscillators contribute.

Beisert's free Maxwell representation~\cite[section~4.1]{Beisert:2003jj} solves the linearised equations and gauge constraints. Its commuting spinors $s_\pm,v_\pm$ carry angular weights $\pm(\tfrac12,\tfrac12)$ and $\pm(\tfrac12,-\tfrac12)$ under the two rotation $\mathfrak{su}(2)$ factors. The Grassmann variables $\chi_A,\chi_B,\chi_C,\chi_D$ have primed R-charges $(-++),(+-+),(++-),(---)$ in half-units. Write $n_s=n_{s_+}+n_{s_-}$ and similarly for $v,\chi$, with $n_{\chi_I}=0,1$. The physical constraint and energy are
\begin{equation}
    n_s-n_v+n_\chi=2\,,\qquad H'=1+\tfrac12(n_s+n_v)\,.
\end{equation}
Using $J'_1+J'_2=n_{s_+}-n_{s_-}$ and $\sum_i R'_i=n_\chi/2-2n_{\chi_D}$ gives
\begin{equation}
    H'-J'_1-J'_2-R'_x-R'_y-R'_z=2(n_{s_-}+n_{\chi_D})\,.
\end{equation}
Hence $s_-,\chi_D$ are absent. For example $F'=s_+^2$ and $D'_\pm=s_+v_\pm$.

The orientifold phase is $\exp[\pi i(J'_1+J'_2+R'_y+R'_z-S)]$~\cite[eqs.~(63), (68), (69) and (79)]{Fujiwara:2023bdc}. The internal flip $(-1)^S$ acts by negative transposition on Chan--Paton matrices. For one brane only the symmetric line remains, with flip $-1$ and trivial residual $\mathrm O(1)$ action. Invariance therefore requires
\begin{equation}
    J'_1+J'_2+R'_y+R'_z=n_{s_+}+n_{\chi_A}\quad\text{odd}\,.
\end{equation}
Set $a=n_{v_+}$, $b=n_{v_-}$, $n_{\chi_B}=1-\epsilon$ and $n_{\chi_C}=1-\delta$. The physical constraint equates the odd sum above to $\nu=a+b+\epsilon+\delta$. Since $\nu\ge1$, either value of $n_{\chi_A}$ is allowed.

Use a monomial $m=\phi_2^a\phi_3^b\lambda_+^\epsilon\lambda_-^\delta$ in commuting scalars and anticommuting gauginos to label these two states, in order of increasing $n_{\chi_A}$,
\begin{align}
    \beta_m &\ \longleftrightarrow\ s_+^\nu v_+^a v_-^b\chi_B^{1-\epsilon}\chi_C^{1-\delta}\,,\notag\\
    \eta_m &\ \longleftrightarrow\ \nu s_+^{\nu-1}v_+^a v_-^b\chi_A\chi_B^{1-\epsilon}\chi_C^{1-\delta}\,.
    \label{eq:brane-oscillators}
\end{align}
The $2-\epsilon-\delta$ Grassmann factors in $\beta_m$ give it the statistics of $m$, reversed for $\eta_m$. The worldvolume conformal supercharge $\chi_A\partial_{s_+}$ has primed weights $(-\tfrac12,-\tfrac12,-\tfrac12\mid-\tfrac12,\tfrac12,\tfrac12)$. It preserves the gap and phase, maps $\beta_m$ to $\eta_m$ with the displayed factor $\nu$, and kills $\eta_m$. It acts within the harmonic subspace, on which the defining differential vanishes. At $\nu=1$ it removes the last $s_+$, as in the constant scalar harmonic $\eta_{\lambda_+}=\chi_A\chi_C$.

\subsection{From oscillator labels to the index}
\label{sec:characters}

Keep all five weights independent to distinguish states that cancel in the index. In the Taylor grading of the boundary superfield below, $x,y,z$ count the three odd directions and $q,p$ the two even ones. They grade $\phi_1,\phi_2,\phi_3,\lambda_+,\lambda_-$ respectively. Replacing one ground $\phi_1$ by $m$ gives $\beta_m$ weight $y^az^b q^\epsilon p^\delta/x$. Translation in the first odd coordinate (section~\ref{sec:pfaffian-reps}) restores the factor $x$ and reverses statistics to give $\eta_m$.

Each scalar contributes a geometric series, each gaugino a two-term series with a minus sign for occupation. Projecting onto odd total degree in $y,z,q,p$ by antisymmetrising under simultaneous negation gives the signed character of the mode space $\mathfrak b$,
\begin{align}
    i_{\mathfrak b}&=\left(\frac1x-1\right)\left[\frac{(1-q)(1-p)}{(1-y)(1-z)}\right]_{\rm odd}\label{eq:ib-derivation}\\
    &=\left(1-\frac1x\right)\frac{(q+p)(1+yz)-(1+qp)(y+z)}{(1-y^2)(1-z^2)}\,.\label{eq:brane-char}
\end{align}
For the unsigned count let $w$ grade the excess length $\nu-1$ of either insertion. Then
\begin{equation*}
    P_{\mathfrak b}(w)=\frac{x^{-1}+1}{w}
    \left[\frac{(1+wq)(1+wp)}{(1-wy)(1-wz)}\right]_{\rm odd}.
\end{equation*}
Only even nonnegative powers of $w$ occur. Setting $w=1$ and reversing the signs of $x,y,z$ recovers~\eqref{eq:ib-derivation}.

For physical weights use $u^{J_1}v^{J_2}x^{R_x}y^{R_y}z^{R_z}$. By~\eqref{eq:wrapped-charges}, $\chi_B\chi_C$ supplies $1/x$ and $s_+v_\pm$ supply $y,z$. Replacing $\chi_B$ or $\chi_C$ by $s_+$ raises each R-charge by a half and shifts the spins by $\pm(\tfrac12,-\tfrac12)$, respectively. Thus the gaugino weights are
\begin{equation}
q_\lambda=\sqrt{xyz\,u/v}\,,\qquad p_\lambda=\sqrt{xyz\,v/u}\,.
\end{equation}
Replacing $s_+$ by $\chi_A$ multiplies the weight by $x\sqrt{uv/(xyz)}$, so $\beta_m,\eta_m$ have weights
\begin{equation}
\frac{y^az^b q_\lambda^\epsilon p_\lambda^\delta}{x}\,,\qquad \sqrt{\frac{uv}{xyz}}\,y^az^b q_\lambda^\epsilon p_\lambda^\delta\,,
\end{equation}
respectively. In~\eqref{eq:ib-derivation} first project on label length, then substitute $q_\lambda,p_\lambda$ for $q,p$ and $1/x-\sqrt{uv/(xyz)}$ for $1/x-1$. The characters agree on the index locus $uv=xyz$, choosing $q_\lambda=u$, $p_\lambda=v$.

Indeed, after factoring out the ground weight $x^N$ and bulk contribution, the single-brane term of ref.~\cite[eqs.~(67), (76) and (91)]{Fujiwara:2023bdc} is the part odd in $\rho=\pm1$ of
\begin{equation*}
 1-(1-x^{-1})\frac{(1-\rho q)(1-\rho p)}{(1-\rho y)(1-\rho z)}\,,
\end{equation*}
precisely~\eqref{eq:brane-char}. Projection removes the constant label's would-be tachyon $1/x$. The zero modes $y/x,z/x$ rotate the Pfaffian at fixed energy. Around $X=0$ we expand in nonnegative powers of these ratios. Every brane mode raises the transverse degree $B$ of~\eqref{eq:excitation}, so products at fixed $B$ are finite. Including bulk traces requires fixing the excess as well, since $\tr\phi_1^{2a}$ costs no $B$. We never need to sum the zero modes at coincident fugacities.

For any odd-degree scalar monomial $k$ in $\phi_2,\phi_3$, the boson $\beta_{\lambda_+\lambda_-k}$ and fermion $\eta_{\phi_2\phi_3 k}$ contribute to the signed Taylor character
\begin{equation}
    \left(\frac{qp}{x}-yz\right)k(y,z)\,.
    \label{eq:brane-index}
\end{equation}
For $k=\phi_2$ they are $s_+^3v_+$ and $3s_+^2v_+^2v_-\chi_A\chi_B\chi_C$ in~\eqref{eq:brane-oscillators}, the waves~\eqref{eq:brane-pair}. For clarity,~\eqref{eq:wrapped-charges} gives the following boundary (left) and worldvolume (right) charges,
\begin{align*}
    (3,0,0\mid0,2,1)&\ \longleftrightarrow\ (3,2,1\mid0,0,0)\,,\\
    (\tfrac52,\tfrac12,\tfrac12\mid-\tfrac12,\tfrac32,\tfrac12)&\ \longleftrightarrow\ (\tfrac72,\tfrac32,\tfrac12\mid\tfrac12,\tfrac12,\tfrac12)\,.
\end{align*}
Their physical weights $y^2z$ and $y^2z\sqrt{uv/(xyz)}$ coincide on the index locus. Yet under the transverse $\mathrm{SU}(2)$ the scalars form a doublet $V=\langle\phi_2,\phi_3\rangle$, while both gauginos and the translation are singlets. The waves belong to $V$ and $\mathrm{Sym}^3V$, of spins $1/2$ and $3/2$. In general the spins in~\eqref{eq:brane-index} differ by one. This excludes direct equivariant pairing but leaves open mixing with other states.

\subsection{One replacement in the scalar Pfaffian}
\label{sec:pfaffian-reps}

Reflection-odd invariants reduce to contractions with one volume tensor since two such tensors give a determinant of Kronecker deltas. Following the two colour indices of each adjoint letter gives either a matrix word between two volume indices or a closed trace $\tr$ in the defining representation. We start by replacing one ground slot by a word.

Our letters are the independent Taylor coefficients of Chang and Yin's odd adjoint superfield~\cite[section~2]{Chang:2013fba}, with field equations imposed and total derivatives of invariants retained. The commuting coordinates $z^\pm$ record holomorphic derivatives, the odd $\theta_i$ flavour. With $|U|$ the Grassmann parity and $[U,V]_{\rm gr}=UV-(-1)^{|U||V|}VU$, the odd classical derivation obeys~\cite{Li:2026eub}
\begin{equation}
    \{Q_0,\Psi\}=\Psi^2\,,\qquad \Psi=\sum_{k,S}(z^+)^{k_+}(z^-)^{k_-}\theta_S\Psi_{k;S}\,,\qquad \Psi_{0;\emptyset}=0\,.
    \label{eq:Q0}
\end{equation}
Here $k_\pm\ge0$, $\theta_S$ is ordered by increasing index in $S\subseteq\{1,2,3\}$, and Taylor factorials are absorbed into the letters. The constant gauge ghost is omitted. Each variation splits the coordinate monomial into two nonconstant factors, preserving the five Taylor degrees and raising length by one. The graded rule $Q_0(UV)=(Q_0U)V+(-1)^{|U|}U(Q_0V)$ gives $Q_0^2\Psi=\Psi^2\Psi-\Psi\Psi^2=0$ in~\eqref{eq:Q0}.

This splitting is dual to multiplication of coordinate factors in the bracket of $\so(2N)\otimes A$, with $A=\Q[z^+,z^-]\otimes\Lambda(\theta_1,\theta_2,\theta_3)$. We thus obtain the Chevalley--Eilenberg complex relative to the constant gauge algebra, imposing gauge invariance after removing its ghost. We work over $\Q$, extending to $\C$ for representation theory. Gauge invariants are cochains, closed ones cycles, exact ones boundaries. At fixed Taylor degrees the complex is finite since each letter uses positive degree.

The letter $\Psi_{k;S}$ has parity $1+|S|$ modulo two. Suppressing $k=0$, write
\begin{equation}
    \phi_i=\Psi_i\,,\qquad (\psi_1,\psi_2,\psi_3)=(\Psi_{23},-\Psi_{13},\Psi_{12})\,,\qquad f=-\Psi_{123}\,.
\end{equation}
The opposite orders of $\theta_1,\theta_2$ give $Q_0\psi_3=[\phi_1,\phi_2]$. The primitive letters $\phi_i$, $\lambda_+=\Psi_{(1,0);\emptyset}$ and $\lambda_-=\Psi_{(0,1);\emptyset}$ are closed since their coordinates cannot split. For a derivative $\partial_+\phi_i=\Psi_{(1,0);i}$ the splittings give $Q_0(\partial_+\phi_i)=[\lambda_+,\phi_i]$ (signs in appendix~\ref{app:signs}). Setting both $z^\pm$ degrees to zero removes gauginos and derivatives, leaving the BMN direct summand generated by $\phi_i,\psi_i,f$~\cite{Miao:2026zyl,Choi:2023znd}.

Turn $m$ into a matrix word by graded symmetrisation $\mathrm{Sym}$, averaging orderings with a minus sign for each exchange of odd letters. For example $\mathrm{Sym}(\lambda_+\lambda_-)=(\lambda_+\lambda_--\lambda_-\lambda_+)/2$. We also denote the lift by $m$. Only its skew part contributes to a slot. Since $(UV)^T=(-1)^{|U||V|}V^TU^T$, symmetrisation absorbs the exchange signs on reversal. The $\nu$ skew letters supply $(-1)^\nu$, selecting exactly the odd lengths of the orientifold.

The odd derivation $\mathsf T_1$ adjoins index $1$ with the sign of appendix~\ref{app:signs}, vanishing if already present. It preserves skewness and sends $\phi_2,\phi_3$ to $-\psi_3,\psi_2$. On ghost-independent words,
\begin{equation}
    \mathsf T_1\phi_1=0\,,\qquad (\mathsf T_1)^2=0\,,\qquad \{Q_0,\mathsf T_1\}=-\mathrm{ad}\,\phi_1\,.
    \label{eq:translation}
\end{equation}
Translating the omitted ghost gives the commutator $-[\phi_1,\cdot]$, which vanishes on invariants. In the BMN conventions of ref.~\cite{Miao:2026zyl}, $D_i=Q_+^i$ obeys $D_i\phi_j=\epsilon_{ijk}\psi_k$, $D_i\psi_j=\delta_{ij}f$, $D_if=0$ with $\epsilon_{123}=1$. Thus $\mathsf T_1=-D_1$ there and $\mathsf T_1\psi_1=-f$.

For skew $\omega$ write $\Pf(\phi_1^{\times(N-1)},\omega)=[s]\Pf(\phi_1+s\omega)$ with the source $s$ on the left and $|s|=|\omega|$. This coefficient sums over all $N$ insertion positions. At the level of graded spaces set
\begin{equation}
 \begin{aligned}
    \beta_m&\ \longleftrightarrow\ \Pf(\phi_1^{\times(N-1)},m)\,,\\
    \eta_m&\ \longleftrightarrow\ \Pf(\phi_1^{\times(N-1)},\mathsf T_1m)\,.
 \end{aligned}
    \label{eq:first-pfaffians}
\end{equation}
The first insertion is closed. The variation of the second inserts $[m,\phi_1]$ by~\eqref{eq:translation}. This is an infinitesimal colour rotation by $1+\varepsilon m$, $|\varepsilon|=|m|$, with determinant one to first order since $\tr m=0$. Hence the Pfaffian is closed. As $\mathsf T_1\phi_1=0$, translation acts just on the insertion, realising $\chi_A\partial_{s_+}$ on classical single-slot operators. Comparing normalised interacting operators would also require bulk and multiparticle mixing.

For~\eqref{eq:brane-pair} the words are
\begin{equation}
    \mathrm{Sym}(\lambda_+\lambda_-\phi_2)\,,\qquad \mathrm{Sym}\bigl(\phi_2^2\psi_2-2\phi_2\phi_3\psi_3\bigr)\,,
    \label{eq:pair-words}
\end{equation}
where the coefficient $-2$ comes from translating either $\phi_2$ in $\phi_2^2\phi_3$.

To test exactness restrict every letter to commuting or Grassmann multiples of $\mathbb J=\left(\begin{smallmatrix}0&1\\-1&0\end{smallmatrix}\right)$ on each of $N$ colour planes. These Cartan values graded commute, killing every variation. Put $\phi_1=\mathbb J$ on the first $N-1$ planes and support the other letters only on the last, where $\phi_1=0$. With coefficients $y,z,\ell_+,\ell_-,b,c$ for $\phi_2,\phi_3,\lambda_+,\lambda_-,\psi_2,\psi_3$, the Pfaffians give
\begin{equation*}
 -\ell_+\ell_- y\,,\qquad -(y^2b-2yzc)\,,
\end{equation*}
since $\mathbb J^3=-\mathbb J$ and $\Pf\mathbb J=1$. Both are nonzero even at $N=1$. For any $m$ in~\eqref{eq:first-pfaffians}, the same test gives its entry monomial up to sign, and translation replaces one generator by an independent Taylor coefficient. Section~\ref{sec:parity} proves independence of the resulting classes.

For scalars~\cite{Miao:2026zyl}, reflection in any plane forces its monomial $x^iy^az^b$ to have odd degree, with $x$ the $\phi_1$ entry. Dividing by the ground weight $x$ leaves scalar $\beta$ modes at $i=0$ and even monomials including the vacuum at $i\ge1$. Symmetrising over planes gives the twisted sector of ref.~\cite{Arai:2018utu}.

\subsection{The grading at fixed excitation}
\label{sec:window}

Adding a ground slot increases both length $L$ and first Taylor degree by one. To compare ranks fix the degrees relative to $\Pf\phi_1$ and the excess length $l$, defining the window
\begin{equation}
    W=(t_1,t_2,t_3;n_+,n_-)_l\,,\qquad L=N+l\,,\qquad B=t_2+t_3+n_++n_-\,.
    \label{eq:excitation}
\end{equation}
The absolute degrees are $(N+t_1,t_2,t_3;n_+,n_-)$. Only $t_1$ can be negative and $l\ge0$ since the volume requires $N$ slots. Each letter other than $\phi_1$ consumes at least one unit of $B$. Exactly $l-t_1$ letters lack $\theta_1$ since each carries at most one. Hence $0\le l-t_1\le B$, a rank-independent interval for the complex. Summing the parities $1+|S|$ gives $(-1)^F=(-1)^{l+t_1+t_2+t_3}$.

Each $\Psi_{k;S}$ contributes $|S|+k_++k_--1$ to $J_1+J_2$, $k_+-k_-$ to $J_1-J_2$ and $\mathbf{1}_{i\in S}+(1-|S|)/2$ to $R_i$~\cite{Li:2026eub}. Summing and subtracting the ground charges, with $(R_1,R_2,R_3)=(R_x,R_y,R_z)$ and BPS saturation, gives
\begin{align}
    J_1+J_2=2J&=t_1+B-l\,,& J_1-J_2&=n_+-n_-\,,\notag\\
    R_i&=t_i-\tfrac12(t_1+t_2+t_3-l)\,,& H&=2J+\sum_i R_i\,.
    \label{eq:charges-rel}
\end{align}
The absolute charges of ref.~\cite{Miao:2026zyl} are $q_i=N\delta_{i1}+R_i+J=N\delta_{i1}+t_i+\tfrac12(n_++n_-)$. For $\beta_m,\eta_m$ we have $l=\nu-1$, $B=\nu$ and $t_1=-1,0$ respectively, giving $2J=0,1$ as in~\eqref{eq:wrapped-charges}.

Write $Q=\sum_{k\ge0}\hbar^k Q_k$ in the holomorphic twist. The order-$k$ term~\cite[appendix~A.2]{Li:2026eub} acts by
\begin{equation}
    W\longrightarrow W_k=(t_1-k,t_2-k,t_3-k;n_++k,n_-+k)_{l+1-k}\,.
    \label{eq:target-window}
\end{equation}
Thus $B$ is preserved, $2J$ drops by one, each spin drops by a half and each R-charge rises by a half. The weight of $Q$ is $\sqrt{xyz/(uv)}$, explaining the index locus. Both waves~\eqref{eq:pair-words} have $l=2$, $B=3$. From the absolute fermionic BMN degrees $(N,2,1;0,0)$ the third entry allows only $k=1$ among positive orders, targeting the bosonic degrees $(N-1,1,0;1,1)$. This concerns the windows, subject to the flavour selection rule of section~\ref{sec:characters} on individual states.

Two windows at the same rank have identical physical charges precisely when related by
\begin{equation}
 W[s]=(t_1-s,t_2-s,t_3-s;n_++s,n_-+s)_{l-s}.
 \label{eq:fixed-charges}
\end{equation}
Indeed the R-charge differences allow only a common shift of $t_i$, their sum fixes the change of $l$, and the spins fix the changes of $n_\pm$. Nonnegative absolute degrees and excess require
\begin{equation}
 -\min(n_+,n_-)\le s\le\min(l,N+t_1,t_2,t_3).
\end{equation}
Sum the classical cohomologies over admissible windows in this interval. Since $B$ is unchanged, applying~\eqref{eq:main-threshold} at maximal excess suffices for all of them,
\begin{equation}
 N\ge B+\left\lfloor\frac{l+\min(n_+,n_-)}2\right\rfloor .
\end{equation}
Section~\ref{sec:survival} gives the same count for the associated graded of perturbative cohomology in this range. Corrected operators need not respect a chosen splitting.

For example, at $J_1=J_2=1$, $(R_x,R_y,R_z)=(-1,1,1)$ and $N\ge5$,~\eqref{eq:fock} gives
\begin{equation}
\begin{array}{c|ccc}
W[s] &(0,2,2;0,0)_2&(-1,1,1;1,1)_1&(-2,0,0;2,2)_0\\ \hline
\dim H^-_{Q_0} &21&0&1
\end{array}
\end{equation}
for a physical multiplicity of 22. Examples in the outer windows are $\eta_{\phi_2}\eta_{\phi_3}\tr(\phi_2\phi_3)$ and $\beta_{\lambda_+}\beta_{\lambda_-}\eta_{\lambda_+}\eta_{\lambda_-}$. Simultaneous insertions into one Pfaffian require compensating the action of~\eqref{eq:translation} on the other excited slots.

\section{Excitations of a single Pfaffian}
\label{sec:covering}

Multiplying two operators~\eqref{eq:first-pfaffians} gives even reflection parity. Several waves on one brane instead occupy slots of a single Pfaffian. We extend the covering of ref.~\cite[sections~6.1--6.3]{Miao:2026zyl} to all Taylor letters. Filtering by the number of excited slots isolates the independent modes. Deforming the matrix in the Pfaffian then supplies the lower-slot corrections required for closure.

\subsection{The covering and its slot filtration}
\label{sec:slot-filtration}

Let $\mathcal A$ be spanned by expressions
\begin{equation}
a=(\omega_1,\ldots,\omega_k;M),
\end{equation}
where each marked slot $\omega_s$ is a nonempty word in the letters of~\eqref{eq:Q0}, excluding the singleton $\phi_1$. The product $M$ of traces of nonempty words can be $1$. Exchanging two slots permutes two index pairs of the volume tensor evenly, leaving only the Grassmann sign $(-1)^{|\omega_i||\omega_j|}$. Identical odd slots thus give zero.

At rank $N$ fill the remaining slots with $\phi_1$. Write $\phi_1^{\times j}$ for $j$ separate slots, $\phi_1^j$ for a matrix power. With colour indices contracted by the orthogonal metric in the indicated order, put
\begin{equation*}
 \epsilon(\omega_1,\ldots,\omega_N)=
 \epsilon_{i_1j_1\cdots i_Nj_N}
 (\omega_1)^{i_1j_1}\cdots(\omega_N)^{i_Nj_N}\,.
\end{equation*}
Evaluate $M$ on $2N\times 2N$ matrices as $M_N$ and define
\begin{equation}
    \mathcal E_N(a)=\frac{\epsilon(\omega_1,\ldots,\omega_k,\phi_1^{\times(N-k)})}{(N-k)!}\,M_N\,,
    \label{eq:rank-evaluation}
\end{equation}
setting $\mathcal E_N=0$ for $k>N$. Dividing out permutations of ground slots gives the normalisation of $X_N(a)$ in ref.~\cite{Miao:2026zyl}. Thus $2^{-N}\mathcal E_N$ gives $\Pf\phi_1$ for the empty expression and $[s]\Pf(\phi_1+s\omega)$ for $(\omega;1)$.

For $\omega=w_1\cdots w_\ell$, transposition negates each letter and reverses the word with a Koszul sign,
\begin{equation}
    \omega^T=(-1)^\ell s_{\rm rev}(\omega)\,\mathrm{rev}\,\omega\,,\qquad s_{\rm rev}(\omega)=(-1)^{\sum_{i<j}|w_i||w_j|}\,.
\end{equation}
Here $\mathrm{rev}\,\omega=w_\ell\cdots w_1$. Transposition preserves the trace and the slot retains only its skew part, giving
\begin{align}
    \tr\omega&=(-1)^\ell s_{\rm rev}(\omega)\tr(\mathrm{rev}\,\omega)\,,\label{eq:reflection}\\
    \bar\omega&=\tfrac12\bigl(\omega-(-1)^\ell s_{\rm rev}(\omega)\,\mathrm{rev}\,\omega\bigr)\,.\label{eq:slot-projector}
\end{align}

To expose further relations, divide by the ground Pfaffian. Following the baryonic construction of ref.~\cite{Choi:2026faq}, introduce the even skew inverse $v=\phi_1^{-1}$, called $u$ in ref.~\cite{Miao:2026zyl} and unrelated to the angular fugacity of section~\ref{sec:results}. Let $\mathcal C$ be the graded commutative algebra of formal traces in the letters and $v$, modulo graded cyclicity $\tr(AB)=(-1)^{|A||B|}\tr(BA)$, reflection~\eqref{eq:reflection} and cancellation $v\phi_1=\phi_1v=1$ inside traces. Assigning $v$ length and first Taylor degree $-1$, with other degrees zero, gives $v\omega$ the relative grading of one replacement.

For an even skew perturbation $X$, put
\begin{equation}
    Z(X)=\exp\bigl(\tfrac12\tr\log(1+vX)\bigr)\,.
    \label{eq:formal-Z}
\end{equation}
This is the formal square root of $\det(1+vX)$ with constant term one, hence $\Pf(\phi_1+X)/\Pf\phi_1$ for invertible $\phi_1$. Polarise by attaching to each $\bar\omega_i$ a distinct source of matching parity. Move all sources to the left in slot order. For $h$ odd slots multiply the multilinear coefficient by $(-1)^{h(h-1)/2}$ (appendix~\ref{app:tc}), then multiply by $M$ on the right. This defines $\iota\colon\mathcal A\to\mathcal C$,
\begin{equation}
    \iota(a)=\sum_{\pi\in S_k}\kappa(\pi)\left[\prod_{(c_1\cdots c_m)\in\pi}\frac{(-1)^{m+1}}2\,\tr\bigl(v\bar\omega_{c_1}\cdots v\bar\omega_{c_m}\bigr)\right] M\,.
    \label{eq:iota}
\end{equation}
Each length-$m$ cycle contributes a term from $(-1)^{m+1}\tr((vX)^m)/(2m)$ in the exponent of~\eqref{eq:formal-Z}. Its $m$ origins cancel $1/m$, and permuting cycles cancels the exponential's factorial. The Koszul sign $\kappa(\pi)$ reorders slots to cycle order. Changing a cycle origin or exchanging cycles changes the trace product by the same sign.

For example, two even skew words give
\begin{equation*}
 \iota(U,V;1)=\tfrac14\tr(vU)\tr(vV)-\tfrac12\tr(vU vV)\,,
\end{equation*}
whereas $\iota(\phi_1^3;1)=\tfrac12\tr\phi_1^2$ needs no marked slot at all. Comparing coefficients in the Pfaffian ratio yields
\begin{equation}
    \mathcal E_N(a)=2^N\Pf(\phi_1)\,\mathrm{ev}_N\bigl(\iota(a)\bigr)\,,
    \label{eq:tc-a}
\end{equation}
where $\mathrm{ev}_N$ substitutes $v=\phi_1^{-1}$. The polynomial left side extends the product across singular $\phi_1$.

Write $\delta$ for $Q_0$ on formal words. It respects transposition and annihilates $\phi_1,v$, so it commutes with $\iota$. The \emph{covering complex} $\mathcal A/\ker\iota$ thus removes the universal relations. They hold at every rank under~\eqref{eq:rank-evaluation} by~\eqref{eq:tc-a}, and evaluation in each window is faithful at sufficiently high rank by appendix~\ref{app:tc}.

Let $F_k$ consist of classes admitting representatives with at most $k$ marked slots, with $F_{-1}=0$. At fixed relative Taylor degrees, splitting a letter raises cochain degree $l$ by one and preserves $F_k$. For nonzero slot projections,
\begin{equation}
    l=\sum_{s=1}^k\bigl(\ell(\omega_s)-1\bigr)+\ell(M)\,,\qquad k\le B+\lfloor l/2\rfloor\,,
\end{equation}
where $\ell$ counts letters. Indeed at most $B$ slots involve letters other than $\phi_1$. Each remaining marked slot is an odd power $\phi_1^j$ with $j\ge3$, costing at least two units of excess. Since $l\le t_1+B$, the filtration is finite. There are at most $k+l$ letters outside the ground slots and finitely many allowed species.

A ground letter at either end of a word lowers the slot count in the quotient. To see this for $\phi_1 w$ with $w$ nonempty, put $Y=sw$ and $X=\sum_i s_i\bar\omega_i$ for the other slots, using square-zero sources of matching parities. Write $D Z(X)[H]=[u]Z(X+uH)$ for commuting $u$. Differentiating the logarithm and using cyclicity gives
\begin{equation*}
 D Z(X)[H]=\tfrac12 Z(X)\tr(RH)\,,\qquad R=(1+vX)^{-1}v=(\phi_1+X)^{-1}\,.
\end{equation*}
For $H=s\overline{\phi_1w}$, $2H=\phi_1Y+Y^T\phi_1$. Substituting $R\phi_1=1-RX$ and $\phi_1R=1-XR$ and using $\tr Y^T=\tr Y$ gives the slot identity~\cite{Miao:2026zyl}
\begin{equation}
    D Z(X)[s\overline{\phi_1 w}]=\tfrac12\tr(Y)Z(X)-D Z(X)\bigl[(Y^TX+XY)/2\bigr]\,.
\end{equation}
In the multilinear coefficient the first term closes $w$ into a trace, the second joins it to another slot since $(XY+Y^TX)/2$ is the skew part of $XY$. Restoring source order fixes the signs. Both terms lose one slot, and transposition handles a final $\phi_1$.

To prove independence in $F_k/F_{k-1}$, reduce traces cyclically. Each gap between letters other than $\phi_1,v$ retains only a net power of $\phi_1$, possibly negative. A pure trace reduces to one power, with exponent zero giving the formal $\tr 1$. Cancellation shortens the word and the two reductions of $\phi_1v\phi_1$ or $v\phi_1v$ agree~\cite{Bergman:1978}. Thus reduction is unique up to cyclic shifts and preserves reversal and rotation signs since the cancelled letters are even.

Without $\phi_1$ endpoints every $v$ in~\eqref{eq:iota} survives. Select products with $k$ traces containing one $v$ each and no other $v$. Only the identity permutation contributes. Since $\tr(v\bar\omega)=\tr(v\omega)$ by~\eqref{eq:reflection}, we get
\begin{equation}
    2^{-k}\tr(v\omega_1)\cdots\tr(v\omega_k) M\,.
\end{equation}
Rotating the unique $v$ to the front of each trace recovers its slot. Reversal gives $(-1)^{\ell(\omega)+1}s_{\rm rev}(\omega)$, precisely the slot relation~\eqref{eq:slot-projector}, including words forced to vanish. The remaining traces recover $M$. This separates the graded symmetric products modulo those symmetries, since $F_{k-1}$ supplies fewer than $k$ inverses.

Let $S$ consist of antisymmetric open words with two free colour indices modulo projections of words beginning or ending in $\phi_1$. Let $\mathcal T$ consist of single traces of nonempty words in the original letters. In the associated graded space $\mathrm{gr}=\bigoplus_k F_k/F_{k-1}$, splittings producing $\phi_1$ endpoints vanish. The rest act on one word or trace at a time. Thus, with graded symmetric powers,
\begin{align}
    \mathrm{gr}\,(\mathcal A/\ker\iota)&=\mathrm{Sym}(S)\otimes\mathrm{Sym}(\mathcal T)\,,\\
    E_1^{\rm slot}&=\mathrm{Sym}\bigl(H(S)\bigr)\otimes\mathrm{Sym}(\mathcal G_{\rm tr})\,,\qquad \mathcal G_{\rm tr}=H(\mathcal T)\,.\label{eq:E1}
\end{align}
The $k$th summand uses $\mathrm{Sym}^k(S)$ graded relative to the removed ground slots. Taking cohomology factor by factor gives the second line since over $\Q$ graded symmetrisation is a projection commuting with the differential. The trace factor counts stable gravitons constructed in section~\ref{sec:faithful}.

On this first page a $k$-slot cycle varies into $F_{k-1}$. Higher differentials test whether corrections cancel its variation at successively lower slot counts. Section~\ref{sec:mc} constructs these corrections explicitly.

\subsection{The two modes of an odd-length word}
\label{sec:translated}

The slot quotient creates new cycles. For example, $Q_0(\mathsf T_1\phi_2)=[\phi_2,\phi_1]$ vanishes there since both terms have a ground endpoint. To classify such cycles start with the tensor algebra $\Omega$ of unrestricted words, including the empty word $1$. Its splitting differential~\eqref{eq:Q0} is the cobar differential of the graded dual of $A$. For example, $Q_0\Psi_{12}=[\phi_1,\phi_2]$ and $Q_0\Psi_{(2,0);\emptyset}=\lambda_+^2$. Koszul duality gives the projection
\begin{equation}
    \pi_K\colon\Omega\longrightarrow H(\Omega)=A^!=\Q[\phi_1,\phi_2,\phi_3]\otimes\Lambda(\lambda_+,\lambda_-)\,.
    \label{eq:Ashriek}
\end{equation}
It retains the primitives as graded commuting generators and kills higher Taylor coefficients. Appendix~\ref{app:signs} proves that $\pi_K$ induces a cohomology isomorphism.

Remove the two endpoint subcomplexes $I=\phi_1\Omega$ and $I'=\Omega\phi_1$ by quotienting by their sum. Interior occurrences of $\phi_1$ remain. Stripping an endpoint identifies each subcomplex with $\Omega$ up to a degree shift since $Q_0\phi_1=0$. Words with both endpoints prescribed give
\begin{equation}
    I\cap I'=\Q\phi_1\oplus\phi_1\Omega\phi_1\,.
\end{equation}
In the exact sequence $0\to I\cap I'\to I\oplus I'\to I+I'\to0$ the maps are signed inclusion $c\mapsto(c,-c)$ and addition. On cohomology, stripping the endpoints maps the singleton to $(1,-1)$ and $\phi_1 w\phi_1$ to $(\phi_1\pi_K(w),-\phi_1\pi_K(w))$. These images are independent on a basis because $\phi_1$ is a polynomial variable. Hence
\begin{equation*}
 H(I+I')\simeq\frac{A^!\oplus A^!}
 {\{(c,-c)\mid c\in\Q\cdot1\oplus\phi_1 A^!\}}\,.
\end{equation*}
Restoring the endpoints, the inclusion into $\Omega$ induces $j\colon(a,b)\mapsto\phi_1(a+b)$. Its kernel consists of opposite pairs modulo the displayed relations, so
\begin{equation}
    \operatorname{coker}j=\mathcal B:=A^!/\phi_1A^!\,,\qquad
    \ker j\simeq\mathcal B/\Q\cdot1\,.
\end{equation}

The connecting map for $0\to I+I'\to\Omega\to\Omega/(I+I')\to0$ sends a quotient cycle $w$ to $[Q_0w]\in\ker j$. Its kernel consists of cycles already closed in $\Omega$ up to endpoint terms, giving $\operatorname{coker}j$. These are represented by symmetrised primitive words $m$ without $\phi_1$. The second family lifts $\ker j$ explicitly by~\eqref{eq:translation},
\begin{equation}
    Q_0(\mathsf T_1m)=m\phi_1-\phi_1m\,,
\end{equation}
realising the pair $(-m,m)$. In length $d\ge1$ we thus have
\begin{equation*}
 0\longrightarrow\mathcal B_d
 \longrightarrow H^d\bigl(\Omega/(I+I')\bigr)
 \longrightarrow \Pi\mathcal B_d\langle\theta_1\rangle
 \longrightarrow0 .
\end{equation*}
Indeed the connecting map raises length to $d+1$, then stripping the endpoint returns it to $d$. Translation splits the sequence, reversing parity ($\Pi$) and adding one $\theta_1$ degree. At $d=0$ only the empty word survives.

Finally both $m$ of length $\nu$ and its translation have transpose eigenvalue $(-1)^\nu$ by graded symmetrisation and compatibility of translation with transpose. Projection to eigenvalue $-1$ commutes with $Q_0$, giving
\begin{equation}
    H(S)=\mathcal B_{\rm odd}\oplus\eta\,\mathcal B_{\rm odd}=\mathfrak b\,.
    \label{eq:HS}
\end{equation}
Here $\mathrm{odd}$ refers to length and $\eta$ records the parity and degree shifts. Subtracting the removed ground letter now gives $\beta_m,\eta_m$ of~\eqref{eq:brane-oscillators} at $l=\nu-1$, with charges~\eqref{eq:charges-rel}. Starting with $A=\Lambda(\theta_1,\theta_2,\theta_3)$ removes the gauginos for the BMN count~\cite{Miao:2026zyl}.

The independent trace computation of section~\ref{sec:trace-char} gives only even lengths for $\mathcal G_{\rm tr}$. Both slot families in~\eqref{eq:HS} have even excess, so~\eqref{eq:E1} is supported at even $l$. Every differential raises $l$ by one. Thus the sequence collapses and finiteness gives the associated graded cohomology. To evaluate at finite rank or on the Cartan we still need closed representatives.

\subsection{A closed Pfaffian for an arbitrary product of modes}
\label{sec:mc}

Each translated insertion rotates the other slots as well as the ground scalar. Encode all insertions in an even skew matrix $\bM$ and the common rotation in an odd skew matrix $\xi$, with formal sources $t,\tau$ for the $\beta,\eta$ modes. We require
\begin{align}
    Q_0\xi&=\xi^2\,,\label{eq:MC}\\
    Q_0\bM&=[\xi,\bM]\,,\qquad \bM\big|_{t=\tau=0}=\phi_1\,.
\end{align}
The second equation says $\bM$ is closed under $Q_\xi=Q_0-\mathrm{ad}\,\xi$, using graded commutators. Since $[\xi,[\xi,w]]=[\xi^2,w]$, the graded product rule gives $Q_\xi^2w=-[Q_0\xi-\xi^2,w]$. The Maurer--Cartan equation~\eqref{eq:MC} ensures nilpotence.

For two $\eta$ modes labelled by $\phi_2,\phi_3$, place the odd sources on the left. The linear part of $\xi$ squares to $\tau_1\tau_2[\phi_2,\phi_3]=\tau_1\tau_2 Q_0\Psi_{23}$, suggesting
\begin{align}
    \xi&=\tau_1\phi_2+\tau_2\phi_3+\tau_1\tau_2\Psi_{23}\,,\notag\\
    \bM&=\phi_1+\tau_1\Psi_{12}+\tau_2\Psi_{13}+\tau_1\tau_2\Psi_{123}\,.
    \label{eq:example}
\end{align}
Passing $Q_0$ through $\tau_1$ gives $Q_0(\tau_1\Psi_{12})=[\tau_1\phi_2,\phi_1]$. At quadratic order, splitting $\theta_1\theta_2\theta_3$ gives $Q_0\Psi_{123}=[\Psi_{23},\phi_1]+[\phi_2,\Psi_{13}]-[\phi_3,\Psi_{12}]$, as required. Thus
\begin{equation*}
 [\tau_1\tau_2]\Pf\bM
 =2^{-N}\bigl(\mathcal E_N(\Psi_{123};1)
       -\mathcal E_N(\Psi_{12},\Psi_{13};1)\bigr)\,.
\end{equation*}
The relative minus sign comes from moving $\tau_2$ past $\Psi_{12}$. The single field-strength slot $\Psi_{123}=-f$ corrects the rotation of the other excited slot.

For $\beta_{\phi_2}$ and $\eta_{\phi_3}$ take even $t$, odd $\tau$ and
\begin{equation}
 \xi=\tau\phi_3,\qquad
 \bM=\phi_1+t\phi_2-\tau\psi_2+t\tau\psi_1 .
 \label{eq:mixed-deformation}
\end{equation}
Here $Q_0(t\tau\psi_1)=t\tau[\phi_3,\phi_2]$ rotates $t\phi_2$. The correction has the pair's relative degrees $(-1,1,1;0,0)_0$.

We can lift all the slots simultaneously. Given any graded monomial of slot classes in~\eqref{eq:E1}, we construct a closed Pfaffian coefficient with that leading term before choosing a rank.

Give each of $\mu$ modes $\beta_{m_i}$ and $s$ modes $\eta_{n_j}$ its own source, including repeated bosonic modes. Both $Q_0$ and $\mathsf T_1$ annihilate the graded commutative source ring
\begin{equation}
    R=\Q[t_i,\tau_j]/(t_i^2,\tau_j^2)\,,\qquad
    |t_i|=|m_i|\,,\qquad |\tau_j|=|n_j|+1\pmod 2\,.
\end{equation}
The $t_i$ are independent of the Taylor degrees of~\eqref{eq:excitation}. The ideal $\mathfrak m=(t_i,\tau_j)$ satisfies $\mathfrak m^{\mu+s+1}=0$, so induction on source degree terminates.

The differential and graded bracket preserve the antisymmetric words $L_{\rm a}$. The projection~\eqref{eq:Ashriek} restricts to
\begin{equation}
    \pi_K\colon L_{\rm a}\longrightarrow (A^!)_{\rm odd}\,.
\end{equation}
The target has zero differential and bracket. Symmetrising odd-length monomials proves surjectivity. Since transpose projection commutes with $Q_0$, the map induces a cohomology isomorphism. Its kernel $K$ is therefore acyclic. Every closed error in $K$ can be cancelled without changing the prescribed primitive image.

Start with $\xi=\sum_j\tau_j n_j$ using symmetrised primitive lifts. Its error $o=Q_0\xi-\xi^2$ starts in degree two and satisfies
\begin{equation}
    Q_0o=-[o,\xi]\,,\qquad \pi_K(o)=0\,.
\end{equation}
Indeed the cubic terms cancel by associativity, and $\pi_K(\xi)$ is odd in a graded commutative algebra. If $o$ starts in degree $k$, then $[o,\xi]$ starts at least one degree higher. Thus the degree-$k$ error is closed in $K\otimes(\mathfrak m^k/\mathfrak m^{k+1})$. Subtracting an odd preimage from $\xi$ cancels it, changing $\xi^2$ only from degree $k+1$. Iteration solves~\eqref{eq:MC} using only $\tau$ sources.

For the part of $\bM$ involving only $\tau$ use~\eqref{eq:translation} to obtain
\begin{equation}
    Q_0(\mathsf T_1\xi)=-[\phi_1,\xi]-\mathsf T_1(\xi^2)=[\xi,\phi_1+\mathsf T_1\xi]\,.
\end{equation}
Thus $\bM_{\rm gr}=\phi_1+\mathsf T_1\xi$ is $Q_\xi$-closed. Its projection is $\phi_1$ since translation produces higher letters. Passing $\mathsf T_1$ through the source gives the linear coefficient $h_j=[\tau_j]\bM_{\rm gr}$ and its variation,
\begin{equation}
    h_j=(-1)^{|\tau_j|}\mathsf T_1n_j\,,\qquad Q_0h_j=(-1)^{|\tau_j|}[n_j,\phi_1]\,.
    \label{eq:hj}
\end{equation}
Now start with $\bM=\bM_{\rm gr}+\sum_i t_i m_i$. Its error $Q_\xi\bM$ starts in degree two since $Q_0m_i=0$. It lies in $K$ since the projected differential and bracket vanish. By nilpotence the error is $Q_\xi$-closed, hence $Q_0$-closed at its lowest degree as commuting with $\xi$ raises degree. Subtract an even preimage in $K$ and repeat.

Choose preimages at fixed Taylor degrees and one letter shorter than the error. At fixed $\xi$ the equation for $\bM$ is linear, so we can retain linearity in $t$. For a nonempty source set $I$ with seed lengths $\nu_a$, each nonzero slot coefficient satisfies
\begin{equation*}
 \ell_I=1+\sum_{a\in I}(\nu_a-1)\,,\qquad
 \deg_{\theta_1}(\bM_I)=1-\#\{t_i\in I\}\,.
\end{equation*}
Indeed each join adds lengths before taking a preimage. The first Taylor degree is zero in $\xi$ and the $t$ terms, one after translation in the pure $\tau$ terms of $\bM$. Transverse degrees add. Thus every partition of the sources has the original window, with positive $B$ in each nonempty block. Preimages require only finite rational linear algebra and stay in the BMN alphabet for BMN seeds.

For an odd constant $\varepsilon$, $1+\varepsilon\xi$ is even orthogonal to first order, with determinant $1+\varepsilon\tr\xi=1$. Hence
\begin{align}
    \Pf\bigl(\bM+\varepsilon[\xi,\bM]\bigr)
    &=\Pf\bigl((1+\varepsilon\xi)\bM(1+\varepsilon\xi)^T\bigr)\notag\\
    &=\det(1+\varepsilon\xi)\Pf\bM=\Pf\bM\,.
\end{align}
The coefficient of $\varepsilon$ on the left is $Q_0\Pf\bM$, proving closure even for singular $\phi_1$. In the covering put $X=\bM-\phi_1$. The inverse exists formally and graded cyclicity gives
\begin{equation*}
 \delta Z(X)=\tfrac12 Z(X)\tr\bigl(\bM^{-1}[\xi,\bM]\bigr)=0\,,
\end{equation*}
proving closure modulo $\ker\iota$ before evaluation.

In $2^N[\prod_i t_i\prod_j\tau_j]\Pf\bM$ each partition gives $\mathcal E_N$ with one slot per block, up to the Koszul sign of moving sources to the left. Only the singleton partition uses $\mu+s$ slots, giving on~\eqref{eq:E1}
\begin{equation}
    \beta_{m_1}\cdots\beta_{m_\mu}\eta_{n_1}\cdots\eta_{n_s}
\end{equation}
up to the sign fixed by~\eqref{eq:hj} and source order. Polarisation accommodates repeated even modes. For identical odd modes choose the same linear preimage rule for every ordering. Exchanging their sources then preserves the Pfaffian and negates the extracted monomial, forcing its coefficient to vanish. Other homogeneous preimage choices can affect lower slots only.

Multiplying by closed trace representatives now lifts every first-page basis element. Matching a cycle's highest-slot class and subtracting the corresponding lifts and a boundary reduces its slot count, proving spanning by descent to $F_{-1}=0$. Independence follows from the distinct surviving leading classes. At ranks where the covering is faithful the reflection-odd classical cohomology is therefore
\begin{equation}
    H^-_{\mathrm{SO}(2N)}(W)\simeq\bigl[\mathrm{Sym}(\mathcal G_{\rm tr})\otimes\mathrm{Sym}(\mathfrak b)\bigr]_W\,.
    \label{eq:fock}
\end{equation}
The graded vector-space identification~\eqref{eq:fock} reads the brane and graviton occupations from leading slots and traces. Lower slots ensure closure. Each scalar replacement by a symmetrised odd word in $\phi_2,\phi_3$ gives one $\beta$ mode~\cite{Miao:2026zyl}, and the fermionic family $\cX_N$ of section~\ref{sec:XN} has two leading modes. At smaller ranks the same coefficients remain closed but can lose independence.

\section{The rank at fixed excitation}
\label{sec:threshold}

The coefficients constructed in section~\ref{sec:covering} are closed at every rank. At small $N$, extra colour identities can make them dependent or create additional cycles. We determine a sufficient number of colour planes for the full spectrum in a relative window $W$, taking $N\ge1$.

When $l\ge0$ and $N\ge B+\lfloor l/2\rfloor$, evaluation identifies covering cohomology in $W$ with reflection-odd cohomology at rank $N$. Thus~\eqref{eq:fock} gives a basis, empty at odd $l$. We extend the BMN trace separation criterion $d+r$ and restriction map~\cite[sections~6.2--6.3 and appendix~C]{Miao:2026zyl} to all Taylor coefficients. The former can lower the required rank, while the charge bound also controls perturbative targets in section~\ref{sec:survival}.

\subsection{Independence of trace monomials and the covering bound}
\label{sec:threshold:covering}

The formal expressions $\mathcal A_W$ span the reflection-odd cochains on evaluation since one volume tensor and traces suffice. We need injectivity on the covering cochains in $W$ and on their variations. Indeed the latter ensures every cycle lifts to a cycle. If $\mathcal E_N(a)$ is a boundary, surjectivity one degree earlier writes it as $Q_0\mathcal E_N(b)$. Injectivity in $W$ then gives $a=\delta b$ in the covering. No injectivity test in the preceding degree or on the full target is needed.

By~\eqref{eq:tc-a} use the union of the supports of $\iota(\mathcal A_W)$ and $\iota(\delta\mathcal A_W)$ in the reduced trace basis of section~\ref{sec:slot-filtration}. A trace of a power of $\phi_1$ is \emph{pure}, all others are \emph{mixed}. Define $d$ as the maximal number of occurrences of letters other than $\phi_1,v$ in any one monomial, counting repetitions across all factors and taking zero for empty support. Let $r$ count the distinct nonzero pure exponents anywhere in the union. Thus $(\tr\phi_1^2)^3$ uses one exponent but $\tr\phi_1^2\tr\phi_1^4$ uses two. Faithfulness holds for
\begin{equation}
    N\ge N_{\rm cov}(W)\,,\qquad N_{\rm cov}(W)=d+r\,.
    \label{eq:MTbound}
\end{equation}
To see the roles of $d,r$, polarise repeated letters and put only $\phi_1$ in skew diagonal blocks with independent parameters. In $\tr(\phi_1^a U\phi_1^b V)$ a labelled matrix entry of $U$ connects two planes and one of $V$ returns. The two eigenvalue powers recover $a,b\in\mathbb Z$ up to reversal. In general use a distinct plane for each gap, including exponent zero. There are at most $d$ gaps in a product, irrespective of the powers. The pure traces are power sums, algebraically independent over the used eigenvalues given $r$ additional planes. Their products therefore separate first. Appendix~\ref{app:tc} proves this criterion, including short cycles and odd signs. It gives~\eqref{eq:MTbound}, called $N_0$ in ref.~\cite{Miao:2026zyl}.

Each letter counted by $d$ costs at least one unit of $B$, so $d\le B$. A pure factor $\tr\phi_1^m$ in $M$ contributes $m$ units of excess. A pure cycle in~\eqref{eq:iota} instead uses slots $\phi_1^{j_s}$ with $j_s$ odd and at least three. One inverse per slot leaves $m=\sum_s(j_s-1)$, again the excess. Thus $0<m\le l$ and $m$ is even by transposition.

The same estimate holds for variations despite their excess $l+1$. Indeed $\iota\delta=\delta\iota$, and $\delta$ kills pure traces while preserving the positive $B$ of each mixed trace on which it acts. Hence variations introduce no new pure exponent. We obtain $r\le\lfloor l/2\rfloor$ and
\begin{equation}
    N_{\rm cov}(W)=d+r\le B+\lfloor l/2\rfloor\,.
\end{equation}
For the waves~\eqref{eq:pair-words}, $B=3$ and $l=2$, so three planes suffice for the mixed letters and a fourth for $\tr\phi_1^2$.

For comparison, restriction in section~\ref{sec:threshold:restrict} and branching in appendix~\ref{app:branching} give stability of the whole cochain space at excess $k$ from $N=B+\lfloor k/2\rfloor$. The target at $k=l+1$ is empty if its length exceeds the total Taylor degree $N+t_1+B$. Including that degree when needed gives
\begin{equation}
    N_{\rm res}(W)=
    \begin{cases}
    B+\lfloor(l+1)/2\rfloor\,,& l+1\le t_1+B\,,\\
    B+\lfloor l/2\rfloor\,,& l+1>t_1+B\,.
    \end{cases}
    \label{eq:N0}
\end{equation}
In particular,
\begin{equation}
    N_{\rm cov}(W)=d+r\le B+\lfloor l/2\rfloor\le N_{\rm res}(W)\,.
\end{equation}
For a nonempty BMN window $n_+=n_-=0$, this reduces to $N_{\rm res}=t_2+t_3+\lfloor\min(l+1,t_1+t_2+t_3)/2\rfloor$. At relative degrees $(-1,3,3)$ and $2J=1$,~\eqref{eq:charges-rel} gives $B=6$, $l=4$. Mark six singletons $\Psi_{12},\phi_2,\phi_2,\phi_3,\phi_3,\phi_3$ and include $\tr\phi_1^4$ or $(\tr\phi_1^2)^2$. Then $t_1=1+4-6=-1$. The identity term of~\eqref{eq:iota} realises $d=6$ and the two products give $r=2$. Both bounds give eight planes, with $180$ classes~\cite{Miao:2026zyl}.

\subsection{Restriction by one colour plane}
\label{sec:threshold:restrict}

Setting the last plane to zero would kill the volume tensor. Instead saturate it with one ground scalar. Restrict to $\so(2N)\oplus\so(2)\subset\so(2N+2)$ by
\begin{equation}
\phi_1\ \longmapsto\ \phi_1\oplus s\,\mathbb J\,,\qquad
    \mathbb J=\begin{pmatrix}0&1\\-1&0\end{pmatrix},
\end{equation}
extending other letters by zero. Extract the coefficient linear in the commuting parameter $s$, denoting this operation by $\varrho$ ($\rho$ in ref.~\cite{Miao:2026zyl}). It sends $\Pf(\phi_1\oplus s\mathbb J)=s\Pf\phi_1$ to $\Pf\phi_1$ and commutes with $Q_0$. Indeed $\phi_1$ is closed and any variation on the last plane would require $\theta_1^2$ in $\Psi^2$.

By block diagonality one slot must saturate that plane. At linear order it must be an unmarked $\phi_1$, with all traces evaluated on the original planes. The $N+1-k$ choices convert the factorial in~\eqref{eq:rank-evaluation} to $(N-k)!$ in the denominator. Reversing the two indices negates both $\mathbb J$ and the volume tensor, so both orientations add,
\begin{equation}
    \varrho\,\mathcal E_{N+1}(a)=2\,\mathcal E_N(a)\,.
    \label{eq:rankmap}
\end{equation}
If all $N+1$ slots are marked, both sides vanish. Removing one ground slot lowers length and first Taylor degree equally, preserving $W$ and the relative charges.

Equation~\eqref{eq:rankmap} gives surjectivity on cochains at every excess. Suppose cochain dimensions agree at $l$ and $l+1$. A lift of a cycle then has zero variation by injectivity at $l+1$. If a cycle restricts to a boundary $Q_0 b$, lift $b$ by surjectivity at $l-1$. Injectivity at $l$ identifies its variation with the original cycle. Thus only the first two dimensions require estimates. The skew Schur factorisation of appendix~\ref{app:branching} gives the required equalities at~\eqref{eq:N0}, proving
\begin{equation}
    \varrho\colon H^-_{\mathrm{SO}(2N+2)}(W)\ \xrightarrow{\ \sim\ }\ H^-_{\mathrm{SO}(2N)}(W)\,,\qquad N\ge N_{\rm res}(W)\,.
    \label{eq:stab}
\end{equation}

\subsection{When the rank bound is attained}
\label{sec:threshold:attained}

A nonzero contraction with all slots marked lies in the kernel of restriction to one fewer plane. By surjectivity this forces a jump in cochain dimension. To establish a jump in cohomology one must also test the differential. For the pair~\eqref{eq:pair-words} both cohomology dimensions increase as $N$ goes from three to four, saturating the charge bound. Table~\ref{tab:pair} also shows Cartan injectivity below stability (section~\OtherRef{app:rank-tests}{S1}).

\begin{table}[htbp]
\centering
\begin{tabular}{@{}crrr@{}}
\toprule
$N$ & Cochains & Cohomology & Cartan image \\
\midrule
1 & $(3,1)$   & $(3,1)$ & $(3,1)$ \\
2 & $(14,6)$  & $(9,4)$ & $(9,4)$\\
3 & $(25,12)$ & $(13,7)$ & $(13,7)$ \\
$4$ & $(27,13)$ & $(14,8)$ & $(14,8)$ \\
\bottomrule
\end{tabular}
\caption{The fermionic and bosonic windows of~\eqref{eq:pair-windows}, in that order. The final column gives the rank on classical cycles.}
\label{tab:pair}
\end{table}

Fermi statistics can lower the sufficient rank. At absolute degrees $(N-2,0,0;3,0)$ and length $N$ all slots are singletons. Two lack $\theta_1$. Distributing the three $z^+$ units over three slots requires $\lambda_+,\lambda_+,\partial_+\phi_1$, which vanishes by repetition. The remaining possibility uses the two distinct odd letters $\Psi_{(1,0);\emptyset},\Psi_{(2,0);\emptyset}$, nonzero already at $N=2$.

At length $N+1$ every letter is primitive. Single-letter traces vanish, so the three $\lambda_+$'s must occupy two slots as $\lambda_+^2$ and $\lambda_+$. The square is skew by~\eqref{eq:slot-projector}, and this contraction is the preceding one's variation up to sign. At $N=2$ polarise with rotation generators in planes $(1,2),(2,3),(2,4)$. The commutator of the first two lies in $(1,3)$ and pairs with $(2,4)$ under the volume tensor. The cyclic choices agree by invariance of the pairing. Nonvanishing persists by~\eqref{eq:rankmap}, so both dimensions stabilise at two planes although $N_{\rm res}=3$.

A nonzero example has degrees $(N-2,2,0;2,0)$ and length $N+2$. All letters are primitive and the target is empty. The only possible pure trace $\tr\phi_1^2$ would consume both units of excess, leaving repeated $\lambda_+$ singletons. Thus $r=0$. The slots $\overline{\phi_2^2\lambda_+},\lambda_+$ realise $d=4$, giving $N_{\rm cov}=4$ and $N_{\rm res}=5$. At four planes set $\phi_1=\mathbb J$ throughout, with $\phi_2,\lambda_+$ supported on the first two planes with respective coefficients $(1,2)$ and $(\zeta_1,\zeta_2)$ for independent odd $\zeta_i$. By $\mathbb J^3=-\mathbb J$ the assignments in~\eqref{eq:rank-evaluation} give $2^4(-\zeta_1\zeta_2-4\zeta_2\zeta_1)=48\zeta_1\zeta_2$, excluding exactness.

Indeed section~\ref{sec:parity}, in~\eqref{eq:absorb-zero}, reduces this spin-zero sector to $N$ odd-length supercommuting slots with exactly one cubic. The two $\lambda_+$'s occupy different slots and cannot both be singletons. Writing $x=\phi_1$, $y=\phi_2$, $\lambda=\lambda_+$, the possible lists are
\begin{equation*}
 (\lambda x^j y^{2-j},\lambda,y^{\times j},x^{\times(N-2-j)})\,,\qquad
 0\le j\le\min(2,N-2)\,.
\end{equation*}
Their Cartan supports are disjoint. The dimension rises from two at $N=3$ to three at $N=4$, attaining the smaller bound.

The bound is attained at six planes in the next example. Take $(N+1,2,2;0,0)$ at length $N+4$, so $B=l=4$, $N_{\rm res}=6$. We find
\begin{equation}
    \dim H^-_{\mathrm{SO}(2N)}(W)=72,\ 77,\ 78,\ 78
    \qquad\text{at}\quad N=4,5,6,7\,,
    \label{eq:six-plane-counts}
\end{equation}
respectively. The stable count is $78$ (section~\OtherRef{sec:checks}{S6}), so the missing class at five planes makes $d+r\le6$ sharp. We prove this by matching boundary bounds to explicit Cartan ranks.

Let $D_N,E_N$ be the reflection-odd cochains at lengths $N+4,N+5$ and $b_N$ the boundary dimension in $D_N$. The map $Q_0\colon D_N\to E_N$ is onto. Indeed $E_N$ contains only primitives and~\eqref{eq:absorb-zero} would require $N$ odd-length words of total length $N+5$, impossible by parity. Thus $\dim H^-=\dim D_N-\dim E_N-b_N$. By~\eqref{eq:cochains},
\begin{equation*}
 \begin{array}{c|rrr}
 N&4&5&6\\ \hline
 \dim D_N&266&283&285\\
 \dim E_N&65&72&73
 \end{array}
 \qquad\Longrightarrow\qquad b_6=285-73-78=134\,.
\end{equation*}

Set $K_N=\ker(\varrho\colon D_N\to D_{N-1})$. By~\eqref{eq:rankmap} restriction is onto on boundaries, so $b_N-b_{N-1}$ counts those in $K_N$. Both $Q_0$ and Cartan evaluation $\mathsf C$ kill them, giving
\begin{equation*}
 b_{N-1}\ge b_N-\dim K_N+\operatorname{rank}\bigl((Q_0,\mathsf C)|_{K_N}\bigr)\,.
\end{equation*}
Here $\dim K_6=2$, $\dim K_5=17$. To bound the joint ranks, use fully marked lists. Write $z=\phi_3$, $(a,b,c)=(\psi_1,\psi_2,\psi_3)$ and let $U$ range over $(c,y,z,z)$ and $(b,y,y,z)$. At six planes $(x^3,x^3,U)$ gives two independent Cartan values. At five planes take $(x^5,U)$. Also take $(x^3,U)$ with one entry $u$ of $U$ replaced by $x^2u$, once per distinct $u$. Together with $(x^3,x^3,a,y,z)$ this gives nine distinct nonzero Cartan orbit sums.

For three further elements of $K_5$ with zero Cartan value, replace $c$, $y$ or one $z$ in $(x^3,c,y,z,z)$ by its double commutator with $x$. In the paired eigenbasis $i,\bar i$ of appendix~\ref{app:tc}, let $x$ have eigenvalues $s_i,-s_i$. The skew generator $F_{ij}=E_{ij}-E_{\bar j\bar i}$ has $\mathrm{ad}\,x$ eigenvalue $s_i-s_j$. Set
\begin{equation*}
 y=F_{12}+F_{23}\,,\quad z=F_{34}+F_{41}\,,\quad
 (\alpha,\beta,\gamma,\delta)=(s_1-s_2,s_2-s_3,s_3-s_4,s_4-s_1)\,.
\end{equation*}
The four generators must each occur once as their lowered pairs $(\bar i,j)$ are disjoint. Thus $x^3$ uses plane five. Substituting $Q_0c=[x,y]$, the variations up to a common nonzero factor proportional to $s_5^3$ are
\begin{equation*}
 2(\alpha^3+\beta^3)\,,\qquad
 2\alpha\beta(\alpha+\beta)\,,\qquad
 (\alpha+\beta)(\gamma^2+\delta^2)\,.
\end{equation*}
Only the last depends on $\gamma$ after eliminating $\delta=-\alpha-\beta-\gamma$, and the first two are independent. The joint ranks are therefore at least $2,12$ at six and five planes. This gives $b_5\ge134$, $b_4\ge129$ and upper bounds $77,72$ on cohomology.

For matching lower bounds as in section~\OtherRef{app:dimensions}{S1.1}, take a volume contraction $P$ of $N$ odd-length scalar words and a scalar trace $G$ of length two or four. Use $\mathsf T_iP$ and $P\,\mathsf T_i G$ at the required charges, with $\mathsf T_i$ denoting~\eqref{eq:translation} in direction $i=1,2,3$. Both are closed since the anticommutator acts by colour rotation on each invariant.

On the Cartan translate one $\phi_j$ at a time to $-\sum_k\epsilon_{ijk}\psi_k$. For $P\,\mathsf T_i G$ multiply the translated trace word into each slot in turn. Sorting the words with repetitions gives unnormalised orbit coefficients. At $N=4,5,6$ this gives $138,144,145$ columns of ranks $72,77,78$ over $\Q$, respectively. These saturate the upper bounds, proving~\eqref{eq:six-plane-counts} and Cartan injectivity even before stabilisation.

To determine the ranks of the two preceding differentials, let $U_N,V_N$ denote cochains at lengths $N+3,N+2$. By~\eqref{eq:cochains}, $\dim V_4=\dim V_5=68$, $\dim U_4=185$, $\dim U_5=190$. At excess three~\eqref{eq:fock} applies from $N=B+\lfloor3/2\rfloor=5$, so $H(U_5)=0$ and $Q_0\colon V_5\to U_5$ has rank $190-134=56$.

This rank persists at four planes if no nonzero cycle lies in the five-dimensional kernel of $U_5\to U_4$. Put $Dw=[x,w]$. Consider five lists in the kernel with first slot $x^3$ and remaining slots
\begin{equation*}
 (Dc,c,z,z)\,,\quad (Db,b,y,y)\,,\quad (Dc,b,y,z)\,,\quad
 (Db,c,y,z)\,,\quad (Dy,b,c,z)\,.
\end{equation*}
In their variations put $b=0$, $c=\zeta F_{12}$, $y=F_{23}$, $z=F_{34}+F_{41}$ with $\zeta$ odd. Using $Q_0c=Dy$, $Q_0b=-Dz$, the $\zeta$ coefficients up to a common nonzero factor proportional to $s_5^3$ are
\begin{equation*}
 2\beta(\beta-\alpha)\,,\quad 0\,,\quad
 \alpha(\gamma+\delta)\,,\quad -(\gamma^2+\delta^2)\,,\quad
 -\beta(\gamma+\delta)\,.
\end{equation*}
Only the fourth depends on $\gamma$ after eliminating $\delta$. The first, third and fifth are independent quadratics in $\alpha,\beta$. Interchanging $y,z$ and $c,b$ up to sign shows the second variation is nonzero. Thus $Q_0$ is injective on the kernel, so restriction preserves the incoming rank by surjectivity on boundaries. We obtain
\begin{equation*}
 \underbrace{68}_{\dim V_4}\xrightarrow{\ 56\ }
 \underbrace{185}_{\dim U_4}\xrightarrow{\ 129\ }
 \underbrace{266}_{\dim D_4}\xrightarrow{\ 65\ }
 \underbrace{65}_{\dim E_4}\,,
\end{equation*}
and $56+129=185$ proves vanishing already in $U_4$.

\section{Perturbative survival in the holomorphic twist}
\label{sec:survival}

\subsection{Cartan restriction and perturbative differentials}

Write $\mathsf C$ for Cartan restriction, the Coulomb map of ref.~\cite{Miao:2026zyl}. On plane $b$ the superfield is $\chi_b\mathbb J$, where $\chi_b$ is an odd Taylor series without constant term and $\mathbb J$ is the skew $2\times2$ block with $\mathbb J_{12}=1$. Since $\chi_b^2=0$, restriction kills $Q_0$-boundaries by~\eqref{eq:Q0} and defines a ring map on classical cohomology. For $\phi_1$ entries $x_b$, for instance,
\[
 \mathsf C(\tr\phi_1^2)=-2\sum_b x_b^2,\qquad
 \mathsf C(\Pf\phi_1)=\prod_b x_b.
\]

In the odd sector $\mathsf C$ also kills all perturbative differential images (section~\ref{sec:quantum}). A nonzero Cartan value therefore excludes incoming images, whereas injectivity in the \emph{target} rules out an outgoing differential. We first prove classical injectivity using the slot filtration of section~\ref{sec:slot-filtration}, then analyse perturbative corrections using the coupling filtration.

\subsection{Gravitons on one colour plane}
\label{sec:faithful}

The symmetrised traces of Chang and Yin~\cite{Chang:2013fba} reproduce the single-graviton count on $\mathrm{AdS}_5\times S^5$~\cite{Kinney:2005ej} and span the stable primitive relative cohomology for the general linear algebra~\cite{Chang:2026bil}. Does evaluation on one abelian plane introduce any new relations?

Let $U=\C^{2|3}$ have basis $s_I=\partial_I$ along $z^\pm,\theta_1,\theta_2,\theta_3$. Since $\chi$ is odd, $X_I=\partial_I\chi$ span $\Pi U$. Label a length-$n$ trace by a graded symmetric polynomial $F$ in these first jets and an overall differential operator $D$. Suppressing the colour factor, set
\begin{align}
    \mathcal V_n&=\mathrm{Sym}(U)\otimes\mathrm{Sym}^n(\Pi U)\,,\\
    T_n(D\otimes F)&=\left.D\bigl[F(\partial\chi)\bigr]\right|_0\,.
\end{align}
Evaluation at the origin after differentiation leaves independent Taylor coefficients. The matrix representative $D\,\tr F(\partial\Psi)|_0$ uses graded symmetrisation of the $n$ letters. By~\eqref{eq:Q0}, $Q_0(\partial_I\Psi)=[\Psi,\partial_I\Psi]_{\rm gr}$, so the product varies by a commutator whose trace vanishes before $D$ acts.

Moving a derivative through the product relates labels~\cite{Chang:2013fba}. Encode this by the Koszul differential $d_{0,n}\colon\mathcal V_n\to\mathcal V_{n-1}$ with left derivatives,
\begin{equation}
    d_0(D\otimes F)=(-1)^{|D|}\sum_I(-1)^{|s_I|}D s_I\otimes\partial^L_{X_I}F\,.
    \label{eq:d0-full}
\end{equation}
By the chain rule, $T_n d_{0,n+1}$ sums terms proportional to
\begin{equation}
    (-1)^{|s_I|}(\partial_I\partial_J\chi)\,(\partial^L_{X_J}\partial^L_{X_I}F)(\partial\chi)\,.
\end{equation}
The opposite parities of $s_I$ and $X_I$ give cancellation under $I\leftrightarrow J$. On the diagonal either $\partial_{\theta_i}^2$ or $(\partial^L_{X_{z^\pm}})^2$ vanishes. Thus $T_n d_{0,n+1}=0$.

Conversely, write $\mathcal J(E)=(E\chi)|_0$ for jets of positive order. Apply unnormalised graded symmetrisation $\Phi$ to the polynomial in jets, then project by $\varpi$ onto tensors whose last $n-1$ factors are first jets. All derivatives in $D$ must hit the first factor. Moving the chosen factor forward produces the sign of a left derivative, counting each occurrence once even for $D=1$. Hence
\begin{equation}
    \varpi\Phi T_n(D\otimes F)=\sum_I\mathcal J(D s_I)\otimes\Phi(\partial^L_{X_I}F)\,,
\end{equation}
with $\Phi$ now symmetrising the last $n-1$ factors. The right side is the image of~\eqref{eq:d0-full} under $E\otimes G\mapsto(-1)^{|E|}\mathcal J(E)\otimes\Phi(G)$. The map is injective for positive-order $E$ by jet independence and injectivity of symmetrisation, so $\ker T_n\subseteq\ker d_{0,n}$. To compute the latter, use right derivatives in
\begin{equation}
    h(D\otimes F)=(-1)^{|D|}\sum_I(\partial^R_{s_I}D)\otimes X_I F\,.
\end{equation}
In $d_0h+hd_0$, moves of distinct factors cancel by the graded product rule. Moving a factor back counts it once. On bidegree $(m,n)=(\deg_sD,\deg_X F)$ the result is $(m+n)\mathbf 1$. Thus every $d_0$-cycle $v$ of positive degree equals $d_0(hv/(m+n))$, giving
\begin{equation}
    \ker T_n=\mathrm{im}\,d_{0,n+1}\qquad(n\ge1)\,.
    \label{eq:kerT}
\end{equation}
The same relations hold for matrix traces. The Leibniz expansion commutes with graded permutations, so the jet tensor remains symmetric. Multiplication identifies it with the abelian polynomial up to $n!$, hence a zero polynomial gives a zero tensor. Conversely every exact trace vanishes on abelian letters. Thus $\mathcal V_n/\mathrm{im}\,d_{0,n+1}$ injects into formal single-trace cohomology before reflection projection.

\subsection{Completeness and the trace character}
\label{sec:trace-char}

We have shown that distinct graviton classes are separated on one plane. To see that they exhaust the single-trace cohomology, we compare dimensions using the cyclic description of stable matrix Lie algebra homology~\cite{Loday:1984,Tsygan:1983,Loday:1992}. Pair cyclic words with cyclic norms of tensors of parity-shifted monomials in the augmentation ideal $\bar A$. In the dual-basis convention $\Psi_{k;S}$ pairs with
\begin{equation}
    (-1)^{|S|(|S|-1)/2}\Pi\bigl((z^+)^{k_+}(z^-)^{k_-}\theta_S\bigr)\,,
\end{equation}
converting the tensor pairing of appendix~\ref{app:signs}. Summing rotations with Koszul signs gives a perfect pairing in characteristic zero. Then $Q_0$ transposes the cyclic boundary and length $n$ is dual to degree $n-1$ of the reduced cyclic complex.

The cyclic coinvariants of tensors of $\bar A$ compute the reduced cyclic homology $\overline{\mathrm{HC}}_m$ of its unitisation $A$~\cite{Loday:1992}. For free graded commutative $A$, Hochschild homology with Connes' operator $B_{\rm C}$ identifies with the de Rham complex $(\Omega_A^\bullet,d)$~\cite{Cortinas:1999}. Each coordinate differential has the coordinate's Taylor degree and opposite parity. In positive total degree $r$, contraction with the Euler field satisfies $d\iota_E+\iota_Ed=r\mathbf 1$, making every closed form exact. In these degrees the cyclic exact sequence reads
\begin{equation*}
 \overline{\mathrm{HC}}_{m-1}\xrightarrow{\ B_{\rm C}\ }\Omega_A^m
 \longrightarrow\overline{\mathrm{HC}}_m
 \longrightarrow\overline{\mathrm{HC}}_{m-2}
 \xrightarrow{\ B_{\rm C}\ }\Omega_A^{m-1}\,.
\end{equation*}
Negative groups vanish. Starting with functions at $m=0$, $B_{\rm C}$ acts by $d$ on forms modulo exact forms, hence injectively by Euler contraction. Inductively the rightmost arrow has zero kernel and $\Omega_A^m$ surjects onto $\overline{\mathrm{HC}}_m$ with kernel $d\Omega_A^{m-1}$. Thus~\cite{Burghelea:1988,Teleman:2002}
\begin{equation}
    \overline{\mathrm{HC}}_{n-1}(A)=\Omega_A^{n-1}/d\Omega_A^{n-2}\ \xrightarrow[\ d\ ]{\ \sim\ }\ \ker\bigl(d\colon\Omega_A^n\to\Omega_A^{n+1}\bigr)\,.
\end{equation}
Here $\Omega_A^{-1}=0$. At fixed charge, pairing $D$ with polynomial coefficients and $X_I$ with coordinate differentials gives $\dim\Omega_A^j=\dim\mathcal V_j$ after complexification. By exactness, closed $n$-forms and $\mathcal V_n/\mathrm{im}\,d_{0,n+1}$ have the same dimension $a_n$, the alternating sum of these dimensions from $j=n$ onwards. The sum terminates because every letter has positive degree. This proves completeness.

Weighting length by $w$, the recurrence $\dim\mathcal V_n=a_n+a_{n+1}$ from~\eqref{eq:kerT} gives
\begin{equation*}
 a_n=\sum_{j\ge n}(-1)^{j-n}\dim\mathcal V_j\,,
 \qquad
 \sum_{n=1}^j(-1)^{j-n} w^n=\frac{w}{1+w}\bigl(w^j-(-1)^j\bigr)\,.
\end{equation*}
Summing over charges, $s_I$ give two commuting and three anticommuting variables. The $X_I$ have opposite statistics and an extra weight $w$. Thus the single-trace character before reflection is
\begin{equation}
    \frac{w}{1+w}\left[\frac{(1+x)(1+y)(1+z)}{(1-q)(1-p)}\,\frac{(1+wq)(1+wp)}{(1-wx)(1-wy)(1-wz)}-1\right]\,.
    \label{eq:trace-count}
\end{equation}
The product generating $\bigoplus_j\mathcal V_j$ equals one at $w=-1$, explaining the subtraction. Fermion parity is length plus total $\theta$ degree modulo two, so reversing the signs of $w,x,y,z$ inserts $(-1)^F$~\cite{Chang:2013fba}.

Signed reversal~\eqref{eq:reflection} commutes with $Q_0$ and acts on symmetrised traces by $(-1)^n$ after cancellation of the graded permutation signs. Hence $\mathcal G_{\rm tr}$ retains just the even powers of $w$ in~\eqref{eq:trace-count}~\cite{Gadde:2025yoa,Kibe:2026qid}. This is the skew-dihedral projection of Loday and Procesi~\cite{LodayProcesi:1988}. Orthogonal trace relations start above $2N$ letters~\cite{Procesi:1976,Lehrer:2012}, so at fixed charge and large rank multi-trace cohomology is the graded symmetric algebra on $\mathcal G_{\rm tr}$~\cite{Chang:2026bil,Kibe:2026qid}.

Restoring $\tr\mathbb J^n$ for an even-length graviton $g$ gives
\begin{equation}
    \mathsf C(g)=\sum_{b=1}^N\bar g(b)\,,\qquad \bar g=2(-1)^{n/2}T_n(g)\,.
    \label{eq:rhog}
\end{equation}
Consider a relation of total length $L$ among products of such sums. Let $a$ be the largest number of factors~\cite{QuantumLifts}. Since each trace has at least two letters, $a\le L/2$. Thus for $N\ge L/2$ we may project onto support on exactly $a$ specified planes. Only products of $a$ factors, each on its own plane, contribute. Their graded symmetrisations are independent by one-plane independence. Descending in $a$ proves multi-trace injectivity, also for stable symplectic traces.

\subsection{Separating the trace and Pfaffian excitations}
\label{sec:parity}

Trace gravitons have even length and each Pfaffian mode in~\eqref{eq:HS} replaces one scalar by an odd-length word. Thus the first page~\eqref{eq:E1} has only even excess. At odd $l$ the covering contributes nothing at any rank and for $N\ge d+r$ the entire odd cohomology in the window vanishes, including its BMN part.

To distinguish the excitations at even $l$, count planes differing from the ground Pfaffian. Reflection in each plane forces odd degree there, independently of Grassmann parity. Plane permutations preserve orientation, so restriction takes values in the graded $\mathrm{Sym}^N(V_{\rm odd})$ on odd-degree one-plane monomials. Split $V_{\rm odd}=\Q x\oplus V'$, where $x$ is the $\phi_1$ entry and $V'$ contains the remaining monomials. For example, multiplying $\beta_{\phi_2}$ by $\tr\phi_1^2$ places $\phi_2$ and $x^3$ on distinct planes or combines them into $\phi_2 x^2$ on one. Only the first terms have two $V'$ factors.

For a monomial of~\eqref{eq:fock} with $\mu+s$ slot modes and $a$ gravitons, the maximum $\mu+s+a$ requires separate slots for all sources and distinct additional planes for the traces. Up to nonzero signs and normalisations from~\eqref{eq:hj} and powers of $\mathbb J$, its leading term is the graded symmetric product of
\begin{equation}
    \beta_m\mapsto m\,,\qquad \eta_n\mapsto\overline{\mathsf T}_1n\,,\qquad g\mapsto x\bar g\,,
    \label{eq:blockvalues}
\end{equation}
with $N-\mu-s-a$ copies of $x$. The factor $x$ multiplying~\eqref{eq:rhog} is the ground slot on the trace plane.

Set $x=0$ to remove the traces. The one-plane translation $\overline{\mathsf T}_1$ sends $\phi_2,\phi_3,\lambda_+,\lambda_-$ to $-\psi_3,\psi_2,\partial_+\phi_1,\partial_-\phi_1$, still independent jets. Each $\eta$ term contains one such image and each $\beta$ word none. The odd derivation $\jmath$ sending these images back and killing the original generators satisfies, on these eight variables,
\begin{equation}
    \jmath\overline{\mathsf T}_1+\overline{\mathsf T}_1\jmath=\text{total polynomial degree}\,.
\end{equation}
Thus $\overline{\mathsf T}_1$ is injective on positive-degree polynomials in the original generators. The remaining vectors $x\bar g$ are independent by cancelling the commuting $x$ and using section~\ref{sec:faithful}.

Are there enough planes? Each slot mode and each non-pure graviton contributes to $d$ in the nonzero component of~\eqref{eq:iota} with one $v$ per marked slot. If $P$ pure $\phi_1$ traces have total length $E$, we can replace their product within the window by
\begin{equation}
    \tr\phi_1^{2j}\bigl(\tr\phi_1^2\bigr)^{E/2-j}\,,\qquad 1\le j\le E/2\,.
\end{equation}
Hence $r\ge E/2\ge P$ and $\mu+s+a\le d+r$, also for $B=0$. For $N\ge d+r$ the terms with most excited planes are therefore distinct graded symmetric products of the independent vectors~\eqref{eq:blockvalues}. Descending in this number proves injectivity of $\mathsf C$ on $H^-_{\mathrm{SO}(2N)}(W)$.

For $2J=0$ all letters are primitive and $\mathsf C$ is injective at every rank in the odd sector~\cite[section~8.3]{Miao:2026zyl}. Indeed, a preimage contains one degree-two letter. By~\eqref{eq:Q0} its possible variations are precisely the graded commutators of primitives, including $\lambda_\pm^2$ up to normalisation. Averaging preimages over the compact group and projecting to odd parity identifies boundaries with the corresponding invariants in the ideal of these matrix entries.

Modulo this ideal the letters supercommute, so a length-$n$ word obeys $W^T=(-1)^n W$. Only even traces and odd slots remain. Differentiating the volume transformation $W_j\mapsto g^TW_jg$ absorbs a trace into the slots for Grassmann-even $A$,
\begin{equation}
 \tr(A)\,\epsilon(W_1,\ldots,W_N)
 =\sum_{j=1}^N \epsilon(W_1,\ldots,A^T W_j+W_j A,\ldots,W_N)\,.
 \label{eq:absorb-zero}
\end{equation}
For odd $A$ extract an auxiliary odd parameter on the left~\cite[eq.~(8.17)]{Miao:2026zyl}. Iteration leaves $N$ odd-length words fixed up to sign by their contents. A gaugino cannot repeat within a word, nor can a Grassmann-odd slot repeat. The remaining multisets restrict to nonzero graded orbit sums with disjoint monomial support, proving injectivity.

\subsection{The quantum product with a scalar Pfaffian}
\label{sec:quantum}

Take $Q=\sum_{j\ge0}\hbar^jQ_j$ from ref.~\cite[eq.~(2.8) and proposition~A.2]{Li:2026eub} with the vector trace form, hence equal couplings for the two simple factors of $\so(4)$. The $\so(2)$ theory is free. A classical class \emph{survives} if it admits a closed completion over $\C[[\hbar]]$ and remains nonzero modulo all incoming images. This concerns the perturbative holomorphic twist. Its physical interpretation assumes that twisting commutes with quantisation of composite operators.

On $E^{\rm pert}_1=H(Q_0)$ the obstruction to solving $Q_0\alpha_1=-Q_1\alpha_0$ is $d_1[\alpha_0]=[Q_1\alpha_0]$, well defined since $\{Q_0,Q_1\}=0$. Adding $[Q_0,h]$ changes $Q_1$ on cycles by a boundary, and a nonzero rescaling preserves the vanishing test. More generally, put $E^{\rm pert}_{k+1}=H(E^{\rm pert}_k,d_k)$. For $\alpha=\sum_{i=0}^{k-1}\hbar^i\alpha_i$ closed through order $k-1$,
\begin{equation}
 Q\alpha=\hbar^k w_k+O(\hbar^{k+1})\,,\qquad
 w_k=\sum_{j=1}^k Q_j\alpha_{k-j}\,,\qquad Q_0w_k=0\,.
 \label{eq:quantum-residual}
\end{equation}
The last identity follows from $Q^2=0$. Earlier corrections enter already at $w_2=Q_2\alpha_0+Q_1\alpha_1$.

In $H(Q_0)$ let $Z_r$ consist of classes extendible through order $r$ and let $B_r$ be spanned by the residuals $[w_j]$ of all partial completions for $1\le j\le r$, with $B_0=0$. By~\eqref{eq:quantum-residual} each $w_j$ has the closed completion $\hbar^{-j}Q\alpha$. Then~\cite[proposition~9.3]{Li:2026eub}
\begin{equation}
 E^{\rm pert}_k=Z_{k-1}/B_{k-1}\,,\qquad
 d_k[\alpha_0]=[w_k]\bmod B_{k-1}\,,\qquad
 \mathrm{im}\,d_k=B_k/B_{k-1}\,.
 \label{eq:residual-pages}
\end{equation}
Indeed two partial completions of the same leading term differ by $\hbar$ times a shorter one, so their residuals differ by a lower residual modulo boundaries. Multiplying an order-$(j-1)$ completion by $\hbar^{k-j}$ realises each such ambiguity. Adding a full $Q$-variation changes the leading representative by a boundary. Thus $d_k=0$ permits adjustments at earlier orders, whereas $Q_0$-exactness of $w_k$ lets us keep those choices and solve $Q_0\alpha_k=-w_k$.

For multi-traces, precisely the reflection-even sector of $\mathrm{SO}(2N)$, Li, Liu and Chang prove $\mathsf C(w_k)=0$ for every partial completion~\cite[proposition~9.6]{Li:2026eub} by the discriminant argument of ref.~\cite{Kibe:2026qid}. The finite-coupling analysis of ref.~\cite[footnote~4]{Kibe:bounds} also concerns multi-traces. For odd residuals we use the scalar Pfaffian reduction~\cite[eq.~(8.15)]{Miao:2026zyl} and its higher-order extension~\cite{QuantumLifts}. The key is to keep the product in the relative complex.

We first check that the marked product $\star$ of ref.~\cite{Li:2026eub} preserves the relative complex. Even for volume contractions it preserves gauge invariance and introduces no constant ghost. It reduces to ordinary multiplication at order zero and satisfies
\begin{equation}
 Q(A\star B)=(QA)\star B+(-1)^{|A|}A\star(QB)\,.
 \label{eq:marked-leibniz}
\end{equation}

The cubic superpotential is gauge invariant and the chiral matter is adjoint. In a real orthogonal basis, transposition kills the trace of a generator times an anticommutator of two generators. Thus the anomaly condition and quantum master equation hold~\cite[eq.~(6.8) and theorem~6.2]{Li:2026eub}, giving~\eqref{eq:marked-leibniz} by theorem~6.3, eq.~(6.13), there. The invariant form and bracket ensure orthogonal equivariance, so reflection parities multiply. Both fields emitted by $Q_j$, $j>0$, carry $j$ holomorphic derivatives~\cite[eq.~(2.8)]{Li:2026eub}, excluding the constant ghost. We check this exclusion for $\star$.

By the product-forest theorem~\cite[theorem~7.3]{Li:2026eub}, deleting the insertions leaves trees of cubic vertices. For a component with $v$ vertices, $i=v-1$ internal edges and $e$ edges to the insertions, the Laman bound including the marked edge reads $i+e+1\le 2(v+2)-3$~\cite{Gaiotto:2024gii}. At order $n$ there are $n$ vertices and $2n$ propagators overall, forcing $i+e=2v$ in every component. Hence $e=v+1$ and each tree emits $3v-2i-e=1$ field.

Set the holomorphic momentum $\xi$ of this field to zero. In the current representation~\cite[eqs.~(6.28), (7.19)--(7.20)]{Li:2026eub} the tree is driven only by the current $J$ between insertions, so $y_e=c_eJ$ on each edge. Complete the marked edge to a spanning tree using all internal edges and one insertion edge per component. The remaining $v$ edges supply area forms $dy_{e,+}\wedge dy_{e,-}$. For $v\ge2$ any two wedge to zero. Their four components depend only on $c_eJ_+,c_eJ_-,c_{e'}/c_e$ where $c_e\ne0$, and the result extends by continuity.

For $v=1$ the series--parallel reduction produces $r_2\,\xi_{\dot a}(y^{\rm red}_{AB})^{\dot a}$ with current fraction $r_2$ and reduced current $y^{\rm red}_{AB}$~\cite[eq.~(5.15) and proof of theorem~7.3]{Li:2026eub}. This also vanishes, giving the output derivative of eq.~(6.31) there for the isolated triangle.

Contracted input derivatives only supply current polynomials (eq.~(6.29) of ref.~\cite{Li:2026eub}). At fixed jet order theorem~7.6 there integrates polynomials in currents and reduction parameters over fixed intervals and simplices, so setting $\xi=0$ commutes with integration. The coefficient belongs to $(\xi_+,\xi_-)$ for each tree separately. Thus each emitted field carries a holomorphic derivative and uncontracted inputs retain their original derivatives. This proves the relative condition independently of the insertion tensors.

We can now apply the Cartan argument of ref.~\cite{QuantumLifts} to odd residuals. Set $P=\Pf\phi_1$. It is classically closed and $Q_jP=0$ for $j>0$ by the vanishing transverse flavour degrees in~\eqref{eq:target-window}. For reflection-odd $\alpha_0$, project each correction to the same reflection parity and form $B'=P\star\alpha=\sum_i\hbar^i B'_i$. Each coefficient is relative and reflection even, hence a multi-trace after reducing paired volumes to deltas. At order $i$ the product of undeformed inputs adds $i$ to each derivative degree, subtracts $i$ from each flavour degree and lowers total length by $i$, from the vertex and propagator count~\cite[eqs.~(A.8) and (A.11)]{Li:2026eub}. Thus $B'$ has the shifted grading of a completion of $P\alpha_0$. As $P$ is Grassmann even, $QB'=P\star Q\alpha$, so $B'$ is closed through order $k-1$ and
\begin{equation}
 Q_0 B'_k+\sum_{j=1}^{k}Q_j B'_{k-j}=P w_k\,.
 \label{eq:even-residual}
\end{equation}
Restriction kills the first term on the left and the multi-trace residual separately. Thus
\begin{equation}
 0=\mathsf C(Pw_k)=\left(\prod_{b=1}^{N}x_b\right)\mathsf C(w_k)
 \quad\Longrightarrow\quad \mathsf C(w_k)=0\,,
 \label{eq:odd-vanishing}
\end{equation}
where $x_b$ is the $\phi_1$ coefficient on plane $b$. Before Weyl projection the Cartan algebra is free over its commuting coordinates, with exterior monomials as a basis. Thus $\prod_b x_b$ cancels even if $P\alpha_0$ is a boundary. No injectivity of $[P]$ on cohomology is needed. Thus $\mathsf C(B_k)=0$ for every $k$ by~\eqref{eq:residual-pages}, and restriction descends through all pages, killing incoming images.

Equivalently, if a closed completion obeys $\hbar^k\widehat\alpha=QY$, $k>0$, then truncating $Y$ below order $k$ gives residual $\alpha_0-Q_0Y_k$~\cite[eq.~(9.31)]{Li:2026eub}. Conversely every residual has a torsion completion $\hbar^{-k}Q\alpha$. Adding $\hbar$ times any closed series leaves the leading term unchanged, so quotienting by incoming images tests independence modulo $\hbar$ in the torsion-free quotient of $H(Q)$.

On each page $d_k([P][\alpha])=[P]d_k[\alpha]$, since $\star$ induces ordinary multiplication of leading terms~\cite[eqs.~(9.48)--(9.49)]{Li:2026eub}. For example, $P^2=\det\phi_1$ is a trace polynomial~\cite{Procesi:1976} restricting to $\prod_b x_b^2$. Its transverse degrees exclude outgoing arrows. The quantity $L-(N+t_1)$ is nonnegative by~\eqref{eq:excitation}, vanishes here and increases by one under every differential, excluding boundaries.

\subsection{A one-loop cross term at rank two}
\label{sec:cross-term}

At $N=2$ contractions between factors of an ordinary product illustrate how a boundary arises. Let $O=[\tau_1\tau_2]\Pf\bM$ in~\eqref{eq:example}, and $X_\pm$ be the first $z^\pm$ jets of $\phi_1$. With $Q_1\tr(\phi_1\psi_1)=8\tr(\lambda_+\lambda_-)$~\cite[eqs.~(8.7)--(8.9)]{Miao:2026zyl},
\begin{equation}
    Q_1(P O)-P Q_1(O)=-2Q_0\tr(\phi_1X_+X_-)\,.
    \label{eq:page-cross}
\end{equation}
Use $(*A)_{ij}=\epsilon_{ijkl}A_{kl}/2$ and $\langle A,B\rangle=-\tr(AB)/2$ on four colours. Expanding the two slots gives
\begin{equation*}
 P=\tfrac12\langle\phi_1,*\phi_1\rangle\,,
 \qquad O=\langle\Psi_{123},*\phi_1\rangle-\langle\Psi_{12},*\Psi_{13}\rangle\,.
\end{equation*}
The minus sign comes from moving $\tau_2$ past $\Psi_{12}$. For a scalar--fermion cross term, differentiating $P$ supplies $*\phi_1$, as does differentiating the fermion in $\langle\psi_1,*\phi_1\rangle$. Both orders of the odd outputs contribute equally, giving
\begin{align*}
    &Q_1\bigl(P\langle\psi_1,*\phi_1\rangle\bigr)-P Q_1\langle\psi_1,*\phi_1\rangle\\
    &\hspace{12mm}=2\bigl\langle[\lambda_+,*\phi_1],[\lambda_-,*\phi_1]\bigr\rangle=-\tr\bigl([\lambda_+,\phi_1][\lambda_-,\phi_1]\bigr)\,.
\end{align*}
The first equality uses invariance and completeness in an orthonormal colour basis, the second equivariance and orthogonality of $*$.

By flavour only the $\Psi_{123}$ term of $O$, equal to $\mathsf T_1\langle\psi_1,*\phi_1\rangle$, pairs with a ground scalar. The simultaneous derivative $\partial_{\theta_1}+\partial_{\theta'_1}$ kills the kernel prefactor $\prod_{i=1}^3(\theta_i-\theta'_i)$~\cite[eq.~(3.70)]{Budzik:2025zvu} and crosses it with a minus sign. The two output fields already carry holomorphic derivatives, excluding the constant ghost. Thus $\mathsf T_1$ anticommutes with this pair operation. Apply $-\mathsf T_1$ to the last display, using $\mathsf T_1\lambda_\pm=X_\pm$ and $C_\pm=Q_0X_\pm=[\lambda_\pm,\phi_1]$. We get
\begin{equation}
\tr\bigl([X_+,\phi_1]C_- - C_+[X_-,\phi_1]\bigr) =-2\tr\bigl(\phi_1(C_+X_-+X_+C_-)\bigr)
\end{equation}
by reversal of three skew factors. Since $X_\pm$ are even and $Q_0\phi_1=0$, this proves~\eqref{eq:page-cross}.

\subsection{A rank bound for perturbative survival}
\label{sec:protected-windows}

Fix $W$ with $l\ge0$. If restriction is injective on the classical reflection-odd cohomology of each nonempty target $W_k$ with $k\ge1$ in~\eqref{eq:target-window}, then~\eqref{eq:odd-vanishing} makes each $w_k$ exact. Solve $Q_0\alpha_k=-w_k$ successively. Since $Q_0$ raises length by one at fixed Taylor degrees, we can take $\alpha_k$ at the degrees of $W_k$ and excess $l-k$, keeping $w_{k+1}$ homogeneous in $W_{k+1}$.

The completion has degree at most $\min(l,N+t_1,t_2,t_3)$ in $\hbar$. At $k=l+1$ a target of excess zero may remain, but exactness forces $w_{l+1}=0$ as a cochain since no correction has negative excess. Later targets are empty. Injectivity also in $W$ excludes all nonzero linear combinations of its classes from $B_k$ without imposing bounds on incoming sources.

By section~\ref{sec:parity} the maximum of $N_{\rm cov}$ over $W$ and its nonempty targets suffices. Since $B$ is unchanged,
\begin{equation}
 N_{\rm cov}(W_k)\le B+\left\lfloor\frac{l+1-k}{2}\right\rfloor
 \le B+\lfloor l/2\rfloor\,,\qquad k\ge1\,.
\end{equation}
Hence every class of~\eqref{eq:fock} survives in the perturbative twist for $N\ge B+\lfloor l/2\rfloor$, with empty basis at odd excess. Even BMN sources need the full alphabet since both derivative degrees increase. Physical protection remains conditional on the compatibility assumption in section~\ref{sec:quantum}~\cite{Li:2026eub}.

At any rank a reflection-odd class with nonzero Cartan value and $2J=0$ or $1$ survives, including the single-slot operators~\eqref{eq:first-pfaffians}. Each differential lowers $2J$ by one, and restriction is injective at zero spin. Nonnegative absolute degrees further require
\begin{equation*}
 d_k\text{ out}\colon\quad k\le\min(l+1,N+t_1,t_2,t_3)\,,
 \qquad d_k\text{ in}\colon\quad k\le\min(n_+,n_-)\,.
\end{equation*}
Thus BMN windows receive no images. If both minima are at most one, only $d_1$ is possible. For even $l$, even-order outgoing targets have odd excess, hence vanish in the stable range. An incoming $d_2$ likewise starts at odd excess $l+1$ with unchanged bound $B+\lfloor(l+1)/2\rfloor=B+l/2$.

\subsection{Which states can pair?}
\label{sec:which-pair}

For the two waves~\eqref{eq:pair-words}, consider the transition
\begin{equation}
 W_{\rm s}=(0,2,1;0,0)_2
 \ \xrightarrow{\ d_1\ }\ 
 W_{\rm t}=(-1,1,0;1,1)_2\,.
 \label{eq:pair-windows}
\end{equation}
This is the only arrow touching either window. The BMN source has $t_3=1$, while the target has $2J=0$ and $n_+=n_-=1$. The arrow vanishes at every rank by ref.~\cite[sections~8.3--8.4]{Miao:2026zyl}, equivalently by spin-zero injectivity and~\eqref{eq:odd-vanishing}. Every class in both windows therefore survives.

Symmetry alone separates the two displayed waves. Under the $\mathrm{SU}(2)$ fixing $\phi_1$, write $V=\langle\phi_2,\phi_3\rangle$. Since $\lambda_\pm$ and $\mathsf T_1$ are singlets, $\eta_{\phi_2^2\phi_3}$ belongs to $\mathrm{Sym}^3 V$ and $\beta_{\lambda_+\lambda_-\phi_2}$ to $V$. Lowering $\eta_{\phi_2^3}$ once and dividing by three gives the former. The highest weight has $t_3=0$, so $Q_1$ kills it. By flavour symmetry $Q_1$ commutes with lowering. In the scalar--fermion rule~\cite[eq.~(8.7)]{Miao:2026zyl} the two contractions from $\phi_2^2\psi_2$ cancel the $-2$ contribution from $\phi_2\phi_3\psi_3$ after symmetrisation.

Both windows have $B=3$, $l=2$, giving sufficient rank four. In the source, $2J=1$ requires one $\eta$ mode or a trace containing one matter fermion. The excess allows either a cubic slot, necessarily $\eta_{\phi_2^2\phi_3}$, or a quadratic trace with singleton slots. For each scalar trace choose $\eta_{\phi_2}$ or $\eta_{\phi_3}$ from the flavours left in $(t_2,t_3)=(2,1)$ and fill the remaining degrees with $\beta$ singletons. The counts are
\begin{equation*}
\begin{array}{l@{\quad}c@{\quad}c@{\quad}c@{\quad}c@{\quad}c}
 \text{scalar trace} & \tr\phi_1^2 & \tr(\phi_1\phi_2) &
 \tr(\phi_1\phi_3) & \tr\phi_2^2 & \tr(\phi_2\phi_3)\\ \midrule
 \text{choices of }\eta & 2&2&1&1&1
\end{array}
\end{equation*}
giving seven states. A trace $\tr(\phi_i\psi_j)$ supplies the spin and uses flavour degrees $(1,1,1)+e_i-e_j$, fixing the $\beta$ singletons. Of six off-diagonal choices the two with $i=3$ exceed the third degree. The other four close since $Q_0\psi_j$ contains $\phi_i$ in a commutator. The diagonal variations coincide by cyclicity, leaving two differences. Thus the source has $1+7+4+2=14$ classes, agreeing with~\eqref{eq:trace-count} and~\eqref{eq:fock}.

At spin zero absorb traces by~\eqref{eq:absorb-zero}. The target has one cubic slot and $N-1$ singletons. Of $\phi_2,\lambda_+,\lambda_-$, choose $j$ outside the cubic slot and fill unused positions with $\phi_1$. This gives $\sum_{j=0}^{\min(3,N-1)}\binom3j=1,4,7,8$ distinct Cartan polynomials for $N=1,2,3$ and $N\ge4$, respectively. The source dimensions are $3,9,13,14$ (section~\OtherRef{app:pair-ranks}{S1.2}). At $N=4$ the one-loop rank is nine on cochains and zero on cohomology.

For $N\ge4$, weight $(0,3,0;0,0)_2$ has dimension six, so the source has six quartet and eight doublet components. A doublet highest weight is $\eta_{\phi_2}\tr(\phi_2\phi_3)-\eta_{\phi_3}\tr(\phi_2^2)$. All target components belong to flavour doublets. Weight $(-1,1,0;2,0)_2$ has dimension two, placing two target components in Lorentz triplets and six in singlets.

The dotted $\mathrm{SU}(2)_R$ rotates the holomorphic derivatives, with weight $(n_+-n_-)/2$ distinct from $J=(J_1+J_2)/2$. To subtract multiplets we need full equivariance. In the kernel of ref.~\cite[eqs.~(2.8)--(2.10)]{Li:2026eub}, alternating tensors pair the $j$ derivative indices of the emitted fields. Displacements are scalar combinations of derivative doublets paired with dual derivatives in the Taylor expansion. Berezin integration over the odd coordinates preserves $\mathrm{SU}(3)$. Thus $Q_j$, and hence $d_k$ on the subquotients~\eqref{eq:residual-pages}, intertwines both groups.

Let $h_l(\mathbf t;a,b)$ count states at $(\mathbf t;a,b)_l$, zero for inadmissible weights. At fixed length, total flavour degree and $a+b$, set for $a\ge b$
\begin{align}
 f_l(\mathbf t;a,b)&=h_l(\mathbf t;a,b)-h_l(\mathbf t;a+1,b-1)\,,\notag\\
 M_l(\mathbf t;a,b)&=\sum_{\sigma\in S_3}\mathrm{sgn}(\sigma)\,
 f_l(\mathbf t+\rho-\sigma\rho;a,b)\,,\qquad \rho=(2,1,0)\,.
 \label{eq:weyl-odd}
\end{align}
The first subtraction removes higher Lorentz spins. For dominant $(N+t_1,t_2,t_3)$ the Weyl formula then gives $M_l$ copies of $[N+t_1-t_2,t_2-t_3]$ with spin $(a-b)/2$. The order-$k$ shift removes $k$ determinant columns and adds $k$ to both $a,b$, preserving both labels. Since $(\rho-\sigma\rho)_1\ge0$, the shifted weights require no increase of $B$ or the rank bound.

Only $(N,0,0)$ and $(N-1,1,0)$ dominate the target flavour weight $(N-1,1,0)$ at total degree $N$. Both occur in the source after adding a determinant column (table~\ref{tab:maps}).

\begin{table}[htbp]
\centering
\begin{tabular}{@{}lcc@{}}
\toprule
$\mathrm{SU}(3)$ & Source & Target\\
\midrule
$[N,0]$   & $8-2-4=2$    & $4-1=3$\\
$[N-2,1]$ & $14-8-6+2=2$ & $(8-2)-(4-1)=3$\\
\bottomrule
\end{tabular}
\caption{Common flavour channels for the Lorentz singlets of~\eqref{eq:pair-windows} at $N\ge4$. The entries count copies of each irreducible representation.}
\label{tab:maps}
\end{table}

Each common channel allows a $3\times2$ matrix on multiplicities. Cartan restriction forces both matrices to vanish, excluding even doublet sources for the bosonic class.

A possible third-order transition illustrates the role of the target. For $W=(1,3,3;0,0)_4$ we have $B=6$, so $N\ge8$ covers all weights in~\eqref{eq:weyl-odd} for the source and its targets (table~\ref{tab:third}).

\begin{table}[htbp]
\centering
\begin{tabular}{@{}llrr@{}}
\toprule
 & Relative window & Weight dimension & Multiplicity\\
\midrule
$W$   & $(1,3,3;0,0)_4$  & 160 & 7\\
$W_1$ & $(0,2,2;1,1)_4$  & 1654 & 53\\
$W_2$ & $(-1,1,1;2,2)_3$ & 0 & 0\\
$W_3$ & $(-2,0,0;3,3)_2$ & 4 & 1\\
\bottomrule
\end{tabular}
\caption{Classical weight dimensions and Lorentz-singlet multiplicities of $[N-2,0]$ for $N\ge8$. All three targets are measured from $W$.}
\label{tab:third}
\end{table}

The source multiplicity is $160-78-125-18+34+34=7$. In $W_3$ the flavour weight is highest and Lorentz subtraction gives $4-3=1$, allowing a $7\to1$ map by symmetry. Both multiplicities persist from $E^{\rm pert}_1$ to $E^{\rm pert}_3$. The BMN source receives no images, $W_1$ has injective restriction and $W_2$ is empty by odd excess. At $W_3$, $t_2=t_3=0$ excludes outgoing arrows and injectivity excludes all earlier images.

Each of the two fields emitted by $Q_3$ carries at least three holomorphic derivatives~\cite[eq.~(2.8)]{Li:2026eub}, hence at least two units of $2J$. Since $W_3$ has $2J=2$, $Q_3\alpha_0=0$. The residual still contains $Q_2\alpha_1+Q_1\alpha_2$, but~\eqref{eq:odd-vanishing} and injectivity give $d_3=0$. Higher orders exceed $t_2=t_3=3$ in $W$.

\subsection{Two behaviours below the sufficient rank}
\label{sec:level24}

For $\mathcal S=\tr(\lambda_+\lambda_-)$, called $\Xi$ in ref.~\cite{Miao:2026zyl}, the one-plane values $s_b$ are even and square to zero. Thus $\mathsf C(\mathcal S^k)=k!\,e_k(s_1,\ldots,s_N)$, where $e_k$ is the elementary symmetric function. Distinct subsets give independent Grassmann monomials, so restriction vanishes precisely for $k>N$. For $N\ge3$ the classical nilpotence order is the dual Coxeter number $2N-2$~\cite[eq.~(4.3)]{Kibe:2026qid}. Thus $N<k<2N-2$ gives nonzero even multi-graviton classes in the kernel, first at $N=4$, $k=5$. For $\so(4)$ two commuting square-zero generators sum to an element of order three. For $\so(2)$ the order is two.

Further examples occur in $\mathrm{SU}(3)$ and $\mathrm{SU}(4)$~\cite[section~3]{Kim:2026mch}. Li, Liu and Chang~\cite[section~2.3.3]{Li:2026eub} find $\det_{i,j}\tr_{\mathbf 7}(\phi_i\phi_j)$ zero on the $G_2$ Cartan and nonzero on the $\mathrm{SO}(7)$ Cartan. They prove perturbative survival of the $G_2$ class and of the first powers in the kernel, $\mathcal S^3$ for $G_2$ and $\mathcal S^5$ for $F_4$.

In the reflection-odd sector we compare two BMN classes at $\Phi=(4,4,4)$. With $H_{\rm abs}=N+H$, BPS saturation gives $\Phi_i=q_i=N\delta_{i1}+R_i+J$, level $2(H_{\rm abs}+J)=2\sum_i\Phi_i=24$ and $2J=\sum_i\Phi_i-L$.

Reflection exchanges the simple factors of $\so(4)=\mathfrak{su}(2)\oplus\mathfrak{su}(2)$. For the seven-letter $\mathrm{SU}(2)$ threshold state $O_0$ counted in ref.~\cite{Chang:2022mjp}, constructed in ref.~\cite{Choi:2022caq} and assigned to its multiplet in ref.~\cite{Choi:2023znd}, consider
\begin{equation}
    \Om=O_0\otimes1-1\otimes O_0
\end{equation}
It has $L=7$, $2J=5$ and is nonzero by K\"unneth since the two summands have distinct factor lengths. Simultaneous sign reversal on both planes is Weyl, forcing the odd-length Cartan polynomial to vanish. Odd excess five also excludes the single-Pfaffian covering.

One factor contributes $153-47-105=1$ class. Any nontrivial splitting of seven letters involves an odd piece of length one, three or five. There is no invariant linear form, and lengths three and five have zero cohomology for charges bounded by $(4,4,4)$ and $2J\le5$ (section~\OtherRef{sec:checks}{S6}). Thus $\Om$ spans the odd line~\cite[section~6.7]{Miao:2026zyl} and admits no decomposition into products of separately closed nonconstant invariants. Even $P\Om$ remains nonzero in classical cohomology despite zero Cartan value. Indeed self-dual decomposition gives $P\propto c\otimes1-1\otimes c$ with $c$ the nonzero quadratic invariant of $\phi_1$ in either factor, leaving $c\otimes O_0$ up to scale at lengths $(2,7)$.

Survival here uses the external completion $\widehat O_0$ of ref.~\cite[table~2.3 and example~A.1]{Li:2026eub}. Order four suffices by~\eqref{eq:target-window}. Orthogonality and vanishing mutual bracket confine each connected correction to one ideal. With equal couplings $\widehat O_0\otimes1-1\otimes\widehat O_0$ is closed and odd, with derivative-free leading term excluding incoming images. The Cartan criterion alone is inconclusive. For the distinct finite-coupling argument and its assumptions see ref.~\cite[section~4.1]{Kibe:bounds}.

In $\mathrm{SO}(8)$ at the same charge, Li~\cite{QuantumLifts} reports a ten-letter triality doublet and completions of both parities. Triality permutes the vector and half-spin representations. Reflection exchanges the half-spin transforms $\mathcal O_\pm$ of the defining-trace operator $\mathcal O$. Their difference at~\OtherEq{eq:triality-probe}{S2.9} has Cartan coefficient $384-768=-384$. The first-order pairing at level~24 in ref.~\cite{FiniteOrthogonal} involves two reflection-even windows with nonzero degrees in $z^\pm$. It is distinct from this BMN doublet.

Section~\OtherRef{app:triality}{S2} constructs the odd representative $P^\circ$ from a scalar Pfaffian with a cubic slot and a differentiated quartic invariant. It has $2J=2$, excess six and $B=8$, so the sufficient rank is eleven, well above four. The marked product lifts it, and~\OtherEq{eq:trial-match}{S2.8} fixes both normalisations against the trace calculation.

\section{A single Pfaffian at finite rank}
\label{sec:setting}

Reflection parity cannot distinguish one Pfaffian from three. At fixed excitation (sections~\ref{sec:threshold} and~\ref{sec:survival}), length separates them once $l<2N$, since three Pfaffians require at least $3N$ letters. At fixed rank, where the descriptions can compete, we ask whether one Pfaffian suffices by studying an auxiliary integral for the full classical Taylor alphabet. Our examples use its derivative-free BMN summand.

In the classical construction we write $Q=Q_0$. Write $x,y,z$ for the scalars $\phi_1,\phi_2,\phi_3$ ($X,Y,Z$ in ref.~\cite{Miao:2026zyl}), $a,b,c$ for $\psi_1,\psi_2,\psi_3$ and $f$ for the field strength. These are skew $2N\times 2N$ matrices. At zero $z^\pm$ degrees, splitting the odd Taylor monomials in $\Psi^2$ gives~\cite{Miao:2026zyl,Chang:2013fba}
\begin{equation}
    \begin{aligned}
        Qx&=Qy=Qz=0\,,\\
        Qa&=[y,z]\,,\qquad Qb=[z,x]\,,\qquad Qc=[x,y]\,,\\
        Qf&=[x,a]+[y,b]+[z,c]\,.
    \end{aligned}
    \label{eq:bmnsplit}
\end{equation}
In~\eqref{eq:Q0}, $(a,b,c,f)=(\Psi_{0;23},-\Psi_{0;13},\Psi_{0;12},-\Psi_{0;123})$. The final sign comes from passing $Q$ through three odd coordinates. Brackets are graded, $[p,q]=pq-(-1)^{|p||q|}qp$, and $Q^2f=0$ is Jacobi.

In the BMN sector the absolute flavour charge $\Phi=(q_1,q_2,q_3)=(N+t_1,t_2,t_3)$ counts the three $\theta$'s. Thus $x,y,z$ carry the unit charges, $a,b,c$ their complementary pairs and $f$ the triple. Each variation preserves $\Phi$ and raises length $L$ by one. With $|\Phi|=\sum_i q_i$,~\eqref{eq:charges-rel} of section~\ref{sec:results} gives the BMN ghost number
\[
 \mathrm{gh}=L-|\Phi|=l-(t_1+t_2+t_3)=-2J.
\]
Scalars, fermions and $f$ contribute $0,1,2$ to $2J$, respectively. Denote the cohomologies of either reflection parity by $H^\pm_N(\Phi,2J)$.

More generally, at $\Gamma=(\Phi;n_+,n_-)$ the matter ghost number is $L-|\Gamma|=-p$, where $p=2J$ replaces the fugacity of section~\ref{sec:oscillators}. For $\Psi_{k;S}$ this is $1-k_+-k_--|S|$. Signs always use Grassmann parity $1+|S|\bmod2$. Auxiliary variables carry zero Taylor degree, so the BMN subcomplex is still selected by $n_+=n_-=0$.

An odd colour vector $\chi$ represents one volume tensor. Normalise Berezin integration to extract $\chi_1\cdots\chi_{2N}$. For even skew $\bM$ only the $N$th power contributes and reordering gives the permutation signs,
\begin{equation}
    \int d^{2N}\chi\,\exp\bigl(\tfrac12\chi^T\bM\chi\bigr)
    =\frac{1}{2^N N!}\int d^{2N}\chi\,(\chi^T\bM\chi)^N
    =\Pf\bM\,.
\end{equation}
If we imposed closure only after integration, one volume tensor would suffice for every odd invariant by section~\ref{sec:pfaffian-reps}. We require formal closure of the integrand up to total $\chi$ derivatives, encoded by an antifield~\cite{Budzik:2026lky}. The connection $\xi$ supplies its first coupling. We call a set of auxiliary vectors a \emph{stack}. Its minimum size characterises this representation of a class.

We construct the integral in section~\ref{sec:integration}, test it below the stable range in section~\ref{sec:XN} and compare its image with families across ranks in sections~\ref{sec:gm} and~\ref{sec:wstab}.

\subsection{Integration of a closed chain}
\label{sec:integration}

Give $\chi$ ghost number zero and its commuting antifield $u$ ghost number $-1$. A chain with $i$ antifields has ghost number $L-|\Gamma|-i$. Grassmann parity is independent of ghost number, as for the odd gaugino $\lambda_\pm$ of ghost number zero. Chains are polynomials in formal contractions
\begin{equation}
    T_w=\tr w\,,\qquad M_w=\chi^T w\chi\,,\qquad
    P_w=\chi^T w u\,,\qquad R_w=u^T w u\,,
\end{equation}
for nonempty words $w$ in the ghost-free Taylor letters, extended linearly. The meson $M_w$ supplies a slot, $P_w$ and $R_w$ carry one and two antifields and $|P_w|=1+|w|\bmod 2$.

Impose graded cyclicity and the transpose of section~\ref{sec:slot-filtration}, with skew letters and $(AB)^T=(-1)^{|A||B|}B^TA^T$. The endpoint statistics give $T_{w^T}=T_w$, $M_{w^T}=-M_w$, $R_{w^T}=R_w$, hence $M_{x^2}=R_x=0$. The endpoints of $P_w$ are distinct, leaving no reversal constraint. We impose no finite-rank identities, even when commutators vanish on one plane.

The \emph{join} $\Delta$ contracts a $\chi$ with a $u$ in all possible ways using left derivatives,
\begin{equation*}
    \Delta=\sum_i\partial_{\chi_i}\partial_{u_i}\,.
\end{equation*}
For example $\Delta P_w=T_w$. A join can also connect distinct factors, so $\Delta$ is second order. Each join raises ghost number by one and disjoint joins cancel in opposite orders. Since $Q$ kills endpoints, $\{Q,\Delta\}=0$, hence $D=Q+\Delta$ obeys $D^2=0$. Nonempty words prevent any rank-dependent factor $\tr 1$.

Both operations preserve the weight $n=(\#\chi-\#u)/2=\#M-\#R$. Denote the corresponding formal space by $\widetilde K_n$. The empty contraction $u^Tu$ is excluded but its joins give a relation,
\begin{equation*}
    \Delta\bigl((u^Tu)c\bigr)-(u^Tu)\Delta c
    =2\sum_i u_i\partial_{\chi_i}c\equiv\rho c\,.
\end{equation*}
Replacing a field by an antifield lowers weight by one. We impose the relation in the \emph{relative complex}
\begin{equation}
    K_n=\widetilde K_n/\rho\widetilde K_{n+1}\,.
\end{equation}
Indeed $\rho^2=0$ and $\{\Delta,\rho\}=2\sum_i\partial_{\chi_i}^2=0$ by odd differentiation, while $\{Q,\rho\}=0$ by disjoint variables. Thus $D$ descends. We use $K_n$ as a complex of vector spaces. Closed formal traces may multiply chains since they have no endpoints. Products with disjoint auxiliary labels are treated separately.

Closure means $Dc=\rho w$ with $w$ of weight $n+1$. Decomposing $c=\sum_i c_i$ by antifield number, the quotient equations read $Qc_i=-\Delta c_{i+1}$. The first holds even before quotienting since $\rho w$ contains an antifield. It cancels the variation of $c_0$ by a total derivative, whose extension is tested by the higher equations.

Let $r_N$ evaluate on $2N\times2N$ matrices. Since $c_0$ contains $2n$ copies of $\chi$, only $n=N$ contributes. Set
\begin{equation}
    I_N c=\int d^{2N}\chi\, r_N(c_0)\,,\qquad I_N D=Q I_N\,,\qquad
    \Img_N=I_N H(K_N,D)\subseteq H^-_N\,.
    \label{eq:chainmap}
\end{equation}
The integral kills $\rho w$ by antifield number and $\Delta c_1$ by integration by parts, since each left $\chi_i$ derivative removes $\chi_i$. Passing $Q$ through $2N$ integrations gives no sign. Thus $I_N$ maps cycles and boundaries to cycles and boundaries. Under $A\in\mathrm O(2N)$ the measure acquires $(\det A)^{-1}=\det A$, giving odd parity.

With consecutive slot indices and $\epsilon$ as in~\eqref{eq:rank-evaluation},
\begin{equation}
    I_N\left(\prod_{i=1}^N M_{\omega_i}\right)
    =(-1)^{\sum_i |\omega_i|}\epsilon(\omega_1,\ldots,\omega_N)\,.
    \label{eq:slotorder}
\end{equation}
Each odd word crosses its first endpoint. Crossing a whole pair gives no sign.

The connection $\xi$ of section~\ref{sec:mc} implements integration by parts. With square-zero sources on the left, $\bM,\xi$ are skew of even and odd parity respectively. Then
\begin{align}
    X&=\tfrac12 M_{\bM}+P_\xi\,,\nonumber\\
    D e^X&=-e^X\bigl(\tfrac12 M_{Q\bM-[\xi,\bM]}+P_{Q\xi-\xi^2}\bigr)\,.
    \label{eq:BV}
\end{align}
Passing $Q$ through the initial $\chi$ gives $QX=-M_{Q\bM}/2-P_{Q\xi}$. For the join, $\partial_{u_j}X=(\chi^T\xi)_j$ and $\partial_{\chi_j}X=(\bM\chi+\xi u)_j$. Differentiating the first expression gives $\tr\xi=0$ after summation, while differentiating the exponential gives $e^X(M_{\xi\bM}+P_{\xi^2})$. Since $(\xi\bM)^T=\bM\xi$, only $[\xi,\bM]/2$ contributes to the meson. This proves~\eqref{eq:BV}, so $Q\bM=[\xi,\bM]$ and $Q\xi=\xi^2$ ensure closure at every antifield number.

Each source coefficient of $[e^X]_{\mathrm{wt}=N}$ is polynomial, with exactly $N$ mesons and at least one source per $P_\xi$. Skew symmetry excludes a constant word in $\xi$. Multiplying by a formally closed trace polynomial $T$ preserves closure and gives
\begin{equation}
    I_N\bigl([e^X]_{\mathrm{wt}=N}\,T\bigr)=(\Pf\bM)\,r_N(T)\,.
\end{equation}
This realises every coefficient of~\eqref{eq:fock} at its original Taylor degree, including the BMN coefficients for $n_+=n_-=0$. Thus for $l\ge0$,
\begin{equation}
    \Img_N(W)=H^-_N(W)\qquad(N\ge N_{\rm cov}(W)=d+r)\,.
    \label{eq:bridge}
\end{equation}
Here $d,r$ count non-ground letters and distinct pure-trace powers as in~\eqref{eq:MTbound}. At lower rank the integral still exists but its image can be proper.

\subsection{An excited Pfaffian below its stable range}
\label{sec:XN}

An excitation can appear before its sector stabilises. At $2J=1$ and $\Phi=(N-1,3,3)$, $l=4$ and $B=6$, so eight planes suffice by section~\ref{sec:threshold}. The multiplicity rises from $179$ to $180$ between seven and eight planes (section~\OtherRef{sec:flavour}{S3}), yet the pair seeded by $m=yzy$, $n=zyz$ already exists on two.

For even $t$ and odd $\tau$, take $\xi=\tau n$ and $h=-\mathsf T_1n$ as in section~\ref{sec:mc}. Then $Q\xi=\xi^2=0$, but $[\xi,\bM]$ produces $t\tau[n,m]$, requiring a mixed correction,
\begin{align}
    \xi&=\tau n\,,\qquad \bM=x+tm+\tau h+t\tau A\,,\nonumber\\
    h&=-byz+zcz-zyb\,,\qquad A=zyzya+ayzyz+zyayz\,.
\end{align}
Indeed $A=aU^2+VaU+V^2a$ with $U=yz$, $V=zy$ and $Qa=U-V$. Telescoping and~\eqref{eq:translation} give
\begin{equation}
    Qh=[x,n]\,,\qquad QA=(yz)^3-(zy)^3=[m,n]\,.
\end{equation}
Passing $Q$ through $\tau$ yields $Q\bM=\tau[n,x]+t\tau[n,m]=[\xi,\bM]$. Extract $[t\tau]$ with sources on the left. The $N$ choices for a shared slot $A$ and $N(N-1)$ ordered choices for separate slots $m,h$ give~\cite{Miao:2026zyl}
\begin{equation}
    \cX_N=2^N[t\tau]\Pf\bM
    =\frac{\epsilon(A,x^{\times(N-1)})}{(N-1)!}
    +\frac{\epsilon(m,h,x^{\times(N-2)})}{(N-2)!}\,.
    \label{eq:XN}
\end{equation}
Reversal equates the $ayzyz$ and $zyzya$ contributions. At chain level $M_{\tau h}=-\tau M_h$ and likewise for $A$, cancelling the sign in~\eqref{eq:slotorder}.

The two-slot term leads in the filtration of section~\ref{sec:slot-filtration}. In the conventions of appendix~\ref{app:signs} it gives
\begin{equation}
-\beta_{\phi_2^2\phi_3}\,\eta_{\phi_2\phi_3^2},\qquad h=-\mathsf T_1(zyz)\,,
\end{equation}
where the odd translation acts only on the second word. The ordering is immaterial because
\begin{equation}
yzy-\mathrm{Sym}(y^2z)=-\tfrac13 Q[y,a],\qquad zyz-\mathrm{Sym}(yz^2)=\tfrac13 Q[z,a]\,.
\end{equation}
Translating the second boundary adds a commutator with $x$ by~\eqref{eq:translation}, zero in the single-slot quotient since $x$ lies at an endpoint.

In the Cartan restriction of~\eqref{eq:XN}, $y_1^2z_1^2a_1 x_2\cdots x_N$ has coefficient of magnitude $3\cdot2^N$. Each term of $A$ agrees on plane one since $\mathbb J^5=\mathbb J$, ground-slot permutations cancel $(N-1)!$, and every plane has two orientations. The two-slot term contains no $a$. This proves non-exactness for $N\ge2$ and excludes incoming images. Spin-zero target injectivity then proves perturbative survival in the twist by section~\ref{sec:protected-windows}, with equal couplings at $N=2$.

How early does $\cX_N$ leave the graviton span $G_N$ of section~\OtherRef{app:weights}{S3.1}? At $2J=1$ these products contain even traces and an odd number of symmetrised Pfaffians, with one factor translated by $D_i$. Thus they include Pfaffian descendants beyond $\mathcal G_{\rm tr}$ of~\eqref{eq:fock}. At $N=3$, $\Phi=(2,3,3)$ gives at most $262-57-140=65$ classes. The outgoing map reaches all $57$ scalar cochains by odd excess (section~\OtherRef{app:weights}{S3.1}), and reduction modulo $1\,000\,003$ bounds the incoming rank below by $140$. Independent graviton Cartan values saturate the bound (section~\OtherRef{app:finite-tests}{S4.5}, permuting to $(3,3,2)$).

At $N=4$, $\Phi=(3,3,3)$ admits an $\mathrm{SU}(3)_R$ singlet projection $\cX_4^{(0)}=\Pi_0\cX_4$. The Fischer test~\cite{Miao:2026zyl} pairs its Cartan value with a polynomial acting by derivatives at the origin. It separates the singlet even from sums of products of $D_i$ descendants of bosonic invariants. This flavour-invariant span must therefore exclude $\cX_4$ itself. Restriction to four planes (section~\ref{sec:gm}) gives $\cX_N\notin G_N$ for $N\ge4$.

Nor does the choice of $A$ affect the class. At fixed $m,n,h$ two choices of this content differ by a closed skew word. In the complex of skew words of contents
\begin{equation*}
    a^2yz\ \xrightarrow{\ Q\ }\ ay^2z^2\ \xrightarrow{\ Q\ }\ y^3z^3
\end{equation*}
the middle space has dimension $(30+2)/2=16$ since two of the $30$ orderings are palindromes and reversal-even combinations survive. The last has dimension ten since reversal pairs the $20$ orderings without fixed points. Replacing $a$ by $yz-zy$ generates adjacent exchanges connecting all orderings, so the differences span the reversal-odd target. The six-dimensional kernel projects to zero in~\eqref{eq:Ashriek}. By acyclicity of $K$ in section~\ref{sec:mc} it is the image of the six-dimensional first space. Inserting a preimage in one slot thus changes $\cX_N$ by a boundary at every rank.

Let $\mathcal M_N$ be the $\sltr$ module generated by $\cX_N$ in $H^-_N/G_N$. For $i\ne j$, $E_{ij}$ sends $\phi_j\mapsto\phi_i$, $\psi_i\mapsto-\psi_j$ and kills the other letters~\cite{Miao:2026zyl}. With $L[p,q]$ labelled by successive differences of highest-weight charges, we obtain
\begin{equation}
    \mathcal M_N=L[N-4,0]\oplus L[N-6,4]\qquad(N\ge7)\,.
    \label{eq:flavour}
\end{equation}
The vector $E_{23}^2\cX_N$ has highest weight $(N-1,5,1)$. Subtracting its descendant from $\cX_N$ isolates the other highest weight. Section~\OtherRef{sec:flavour}{S3} tests independence at $N=7,8$. To transport the tests we now lift restriction to chains.

\subsection{Removing a colour plane}
\label{sec:gm}

For a rank-$(n+1)$ matrix cochain $h$ denote the substitution of section~\ref{sec:threshold:restrict} by $h|_s$,
\begin{equation}
    x\longmapsto x\oplus s\mathbb J,\qquad X\longmapsto X\oplus0\quad(X\ne x),\qquad \mathbb J=\begin{pmatrix}0&1\\-1&0\end{pmatrix}\,.
    \label{eq:plane}
\end{equation}
Only $x$ survives on the extra plane. All variations vanish there by~\eqref{eq:bmnsplit}, or for general jets because $\Psi$ is proportional to $\theta_1$ there. Each coefficient of $s$ therefore commutes with $Q$ and preserves reflection parity. The linear one gives $\varrho$ in~\eqref{eq:rankmap}.

Split off the new components $\vartheta=(\vartheta_1,\vartheta_2)$ of $\chi$ and their antifields $\nu$. Evaluate the new block in each contraction, set $\nu=0$ and integrate over $\vartheta$, keeping the old endpoints formal. Call this map $U(s)=\sum_{j\ge0}s^j U_j$. Block diagonality confines each word to one block, so the extra contributions to $P,R$ vanish with $\nu$. For $r\ge0$ the remaining substitutions before integration are
\begin{equation}
\begin{aligned}
    M_{x^{2r+1}}&\longmapsto M_{x^{2r+1}}+2(-1)^r s^{2r+1}\vartheta_1\vartheta_2\,,\\
    T_{x^{2r+2}}&\longmapsto T_{x^{2r+2}}+2(-1)^{r+1}s^{2r+2}\,.
\end{aligned}
\end{equation}
Here we used $\mathbb J^2=-1$, $\vartheta^T\mathbb J\vartheta=2\vartheta_1\vartheta_2$ and $\tr 1=2$ on the plane. Even powers of $x$ in a meson and odd ones in a trace vanish. Exactly one meson supplies both $\vartheta$'s, lowering weight by one, and any number of traces can contribute. Thus only odd $j$ occur. Counting choices by differentiation gives
\begin{equation}
    U_1=2\partial\,,\qquad \partial=\frac{\partial}{\partial M_x}\,,\qquad
    U_3=-2\frac{\partial}{\partial M_{x^3}}
    -4\frac{\partial^2}{\partial T_{x^2}\partial M_x}\,.
\end{equation}
The mixed term pairs a quadratic trace with a ground slot, giving $(-2)\cdot2$. Thus even one vector can produce $s^3$, so detecting three Pfaffians requires further information. For every $j$,
\begin{equation}
    U_jD=DU_j\,,\qquad U_j\rho=\rho U_j\,,\qquad
    I_n U_j c=[s^j](I_{n+1}c)|_s\,.
    \label{eq:Uint}
\end{equation}
The plane part of $\Delta$ integrates to zero and that of $\rho$ contains $\nu$. Integration over two odd variables commutes with the remaining differential. Integrating the other $2n$ components gives the last identity. The commutators are dimension independent since no empty $P$ occurs. Increasing the remaining dimension at fixed letters and endpoints makes evaluation injective by orthogonal invariant theory~\cite{Lehrer:2012}, proving the formal identities.

To compare with the covering, consider combinations $A$ of marked slots $\omega_1,\ldots,\omega_j$ (excluding the singleton $x$) and trace products $T$. With $\epsilon_n,T_n$ denoting evaluation on $n$ planes,~\eqref{eq:rank-evaluation} gives for $j\le n$
\begin{equation}
\mathcal E_n(\omega_1,\ldots,\omega_j;T)= \frac{\epsilon_n(\omega_1,\ldots,\omega_j,x^{\times(n-j)})}{(n-j)!}\,T_n\,,
\end{equation}
and zero for $j>n$. Only an unmarked $x$ can supply the linear term. Counting its positions cancels the factorial ratio and the two orientations give $[s]\mathcal E_{n+1}(A)|_s=2\mathcal E_n(A)$ as in~\eqref{eq:rankmap}.

For $A$ closed in the covering, choose $m\ge N$ above the fixed-excitation threshold and large enough for all slots. By~\eqref{eq:bridge}, a relative cycle $c_m$ satisfies $I_m c_m=\mathcal E_m(A)+Qb$ for some $b$. Extracting the linear term yields
\begin{equation*}
    2I_{m-1}\partial c_m
    =2\mathcal E_{m-1}(A)+Q\bigl([s]b|_s\bigr)\,.
\end{equation*}
Iterating gives $\partial^{m-N}c_m$ representing $\mathcal E_N(A)$ even below the threshold. Endpoints are flavour singlets, so we may rotate the chain \emph{after} restriction, which singles out $x$. Multiplication by a formally closed trace polynomial adds no joins.

In the notation of ref.~\cite{Miao:2026zyl}, $\GM_N^-$ is the span of three kinds of reflection-odd generalised monotones. The first, $\GM_N^{(1)}$, comprises evaluations of closed single-Pfaffian families and their flavour rotations. Multiplying by trace monotones, represented by formally closed trace polynomials $T$~\cite{Chang:2024zqi}, gives the second. Thus at every rank
\begin{equation}
    \GM_N^{(1)}\subseteq\Img_N,\qquad \GM_N^{(1)}\,[T_N]\subseteq\Img_N\,,
    \label{eq:GM1}
\end{equation}
with $\GM_N^{(1)}(W)=\Img_N(W)=H^-_N(W)$ for $N\ge N_{\rm cov}(W)$. The covering matters. In Chang's stable algebra defined by restriction from high rank~\cite{Chang:2026bil}, stable multi-traces have even parity. The first-kind family $\cX_N$ lies outside that image.

The third kind consists of families closed at every rank with an odd number of Pfaffians greater than one. Each Pfaffian contributes at least one power of $s$, killing the linear coefficient of such products. We call a class outside the span of all three kinds \emph{strongly fortuitous with respect to these families}~\cite{Miao:2026zyl}. It might still continue by direct contractions between volumes, whereas strong fortuity in the sense of Choi, Choi and Kim excludes all continuations~\cite{Choi:2026faq}.

\subsection{The converse and weak stability}
\label{sec:wstab}

Does every integrated class descend from a closed family at high rank? Requiring $\partial$ to be onto on auxiliary cohomology would be too strong. At $\Phi=(N+7,0,0)$ and ghost number $-2$ the one-vector cohomology drops from dimension one at rank two to zero at rank three. The rank-two representative is
\begin{equation}
    M_xM_{x^3}^2R_{x^2}-M_x^2M_{x^3}R_{x^4}
    +\tfrac13M_x^3R_{x^6}\,.
\end{equation}
Only $\Delta$ acts. The four endpoint pairings between $M_{x^{2j+1}}$ and $R_{x^{2k}}$ give $-4P_{x^{2j+2k+1}}$. The $P_{x^5}$ and $P_{x^7}$ terms cancel, leaving $-4M_{x^3}^2P_{x^3}=\rho(M_{x^3}^3)/3$ since $\rho M_{x^3}=-4P_{x^3}$. This proves relative closure. Both units of negative ghost number come from antifields, so the integral vanishes.

To verify the dimensions, take $V_i$ with $i$ antifields before quotienting and let $R_i^{\rm rel}$ be its subspace of $\rho$ relations. Write $r_i=\dim R_i^{\rm rel}$ and $a_i=\dim(R_i^{\rm rel}+\Delta V_{i+1})$. At two antifields the incoming columns and relations have rank $a_2$, and the outgoing rank is $a_1-r_1$. Evaluating these ranks gives
\begin{equation*}
\begin{array}{c|rrrrr|c}
N&\dim V_2&r_1&a_1&r_2&a_2&\dim V_2-a_2-(a_1-r_1)\\ \hline
2&20&10&17&8&12&1\\
3&20&10&18&8&12&0
\end{array}
\end{equation*}
Adjoining the displayed representative to the incoming columns and relations raises rank from $12$ to $13$, proving non-exactness.

To retain what integration sees, denote the $i$-antifield part of $K_n$ by $K_n^{(i)}$. Project onto the bottom complex,
\begin{equation}
    U_n^{\rm bot}=K_n^{(0)}/\Delta K_n^{(1)},\qquad \beta_n:H(K_n,D)\longrightarrow H(U_n^{\rm bot},Q),\quad [c]\longmapsto[c_0]\,.
    \label{eq:bottom}
\end{equation}
Indeed $Qc_0=-\Delta c_1$ and a boundary changes $c_0$ by $Qe_0+\Delta e_1$. Conversely, if $c_0=Qe_0+\Delta e_1$, subtracting $D(e_0+e_1)$ removes the bottom. Thus $\ker\beta_n$ consists of classes representable with zero bottom. Section~\OtherRef{app:schouten}{S4.1} proves the cochain isomorphism
\begin{equation}
 I_n: U_n^{\rm bot}\ \simeq\ \mathcal A_n^-\,,
 \label{eq:schouten}
\end{equation}
with the reflection-odd matter complex. Every odd matter cocycle therefore admits a formal representative solving the first closure equation. The factorisation
\begin{equation}
 H(K_n,D)\xrightarrow{\ \beta_n\ }H(U_n^{\rm bot},Q)\xrightarrow{\ \sim\ }H^-_n
\end{equation}
identifies $\ker\beta_n$ with the integration kernel and locates obstructions beyond the first equation in $\operatorname{coker}\beta_n$.

Call restriction \emph{weakly stable} at $n$ if every auxiliary class is a sum of a restriction by $\partial$ from $n+1$ and a class in $\ker\beta_n$. This requires only finitely many tests along the BMN tower $\Phi_n=\Phi+(n-N)e_x$, with $e_x=(1,0,0)$, ghost number $-p=-2J$ and $l=|\Phi|-p-N\ge0$. Set
\begin{equation}
 M=\max\{N,\Phi_y+\Phi_z+\lfloor l/2\rfloor\}\,,\qquad
 R_n=\tfrac12\varrho\colon \Img_{n+1}(\Phi_{n+1},p)\longrightarrow\Img_n(\Phi_n,p)\,.
 \label{eq:weak-finite}
\end{equation}
By~\eqref{eq:Uint}, $R_n I_{n+1}=I_n\partial$ on cohomology. Since $\ker I_n=\ker\beta_n$, weak stability is equivalent to surjectivity of $R_n$. For $n\ge M$,~\eqref{eq:bridge} and the charge bound on $d+r$ identify both images with the full odd spaces. As restriction matches Fock representatives by~\eqref{eq:rankmap}, $R_n$ is then an isomorphism, including odd $l$ where both spaces vanish.

If weak stability holds for $N\le n<M$, iterating the surjections gives
\begin{equation*}
 [c_N]=\partial^{M-N}[c_M]+[c']\,,\qquad \beta_N[c']=0\,.
\end{equation*}
The second term integrates to zero. At rank $M$, $I_Mc_M$ is cohomologous to a closed Fock family in the covering. Restricting it gives the converse to~\eqref{eq:GM1},
\begin{equation}
    \Img_N(\Phi,p)=\GM_N^{(1)}(\Phi,p)
    \qquad\text{if weak stability holds for }N\le n<M\,.
    \label{eq:R}
\end{equation}
Write $B_{\rm st}=\operatorname{im}(R_N\cdots R_{M-1})$, taking the empty product to be the identity. This is the stable image along $x$. Allowing flavour rotations gives
\begin{align}
 B_{\rm st}&\subseteq \GM_N^{(1)}(\Phi,p)\subseteq\Img_N(\Phi,p)\,,\nonumber\\
 0\le\dim\Img_N(\Phi,p)-\dim B_{\rm st}
 &\le\sum_{n=N}^{M-1}\dim\operatorname{coker}R_n\,.
 \label{eq:weak-defect}
\end{align}
Indeed restricting the domain of a linear map to a subspace of codimension $a$ reduces the image dimension by at most $a$. Iterate this observation without assuming injectivity below $M$.

The construction in section~\OtherRef{sec:R}{S4.2} preserves the prescribed bottom up to slots invisible at rank $N$. In sections~\OtherRef{app:lift-test}{S4.3} and~\OtherRef{app:weak-tests}{S4.4} we give a criterion in terms of bottom cohomology and prove weak stability in two charge ranges. The general converse remains open.

\section{Three Pfaffians}
\label{sec:threepf}

A product of three Pfaffians has excess at least $2N$, outside the fixed-excitation argument of~\eqref{eq:bridge}. Contracting two volume tensors into a determinant leaves one volume tensor but need not preserve formal closure (section~\ref{sec:integration}). We detect this obstruction on a single colour plane and propagate it to all ranks. The resulting family $F_N$ requires exactly three vectors. A family of scalar trace dressings has the same minimum, and at rank two we determine the entire missing flavour multiplet.

\subsection{The obstruction on one plane}
\label{sec:onplane}

At $N=1$ write the letters as $x\mathbb J,\ldots,f\mathbb J$. All commutators in~\eqref{eq:bmnsplit} vanish, so every polynomial in the seven coefficients is closed and none except zero is exact. A one-vector representative must close on formal words \emph{before} this substitution.

At fixed charge and ghost number a polynomial $h$ belongs to the one-vector image precisely when a chain $c\in\widetilde K_1$ and a relation source $w\in\widetilde K_2$ satisfy
\begin{equation}
    Dc=\rho w\,,\qquad I_1c=h\,.
\end{equation}
Since $D,\rho$ shift ghost number by $+1,-1$, respectively, $w$ has ghost number two above $c$. The first closure equation is $Qc_0+\Delta c_1=0$. To include $w$ in all higher equations, act on $(c,w)^T$ by
\begin{equation}
    A=(D\ \ -\rho)\,,\qquad B=(I_1\ \ 0)\,.
\end{equation}
Thus $B(\ker A)$ gives the accessible polynomials. For $\Phi=(2,2,2)$ and $2J=3$, length $|\Phi|-2J=3$ requires three distinct fermions or a field strength, a fermion and the complementary scalar. All four monomials are reflection odd. In order, they are
\begin{equation}
    abc\,,\qquad xaf\,,\qquad ybf\,,\qquad zcf\,.
\end{equation}
For $A$ enumerate weight-one chains and weight-two sources of ghost numbers $-3,-1$. With $i$ antifields, $\#P+2\#R=i$ and $\#M-\#R$ is the weight. Distribute letters among nonempty words and traces modulo graded cyclicity, reversal and graded exchange. Split letters by~\eqref{eq:bmnsplit}, join endpoints and act on sources by $-\rho$, which raises $i$ by one. For $B$ set antifields to zero and use $\mathbb J^2=-1$. Chains, sources and targets have lengths $3+i,5+i,4+i$ respectively, bounded by six. Their counts are
\begin{equation*}
\begin{array}{c|rrrr|r}
 i&0&1&2&3&\text{total}\\ \hline
 \text{chains}&24&285&531&174&1\,014\\
 \text{sources}&192&273&0&0&465\\
 \text{targets}&109&615&477&0&1\,201
\end{array}
\end{equation*}
Eliminating over $\Q$ gives
\begin{equation}
    \operatorname{rank} A=810\,,\qquad
    \operatorname{rank}\binom{A}{B}=813\,.
\end{equation}
By rank--nullity the difference is $\dim\ker A-\dim(\ker A\cap\ker B)=\dim B(\ker A)$. In this basis
\begin{equation}
    B(\ker A)=\mathrm{rowspan}
    \begin{pmatrix}1&0&0&1\\0&1&0&-1\\0&0&1&-1\end{pmatrix}.
\end{equation}
Writing $[w]$ for coefficient extraction, the normal to this hyperplane gives
\begin{equation}
    \mathcal D_1=-[abc]+[xaf]+[ybf]+[zcf]\,.
    \label{eq:D1}
\end{equation}
Thus $\mathcal D_1(ybf)=1$ excludes $ybf$. Two certificates establish the hyperplane independently of the ranks. First take the three cyclic permutations of $(x,y,z)$ and $(a,b,c)$ in
\begin{equation}
 c_x=\tfrac14(T_{fx}+T_{bc})(M_a+M_yP_z).
 \label{eq:short-lifts}
\end{equation}
Graded cyclicity closes the trace. Since $\Delta(M_yP_z)=M_{[y,z]}=-QM_a$ and no join crosses the trace, $Dc_x=0$ even before quotienting. On the plane $T_{fx}+T_{bc}=-2(fx+bc)$ and $I_1M_a=-2a$, so $c_x$ integrates to $abc+xaf$. Hence $c_z,c_x-c_z,c_y-c_z$ realise the three rows with four, eight and eight terms.

Conversely the rational row $\ell$ described in section~\OtherRef{sec:checks}{S6} has $43,78,6$ nonzero entries in target degrees $0,1,2$ and satisfies
\begin{equation}
    \ell A = (-1,\,1,\,1,\,1)\,B\,.
\end{equation}
For instance, $D(T_{fx}M_a)=2(T_{bxy}+T_{cxz})M_a-2T_{fx}M_{yz}$. The entries $4,-2,0$ on these terms give $4$, consistent with $I_1(T_{fx}M_a)=4xaf$. On chain and source columns $v_i,w_i$ of antifield number $i$ the identity reads
\begin{equation*}
 \ell_i Qv_i+\ell_{i-1}\Delta v_i=\delta_{i0}\mathcal D_1(I_1v_i),
 \qquad \ell_{i+1}\rho w_i=0\,,
\end{equation*}
with absent rows zero. This identity holds on all $1\,479$ columns. Thus $\mathcal D_1(I_1c)=\ell A(c,w)=0$ for every relative cycle, proving $B(\ker A)=\ker\mathcal D_1$.

To carry the obstruction to arbitrary rank, we need a product that restricts to $ybf$ on one plane. We rotate one scalar Pfaffian and translate the other two once and twice, respectively. The second translation includes a two-slot term at $N>1$ as in~\eqref{eq:example}. Place the even source $t$ and independent odd sources $e,\alpha,\gamma$ on the left. Here $M_i$ denote deformed matrices, distinct from word contractions $M_w$, and $\xi_i$ their connections.
\begin{align}
    (M_1,\xi_1)&=(x+ty,\,0),\nonumber\\
    (M_2,\xi_2)&=(x-eb,\,ez),\nonumber\\
    (M_3,\xi_3)&=(x+\alpha c-\gamma b-\alpha\gamma f,\,\alpha y+\gamma z+\alpha\gamma a),\nonumber\\[2mm]
    F_N&=[t\,e\,\alpha\,\gamma]\;\Pf M_1\,\Pf M_2\,\Pf M_3\,.
    \label{eq:FNthree}
\end{align}
For~\eqref{eq:BV} the first pair closes since $Qx=Qy=0$. The second has $QM_2=eQb=e[z,x]=[\xi_2,M_2]$ and $Q\xi_2=\xi_2^2=0$. For the third,
\begin{equation}
    \xi_3^2=\alpha\gamma[y,z]=\alpha\gamma Qa=Q\xi_3\,.
\end{equation}
The $[a,x]$ term and the two cross terms give precisely the field-strength variation,
\begin{equation*}
    [\xi_3,M_3]=-\alpha[x,y]+\gamma[z,x]
     -\alpha\gamma\bigl([x,a]+[y,b]+[z,c]\bigr)=QM_3\,.
\end{equation*}
Each Pfaffian therefore closes separately. In the divided-power convention of section~\ref{sec:gm}, $2^{3N}F_N$ is a family of the third kind. The three charge shifts from $(3N,0,0)$ are $(-1,1,0),(0,0,1),(0,1,1)$, the last the same for $f$ and the two slots $c,b$. Thus $\Phi=(3N-1,2,2)$ and $2J=3$.

At $N=1$, $\Pf(s\mathbb J)=s$ selects $ty,-eb,-\alpha\gamma f$. The minus signs cancel and $b$ crosses two sources without a sign, giving $F_1=ybf$.

On a spectator plane~\eqref{eq:plane} each $M_i$ acquires the block $s\mathbb J$, so
\begin{equation}
    F_{n+1}\big|_s = s^3\,F_n\,.
\end{equation}
By~\eqref{eq:Uint}, extracting $[s^3]$ acts by $U_3$ on one-vector representatives and commutes with $Q$. Iterating on $N-1$ spectator planes therefore gives a functional
\begin{equation}
    \mathcal D_N(h)=\mathcal D_1\bigl([s_2^3\cdots s_N^3]\,h|_{s_2,\ldots,s_N}\bigr)\,.
\end{equation}
It annihilates boundaries and all closed one-vector integrals and satisfies $\mathcal D_N(F_N)=1$. Since the product is reflection odd,
\begin{equation}
    [F_N]\in \GM_N^-\setminus \Img_N \qquad\text{for every } N\ge 1\,.
\end{equation}
This separates the family from both a single excited Pfaffian and its dressings by trace monotones, which lie in $\Img_N$ by~\eqref{eq:GM1}.

\subsection{Products and the relative relations}
\label{sec:kbranes}

To combine integrals, introduce $k$ odd vectors $\chi_a$ with even antifields $u_a$. The auxiliary flavour $a=1,\ldots,k$ is independent of physical flavour. The join pairs matching auxiliary labels,
\begin{equation*}
    \Delta=\sum_{a=1}^k\sum_{i=1}^{2N}
    \partial_{\chi_{a,i}}\partial_{u_{a,i}}\,.
\end{equation*}
Words may link different labels. Even an empty word can then give
\begin{equation}
    m_{ab}=\chi_a^T\chi_b\,,\qquad a<b\,.
\end{equation}
For equal labels antisymmetry gives zero. Retain the $m_{ab}$, traces and nonempty words with any $\chi,u$ endpoints. The other empty modes are
\begin{equation}
    Y_{ab}=\chi_a^Tu_b ,\qquad Z_{ab}=u_a^Tu_b\,.
\end{equation}
Let $\Pi$ delete all monomials containing $Y$ or $Z$. We keep their actions on chains via the cross term of the join. For a generator $W$ and chain $v$ this term and the odd BV bracket are
\begin{align}
 \mathsf B(W,v)&=\Delta(Wv)-(\Delta W)v-(-1)^{|W|}W\Delta v,\notag\\
 \{W,v\}_{\rm BV}&=(-1)^{|W|}\mathsf B(W,v).
 \label{eq:cross}
\end{align}
Exactly one endpoint of $v$ participates, giving a derivation in $v$. Write $L_W=\{W,\cdot\}_{\rm BV}$ and suppress the colour index. Since $m_{ab}=-m_{ba}$ and $Z_{ab}=Z_{ba}$, endpoint differentiation gives
\begin{equation*}
\begin{array}{c|cc}
 W&L_W\chi_c&L_W u_c\\ \hline
 Y_{ab}&\delta_{bc}\chi_a&-\delta_{ac}u_b\\
 m_{ab}&0&\delta_{ac}\chi_b-\delta_{bc}\chi_a\\
 Z_{ab}&\delta_{ac}u_b+\delta_{bc}u_a&0
\end{array}
\end{equation*}
Thus $L_Y=-\mathsf B(Y,\cdot)$ relabels fields and antifields dually, while $L_Z=\mathsf B(Z,\cdot)$. Shifting parity makes the bracket even, with $Y$ even and $m,Z$ odd. These are the dual diagonal and the skew and symmetric off-diagonal blocks of the periplectic Lie superalgebra $\mathfrak p(k)$ preserving the odd endpoint pairing. Half the change in field excess grades $Y,m,Z$ by $0,+1,-1$.

Berezin saturation at zero antifields requires $2N$ fields of each flavour. The join removes one field and one antifield of the same flavour, preserving
\begin{equation}
    \#\chi_a-\#u_a = 2N
\end{equation}
for every $a$. Quotient by the span of $\Pi\mathsf B(Y_{ab},v)$ for $a\ne b$ and $\Pi\mathsf B(Z_{ab},v)$ for $a\le b$, with retained sources $v$ of the required input weight. For one vector $\mathsf B(u^Tu,v)=\rho v$ recovers section~\ref{sec:integration}.

To check compatibility with $D$, temporarily allow all empty modes with $\tr 1=2N$. Since $Q$ is a derivation, replacing $\Delta$ by $D$ in~\eqref{eq:cross} leaves $\mathsf B$ unchanged. Then $D^2=0$ gives
\begin{equation*}
 D\mathsf B(W,v)=-\mathsf B(DW,v)-(-1)^{|W|}\mathsf B(W,Dv).
\end{equation*}
The first term vanishes for $Y,Z$ because
\begin{equation}
    DY_{ab}=2N\,\delta_{ab},\qquad DZ_{ab}=0\,.
\end{equation}
Both $D$ and $Y$ preserve retained contractions. Only a $Z$-action on $m$ can produce discarded terms, e.g.\ $\mathsf B(Z_{ab},m_{ab})=Y_{bb}-Y_{aa}$ for $a<b$. Each such term is $Y_{cd}v$ with $v$ retained, so
\begin{equation}
    \Pi D(Y_{cd}v)=2N\,\delta_{cd}\,v+\Pi\mathsf B(Y_{cd},v)\,.
\end{equation}
For $c\ne d$ this is a relation. For $c=d$, $Y_{cc}$ is neutral and $\mathsf B(Y_{cc},v)$ equals minus the flavour-$c$ excess times $v$. The weight $2N$ thus cancels the loop, proving descent.

At zero antifields the $Z$ relations vanish and each off-diagonal $Y$ relation becomes a Berezin total derivative. Integration over all $2Nk$ fields is therefore a chain map by~\eqref{eq:chainmap}, of reflection parity $(-1)^k$ from the $k$ orientations. Write its cohomology image as $\Img_N^{(k)}$, with $\Img_N^{(1)}=\Img_N$ and $\Img_N^{(0)}$ given by closed formal traces. Arbitrary Taylor letters are allowed. Nonnegative conserved derivative degrees isolate the BMN summand at zero. For a nonzero class of definite parity set
\begin{equation}
 k_{\min}(h)=\min\{k\ge0\mid h\in\Img_N^{(k)}\}.
\end{equation}
Closure is imposed before matrix evaluation. Section~\ref{sec:oddcomplete} ensures existence.

Disjoint labels forbid cross joins. The differential obeys the graded product rule, relations persist under multiplication and integrals factorise. Hence
\begin{equation}
    \Img_N^{(k)}\subseteq\Img_N^{(k+2)},\qquad \Img_N^{(k)}\,\Img_N^{(l)}\subseteq\Img_N^{(k+l)}\,.
    \label{eq:stacks}
\end{equation}
For the first inclusion multiply by the closed state on two new flavours
\begin{equation}
    V_{ab}=\frac{(-1)^N}{(2N)!}\,m_{ab}^{2N}\,.
\end{equation}
All $(2N)!$ permutations contribute equally. Grouping fields by flavour gives $(-1)^{N(2N-1)}=(-1)^N$, so $V_{ab}$ integrates to one.

Use disjoint labels for the three exponential representatives~\eqref{eq:BV} in~\eqref{eq:FNthree}. The coefficient of $t\,e\,\alpha\,\gamma$ closes and integrates to $F_N$. Reflection excludes even $k$, $\mathcal D_N$ excludes $k=1$ and the vacuum pairs give
\begin{equation}
    [F_N]\in\Img_N^{(k)}\quad\Longleftrightarrow\quad k=3,5,7,\ldots \qquad (N\ge 1)\,.
\end{equation}

\subsection{Trace dressings}
\label{sec:dressings}

Let $P$ be a nonzero polynomial, homogeneous in length, in
\begin{equation}
    T_{2j}=\tr x^{2j},\qquad 1\le j\le N-1\,.
\end{equation}
These traces are formally closed and endpoint free, so $PF_N$ has a three-vector lift. Under the restriction of section~\ref{sec:onplane} the top spectator degree of $P$ comes from
\begin{equation}
    T_{2j}\longmapsto 2(-1)^j\sum_{i=2}^{N} s_i^{2j}\,.
\end{equation}
For $q_i=s_i^2$ the power sums $p_j=\sum_{i=2}^N q_i^j$ have Vandermonde Jacobian
$\det(jq_i^{j-1})=(N-1)!\prod_{2\le i<h\le N}(q_h-q_i)$, hence are algebraically independent. Choose a spectator monomial $\prod s_i^{d_i}$ with nonzero coefficient $c$ after substitution. Its degree equals the length of $P$, so no first-plane trace contributes. Since $F_{n+1}|_s=s^3F_n$,
\begin{equation*}
    \Bigl[\prod_{i=2}^N s_i^{d_i+3}\Bigr]\,(PF_N)\big|_{s_2,\ldots,s_N}=c\,F_1\,.
\end{equation*}
Applying $\mathcal D_1$ gives $c$, excluding a one-vector representative by~\eqref{eq:Uint}. Different lengths have different charges. We obtain a graded injection with length shift $3N$,
\begin{equation}
    \Q[T_2,T_4,\ldots,T_{2N-2}] \longrightarrow \Img_N^{(3)}/\Img_N,\qquad P\longmapsto[PF_N]\,,
\end{equation}
where brackets denote the class modulo $\Img_N$. Counting powers $r_j$ of $T_{2j}$ gives the length series
\begin{equation}
    \sum_{r_1,\ldots,r_{N-1}\ge0}\tau^{3N+\sum_{j=1}^{N-1}2jr_j}
    =\tau^{3N}\prod_{j=1}^{N-1}(1-\tau^{2j})^{-1}\,.
\end{equation}
Thus infinitely many classes require exactly three vectors at $N\ge2$. The next spectator power sum depends on its predecessors, so this test stops at $T_{2N-2}$. For instance, $T_2^2-2T_4$ restricts to $8s_2^2s_3^2$ on two spectators and vanishes on one.

\subsection{Perturbative survival of the product}
\label{sec:product-lift}

Although $F_N$ lies outside~\eqref{eq:main-threshold}, its factors have bounded excitation. Write
\begin{equation}
 A_1=[t]\Pf M_1,\qquad A_2=[e]\Pf M_2,\qquad
 A_3=[\alpha\gamma]\Pf M_3 .
\end{equation}
Their $(B,l)$ are $(1,0),(1,0),(2,0)$ respectively. For $N\ge2$, section~\ref{sec:survival} gives lifts $\widehat A_i$ in the perturbative relative complex excluding the constant ghost, assuming equal simple-factor couplings at $N=2$. By~\eqref{eq:marked-leibniz}, the marked product~\cite[theorem~6.3]{Li:2026eub} gives a closed cochain
\begin{equation}
 (\widehat A_1\star\widehat A_2)\star\widehat A_3
     = F_N+O(\hbar).
\end{equation}
The sign follows from source order in~\eqref{eq:FNthree}. Only the Leibniz rule for this parenthesisation is needed. The leading class is detected by $\mathcal D_N$ and admits no incoming differential since $n_+=n_-=0$ in~\eqref{eq:target-window}. Rank one is free. The dressings also survive in the perturbative twist by marked multiplication, since for each $\tr x^{2j}$ an order-$k$ target with $k>0$ would require $t_2=t_3=-k$. The minimum $k_{\min}=3$ concerns only the classical leading term.

\subsection{A flavour multiplet in \texorpdfstring{$\mathrm{SO}(4)$}{SO(4)}}
\label{sec:misses}

At $N=2$, level $2|\Phi|=18$, $2J=3$ and $L=6$, ref.~\cite[section~4.2]{Miao:2026zyl} found a missing $[3,0]$ multiplet among graviton products with one Pfaffian factor. We can now determine the full image of formally closed one-vector integrals at these charges. Put $X\mathbb J,Y\mathbb J,Z\mathbb J$ for the scalars on plane two, with all other entries there zero. Apply $\mathcal D_1$ on plane one and retain the cubic in $(X,Y,Z)$. The proof of~\eqref{eq:Uint} applies coefficient by coefficient since all commutators vanish on the spectator plane. Each coefficient therefore kills one-vector integrals. Boundaries vanish on both planes.

This map intertwines $\mathrm{SU}(3)$ actions. At first-plane degree six and $2J=3$, $abc$ is the determinant of the dual triplet and the remaining terms pair a triplet with its dual times the singlet $f$. The output lies in the symmetric cube of the scalar triplet. The $X^3$ coefficient on $F_2$ is one by~\eqref{eq:FNthree}. Irreducibility therefore gives a copy of $[3,0]$ in $\Img_2^{(3)}/\Img_2$, with the ten permutations of $(5,2,2),(4,3,2),(3,3,3)$ counted once each.

For an independent upper bound on the quotient, the two commuting $\mathfrak{su}(2)$ ideals of $\so(4)$ give a tensor product of classical BMN cohomologies. Reflection exchanges them, so
\begin{equation}
    H^-_2 \cong \bigl(H_{\mathrm{SU}(2)}\otimes H_{\mathrm{SU}(2)}\bigr)^{\rm antisym}\,.
\end{equation}
Here we take the $-1$ eigenspace of $v\otimes w\mapsto(-1)^{|v||w|}w\otimes v$. We compare this dimension with explicit one-vector integrals.

For numerical checks subtract $(2,2,2)$ from the three dominant charges above to select spectator monomials. Rescale each component separately, preserving its kernel. Equivariance refers to the unscaled map.
\begin{equation}
    \mathsf Y_{522}=\frac{\mathcal D_1[X^3]}{448}\,,\qquad
    \mathsf Y_{432}=\frac{\mathcal D_1[X^2Y]}{1728}\,,\qquad
    \mathsf Y_{333}=\frac{\mathcal D_1[XYZ]}{1024}\,.
\end{equation}
Cartan restriction of the ordered contraction~\eqref{eq:slotorder} gives $\mathsf C(\epsilon(u,v))=4(u_1v_2+u_2v_1)$ from the two slot assignments and two orientations per plane. Hence
\begin{align*}
    \mathsf Y_{522}\,\mathsf C\bigl(\epsilon(x,z)\epsilon(x,c)[\epsilon(b,c)+\epsilon(x,f)]\bigr)&=1/7,\\
    \mathsf Y_{432}\,\mathsf C\bigl([\epsilon(y,b)-\epsilon(x,a)] [\epsilon(z,c)-\epsilon(x,a)]\epsilon(x,c)\bigr)&=-1/27,\\
    \mathsf Y_{333}\,\mathsf C\bigl(\epsilon(z,z)\epsilon(y,c)[\epsilon(b,c)+\epsilon(x,f)]\bigr)&=1/8\,.
\end{align*}
The unscaled values are $64,-64,128$. The first product leaves $64zcf$ on plane one. In the second, $(Yb)(-Xa)(Xc)$ gives $X^2Yabc$, with negative pairing. Identical $z$ slots double the last coefficient. Closure follows from bilinear invariance, e.g.\ $\epsilon(x,[x,y])=0$ and $\epsilon(y,[z,x])=\epsilon(x,[y,z])$, and from the twice translated Pfaffian for the two-fermion and field-strength combination. In particular~\eqref{eq:FNthree} gives
\begin{equation*}
    F_2=-\tfrac{1}{64}\epsilon(x,y)\epsilon(x,b)
    \bigl[\epsilon(c,b)-\epsilon(x,f)\bigr]\,,
    \qquad \mathsf Y_{522}\mathsf C(F_2)=\tfrac{1}{448}\,.
\end{equation*}

To bound $\dim\Img_2$ from below, polarise $\Pf x$, $\tr x^2$ and $\tr x^4$. Applying subsets of the odd translations $D_i$ of section~\ref{sec:pfaffian-reps} to each factor separately gives the multiplets $P,T_2,T_4$. The scalar seeds on two planes are proportional to $x_1x_2$ and $x_1^j+x_2^j$ for $j=2,4$. For $P_0=\Pf x$ we have $D_1P_0=0$ and
\begin{equation}
    [e]\Pf M_2=-D_3P_0,\qquad [\alpha\gamma]\Pf M_3=-D_2D_3P_0\,.
\end{equation}
Flavour rotations give the remaining first derivative and polarise $x$. Anticommutation moves $D_1$ to the right in the triple derivative, killing it. This supplies one-vector representatives of all Pfaffian descendants. Four letters remain for closed traces, either two quadratic or one quartic. Expand these products and the three-vector products $P^3$ in Cartan monomials, order the odd variables and take column ranks over $\Q$. Since boundaries vanish there, the ranks in table~\ref{tab:so4} give lower bounds on class counts.

\begin{table}[htbp]
\centering
\begin{tabular}{@{}crrrrrrr@{}}
\toprule
$\Phi$ & $(0,3)$ & $(1,2)$ & $\dim H^-_2$ & $PT_2T_2$ & $+PT_4$ & $P^3$ & Combined\\
\midrule
$(6,2,1)$ &2&3&5&4&5&1&5\\
$(5,3,1)$ &3&7&10&9&10&4&10\\
$(5,2,2)$ &9&15&24&20&23&8&24\\
$(4,4,1)$ &4&8&12&11&12&6&12\\
$(4,3,2)$ &13&25&38&34&37&17&38\\
$(3,3,3)$ &16&35&51&47&50&25&51\\
\bottomrule
\end{tabular}
\caption{Odd $\mathrm{SO}(4)$ cohomology at $|\Phi|=9$, $2J=3$. Columns $(0,3)$ and $(1,2)$ give the two spin splits. The $+PT_4$ column includes $PT_2T_2$. The last two give the ranks of $P^3$ alone and of all three families together. The other six dominant weights vanish.}
\label{tab:so4}
\end{table}

To compute the $(0,3)$ and $(1,2)$ columns, sum products of the two simple-factor dimensions over charge splittings. The unequal spins leave one copy of each unordered split after graded antisymmetrisation. In each factor contract the adjoint three-vectors with metrics and, at odd length, one alternating tensor. Expanding in components removes colour identities. The spin-character multiplicity of weight zero minus that of weight one checks completeness. With commutators in~\eqref{eq:bmnsplit} realised by cross products, subtract the incoming and outgoing ranks over $\Q$ from the middle dimension. Sources have at most six letters.

For $(5,2,2),(4,3,2),(3,3,3)$ the totals $24,38,51$ equal the combined Cartan ranks. The $+PT_4$ column falls short by one in each case, precisely the obstruction above. Thus at each weight
\begin{equation}
    \dim H^-_2-\dim\Img_2=1\,,\qquad H^-_2=\Img_2^{(3)}\,.
\end{equation}

One Pfaffian with trace dressings already spans all classes at $(6,2,1),(5,3,1),(4,4,1)$. Thus three vectors exhaust the odd cohomology. Summing over permutations,
\begin{align}
 \dim H^-_2&=6\cdot5+6\cdot10+3\cdot24+3\cdot12+6\cdot38+51=477\,,\nonumber\\
 \dim\Img_2&=477-(3+6+1)=467\,,\qquad H^-_2/\Img_2\simeq [3,0]\,.
 \label{eq:full-cube}
\end{align}
Indeed $\Img_2$ is a flavour subrepresentation and the ten missing weights, shifted by $-(2,2,2)$, give exactly the symmetric cube character. These one-vector products are single-Pfaffian families with trace dressings, so the one-vector and covering images coincide here. Their stable preimages prove weak stability by~\eqref{eq:schouten} and section~\OtherRef{app:finite-tests}{S4.5}. See section~\OtherRef{sec:checks}{S6} for the independent counts.

We can test the same obstruction at higher spin. At level $20$, $\epsilon(x,x)[\epsilon(b,c)+\epsilon(x,f)]^2$ has $\Phi=(6,2,2)$, $2J=4$ and $X^3$ coefficient $(8x)(4f)^2=128\,xf^2$. To bring this coefficient from $(3,2,2)$ to $(2,2,2)$ while preserving closure use the odd derivation
\begin{equation}
    \delta_a f = a,\qquad \delta_a c = y,
\end{equation}
zero on every other letter and all endpoints. The second substitution ensures anticommutation with $Q$ since
\begin{equation}
    \{\delta_a,Q\}f = [y,z]+[z,y]=0\,.
\end{equation}
It respects the endpoint operations and sends $128\,xf^2$ to $256\,xaf$, detected by~\eqref{eq:D1}. Each factor admits a one-vector lift, so the product requires exactly three vectors. Section~\ref{sec:O24three} treats a level-$24$ class invisible on the Cartan.

\section{A uniform bound at fixed spin}
\label{sec:oddcomplete}

The factorisation of $F_N$ gives a three-vector representative. For a general class we can bound the number of auxiliary vectors using spin alone. The reason is that a classical variation splits one letter into two at fixed Taylor degree. Adding scalar spectators increases the number of colour indices but leaves the number of successive corrections unchanged.

In the BMN sector a polynomial of length $L$ and charge $\Phi$ has $p=|\Phi|-L=2J$, counting one unit per fermion and two per field strength. One vector for the volume tensor and $p$ pairs for the corrections give
\begin{equation}
    \Img_N^{(4J+1)}(\Phi,2J)=H^-_N(\Phi,2J)\qquad(N\ge1)\,.
    \label{eq:oddcomplete}
\end{equation}

To include holomorphic derivatives, we work over $\C$ with $Q=Q_0$. Let $h$ be a closed $\mathrm{SO}(n)$ invariant of length $L$ and absolute multidegree $\Gamma$ in the ghost-free Taylor letters of~\eqref{eq:Q0}. Here and in appendix~\ref{sec:unitary}, $n$ counts colour components. For reflection parity $(-1)^\varepsilon$, $\varepsilon\in\{0,1\}$, take $n=2N$ if $\varepsilon=1$ and any $n\ge1$ if $\varepsilon=0$, using $n$ in the weights and empty loops of section~\ref{sec:kbranes}. In odd dimension every reflection differs from the central inversion by a gauge transformation, so all adjoint invariants are even. Set
\begin{equation}
    d(\Psi_{k;S})=k_++k_-+|S|\,,\qquad
    p=|\Gamma|-L=\sum_{\text{letters}} d-L\,,\qquad
    k_{\rm aux}=2p+\varepsilon\,.
    \label{eq:jetbound}
\end{equation}
Then there is a chain $C$ on $k_{\rm aux}$ vectors with at most $p$ antifields such that $DC=0$ before imposing the relative relations and $IC=h$ as polynomials. Reflection commutes with $Q$, so projecting representatives to definite parity gives surjectivity on classical cohomology. Injectivity and perturbative lifting remain separate questions.

In~\eqref{eq:excitation} we have $p=t_1+B-l=J_1+J_2=2J$ by~\eqref{eq:charges-rel}. A letter has ghost number $1-d$ but Grassmann parity $1+|S|$ modulo two. We use the latter for signs throughout. In particular $\lambda_\pm$ are odd of ghost number zero.

Write $C=\sum_{i=0}^p C_i$ by antifield number. Only $C_0$ contributes to $IC$, and the higher terms cancel variations that vanish only upon integration. Since $Q$ preserves antifield number and $\Delta$ lowers it by one, formal closure requires
\begin{equation}
    \Delta C_{i+1}=-Q C_i\,,\qquad 0\le i<p\,,\qquad Q C_p=0\,.
    \label{eq:ladder}
\end{equation}
At step $i$ the $L+i$ matter letters have total degree $L+p$ and ghost number $i-p$. Thus $C_p$ contains only degree-one letters $\phi_j,\lambda_\pm$, all closed. The task is to solve the $p$ join equations for arbitrary $L$.

\subsection{From a colour identity to a boundary}
\label{sec:fromcolour}

The first variation integrates to zero in colour dimension $n$. To express it as a formal join we first separate colour contractions from the symmetries of the letters. At length $L+i$ there are $s=2(L+i)$ lower letter indices and as many upper indices from inverse metrics and, for $\varepsilon=1$, an orientation vector. Represent the two sets of slots by independent even covectors $R_i$ and vectors $S_j$, working multilinearly in these labels.

Take $p$ pairs of independent odd variables $\bar\xi_a,\xi_a$, a covector and a vector. Only $\bar\xi_a$ has an antifield, the even vector $u_a$. With juxtaposition denoting colour pairing and odd derivatives acting from the left, the evaluations and join are
\begin{equation}
    \begin{gathered}
    x_{ij}=R_i S_j\,,\quad m_{ae}=\bar\xi_a\xi_e\,,\quad
    \alpha_{aj}=\bar\xi_a S_j\,,\quad \beta_{ia}=R_i\xi_a\,,\quad b_{ia}=R_i u_a\,,\\
    \Delta=\sum_{i,a}\partial_{b_{ia}}
       \left(\sum_j x_{ij}\partial_{\alpha_{aj}}
             +\sum_e\beta_{ie}\partial_{m_{ae}}\right)\,.
    \end{gathered}
    \label{eq:oddslots}
\end{equation}
Before evaluation $x,m,b$ are independent even variables and $\alpha,\beta$ independent odd ones. The slot variables $x,b$ are distinct from the matter letters. A join removes $u_a$ and $\bar\xi_a$, either connecting two slots by $\Delta(b_{ia}\alpha_{aj})=x_{ij}$ or leaving a row paired with an unbarred field by $\Delta(b_{ia}m_{ae})=\beta_{ie}$ (fixed indices). The odd operators in parentheses anticommute, so $\Delta^2=0$.

For independent changes of basis of the barred and unbarred flavours, select the character $\det^n\otimes\det^n$, with antifields dual to the barred fields. The join preserves this subspace since it contracts dual indices. Rescaling one flavour gives an excess of $n$ fields over antifields. The determinant condition also fixes the transformation under changes of basis that mix flavours.

In degree $i=\deg b$ we need to recognise which cycles are joins. For $s\le p$ integration identifies $H_0(\Delta)$ with evaluated contractions and the higher homology vanishes~\cite{LLCbranes}. Applying this result at the largest slot count $s=2(L+p)$ would cost $4|\Phi|+1$ vectors in the odd BMN sector. Ref.~\cite{BGtwo} compares the two-sided relative complex with a truncated determinantal resolution. Here only the barred flavours have antifields. We can allow arbitrary $s$ because~\eqref{eq:ladder} only requires exactness below degree $p$.

For $s\ge0$ and $n,p\ge1$, take the determinant character in~\eqref{eq:oddslots}. Evaluate in colour dimension $n$, set the antifields to zero and integrate the $p$ pairs. On the multilinear component this gives
\begin{equation}
    H_0(\Delta)\simeq
       \left(\C[x_{ij}]/I_{n+1}(x)\right)_{\rm multilinear}\,,
       \qquad H_i(\Delta)=0\quad(1\le i<p)\,,
    \label{eq:oddtruncated}
\end{equation}
where $I_{n+1}(x)$ is generated by the $(n+1)$-minors. Both statements survive projection to prescribed row and column symmetries, since permutations commute with the join and evaluated integration. Appendix~\ref{sec:unitary} derives~\eqref{eq:oddtruncated} and identifies the first possible positive homology. The isomorphism at degree zero supplies $C_1$. Vanishing in degrees $1,\ldots,p-1$ supplies the remaining terms, even if $H_p(\Delta)$ is nonzero.

\subsection{Construction of the chain}
\label{sec:buildchain}

To apply~\eqref{eq:oddtruncated} we first need an identity for independent slots. Write each letter with two lower indices as in section~\ref{sec:slot-filtration}. For $\varepsilon=1$ introduce an odd vector $\vartheta$ and multiply $h$ by
\begin{equation*}
    \omega(\vartheta)=\vartheta^1\cdots\vartheta^n
       =\frac1{n!}\epsilon_{i_1\ldots i_n}\vartheta^{i_1}\cdots\vartheta^{i_n}\,.
\end{equation*}
Orient the measure so that $\omega$ integrates to one. The product $\omega h$ is reflection even, hence a sum of metric contractions~\cite{Lehrer:2012,LehrerZhangSO}. Equivalently, contracting the two volumes gives a determinant of Kronecker deltas. A symmetric metric kills a pair of identical odd vectors, so $n$ letter indices must meet $\vartheta$. For $\varepsilon=0$ omit $\vartheta$ and start with $h$. In both cases $L-\varepsilon n/2$ inverse metrics pair the remaining indices.

For $p=0$ this expression already closes formally. Zero vectors means a trace polynomial, to which one may append the vacuum pair $(-1)^{n(n-1)/2}m_{ab}^n/n!$ in the order of section~\ref{sec:kbranes}. Henceforth let $p>0$. Replace every inverse metric by a common contravariant symmetric variable $G$ to obtain a $\mathrm{GL}(n)$ invariant $\widetilde h$. Define the splitting
\begin{equation*}
    Q_G\Psi=\Psi G\Psi\,,\qquad
    (A G B)_{ij}=\sum_{r,t}A_{ir}G^{rt}B_{tj}\,.
\end{equation*}
It fixes $G$ and the auxiliary variables. The odd skew $\Psi$ and symmetric $G$ give $(\Psi G\Psi)^T=-\Psi G\Psi$, and associativity gives $Q_G^2=0$. At $G=1$, $Q_G\widetilde h$ evaluates to zero by $Qh=0$. Every invertible symmetric $G$ over $\C$ is congruent to the identity, so covariance and polynomiality extend the vanishing to all $G$.

To polarise the expression at length $L+i$, define $P_i$ separately at each letter content. Alternate each lower pair and average exchanges of identical letters with Grassmann signs. On the upper slots symmetrise within and among the $L+i-\varepsilon n/2$ metric pairs and alternate the $\varepsilon n$ slots for $\vartheta$. The normalised averages are idempotent since pair permutations preserve the internal symmetries. Explicitly, replace $r$ copies of a letter $A$ by $\sum_\nu t_\nu A_\nu$ and extract $[t_1\cdots t_r]/r!$, with ordinary skew tensors $A_\nu$ and left parameters of the parity of $A$. Polarise $G$ and $\vartheta$ in the same way.

Different splittings can give the same output content. Polarise their \emph{sum} in $Q_G\widetilde h$. Skew tensors are spanned by $R_i\otimes R_j-R_j\otimes R_i$ and symmetric ones by $S_k\otimes S_l+S_l\otimes S_k$. Thus the projected identity holds on independent slots, hence on every matrix $x_{ij}=R_iS_j$ of rank at most $n$. Testing at $G=1$ alone would not justify this step.

Averaging identifies the quotient by signed permutation relations with the projected space. Each split replaces a letter by $A G B$ with the outer indices fixed. The sum of splits of one letter is skew in these indices and the sum over occurrences obeys graded Leibniz. For the labelled sum $\mathcal Q_i$ with signs~\eqref{eq:Q0-components} this gives
\begin{equation*}
    P_{i+1}\mathcal Q_i P_i=P_{i+1}\mathcal Q_i\,.
\end{equation*}
We may therefore average after splitting, and $Q_G^2=0$ still holds. The join acts only on auxiliary ends and commutes with $P_i$. If the target already has the required symmetries, $\Delta(P_i B)=P_i\Delta B=\Delta B$, so a projected preimage suffices.

Put the slot variables before the matter coefficients. The flavour weights give slot parity $\deg\alpha+\deg\beta\equiv i\bmod2$, so the matter split carries $(-1)^i$. The join lowers $i$ by one and the two orders reconnect the same labels. Hence $\Delta Q_G+Q_G\Delta=0$.

Order pairs first by flavour and then by colour, each barred component immediately before its unbarred partner. In this order $(\det m)^n$ integrates to $Z_p(n)$ (appendix~\ref{sec:unitary}). With projections understood, take
\begin{equation*}
    C_0=\frac{(-1)^{np(np+1)/2}}{Z_p(n)}(\det m)^n\widetilde h\,,
    \qquad Z_p(n)=\prod_{a=0}^{p-1}\frac{(n+a)!}{a!}\,.
\end{equation*}
The determinant supplies both flavour characters and the sign converts to vector order below. By polarisation $Q_G C_0$ integrates over the pairs to zero on independent slots. Thus~\eqref{eq:oddtruncated} gives $\Delta C_1=-Q_G C_0$ (see appendix~\ref{sec:minor-correction} for an explicit preimage). For $1\le i<p$ we have
\begin{equation*}
    \Delta Q_G C_i=-Q_G\Delta C_i=Q_G^2 C_{i-1}=0\,.
\end{equation*}
Apply~\eqref{eq:oddtruncated} at length $L+i+1$ and project a preimage of $-Q_G C_i$ to obtain $C_{i+1}$. Each of these finite systems admits a rational solution for rational input. The antifields contribute ghost number $-i$, keeping the total at $-p$. Since $Q_G C_p=0$, this completes the recursion.

To return to the orthogonal theory, set $G=1$, identify covectors with vectors and put
\begin{equation*}
    \xi_a=\chi_a\,,\qquad \bar\xi_a=\chi_{p+a}\quad(1\le a\le p)\,,
    \qquad \vartheta=\chi_{2p+1}\quad(\varepsilon=1)\,.
\end{equation*}
The antifield $u_a$ in~\eqref{eq:oddslots} belongs to $\chi_{p+a}$, and $m_{ae}$ becomes $\chi_{p+a}^T\chi_e=-m_{e,p+a}$ in the order of section~\ref{sec:kbranes}. Following the contractions gives traces and words with the signs of the restored word order. Every $b_{ia}$ meets a matter index. Thus words with antifields have positive length and empty words pair only fields. With antifields on both sides~\cite{BGtwo} a metric could instead produce an empty $u^Tu$, discarded in the relative complex.

Only a barred flavour admits a join. Reconnecting $b_{ia}$ with $\alpha_{aj}$ or $m_{ae}$ gives $x_{ij}$ or $\beta_{ie}$ even within a single word. Thus specialisation intertwines the joins without using any identity at dimension $n$. The determinant characters give excess $n$ for each paired flavour and $\vartheta$ occurs $n$ times when present. The result closes before the relative quotient.

Only $C_0$ contributes to the integral. Moving the $np$ unbarred components to the front in order takes $1+\cdots+np=np(np+1)/2$ transpositions, cancelling the sign in $C_0$. For $n=2N$ this sign is $(-1)^{pN}$. The pair integrals cancel $Z_p(n)$ and $\omega$ integrates to one when present. Thus $IC=h$, and the integral commutes with $Q$ since $nk_{\rm aux}$ is even. This proves~\eqref{eq:jetbound}. For $n_+=n_-=0$ every step stays in the BMN complex, proving~\eqref{eq:oddcomplete}.

For a nonzero homogeneous class of parity $(-1)^\varepsilon$, the reflection sign and vacuum padding~\eqref{eq:stacks} now give precisely the admissible vector numbers
\begin{equation*}
    k_{\min},\ k_{\min}+2,\ \ldots\,,\qquad
    k_{\min}\equiv\varepsilon\pmod 2\,,\qquad k_{\min}\le 2p+\varepsilon\,.
\end{equation*}
At $2J=0$ this forces $k_{\min}=\varepsilon$. At $2J=1$ in the odd sector choose a one-vector bottom $c_0$ integrating to $h$. Since $I_NQc_0=Qh=0$, equation~\eqref{eq:schouten} gives $\Delta c_1=-Qc_0$ at the same multidegree and length $L+1=|\Gamma|$. Positivity of the letter degrees forces $Qc_1=0$. Hence $k_{\min}=1$ even with derivatives.

\section{Coupled auxiliary vectors}
\label{sec:two}

With disjoint auxiliary labels each factor of $F_N$ closes separately. Coupling two vectors lets joins between factors cancel their variations. For one reflection-even singlet, all nonempty words linking two vectors are still insufficient. Its lift requires the empty contraction $m_{12}=\chi_1^T\chi_2$. We construct this lift and then test two reflection-odd examples.

\subsection{Two vectors at \texorpdfstring{$2J=1$}{2J = 1}}
\label{sec:twopf}

For an orthogonal invariant $O$ at $2J=1$ in the classical BMN sector,
$QO=0$ implies
\begin{equation}
    O=I(Z_0+Z_1)\,,\qquad D(Z_0+Z_1)=0\,,
    \label{eq:T}
\end{equation}
where $Z_i$ uses one pair of auxiliary vectors and has $i$ antifields. Specialise section~\ref{sec:oddcomplete} to colour dimension $n$, replacing the metric by $G$ and writing $\mu=\bar\xi_1\xi_1=-m_{12}$ as in~\eqref{eq:oddslots}. Our orientation gives
\begin{equation*}
 Z_0=(-1)^{n(n+1)/2}\frac{\mu^n}{n!}\,\widetilde O\,,
 \qquad \Delta Z_1=-Q_G Z_0\,.
\end{equation*}

For $n=2N$ orthogonal invariance selects reflection-even operators. At odd $n$ central inversion reverses orientation and fixes adjoint letters, so every $\mathrm{SO}(n)$ invariant is a metric contraction~\cite{Lehrer:2012}.

Equivalently $\zeta=\chi_1+i\chi_2$, $\bar\zeta=\chi_1-i\chi_2$ give $m_0=\zeta^T\bar\zeta=-2i\,m_{12}=2i\mu$. Transforming antifields dually preserves the join. Normalising $\int e^{-m_0}=1$ gives the vacuum $(-m_0)^n/n!$. We retain the real convention of section~\ref{sec:buildchain}. In either basis, projection back to weights $(n,n)$ commutes with $D$ and fixes the bottom.

The single fermion varies into a scalar commutator. Covariance makes $Q_G\widetilde O$ vanish on evaluation at every nonsingular symmetric $G$, hence at every $G$. After polarisation it vanishes on all matrices $(x_{ij})$ of rank at most $n$, since these factor through colour space. Thus $-Q_G Z_0$ is a sum of $\mu^n\det X$ times spectator pairings for $(n+1)$-minors $X$. Replace each $\mu^n\det X$ by $H_X$ of~\eqref{eq:minorprimitive} and project to the letter and metric symmetries. This gives the required $Z_1$, with $Q_G Z_1=0$ since only scalar matter remains. At $G=1$ only $Z_0$ integrates, proving~\eqref{eq:T}.

\subsection{The extra singlet of \texorpdfstring{$\mathrm{SO}(8)$}{SO(8)}}
\label{sec:so8-singlet}

At $\Phi=(3,3,3)$ and $2J=1$, trace gravitons span $140$ of the $145$ even classes. Pfaffian pairs bring the count to $144$. Ref.~\cite[section~7.3]{Miao:2026zyl} obtained these counts and identified the remaining $\mathrm{SU}(3)_R$ singlet as a triality partner. The restriction to seven colours already excludes a representative built solely from trace monotones and volume tensors with every index attached to a nonempty word~\cite[section~7.6]{Miao:2026zyl}. We derive the five extra directions from colour identities and construct a lift of the singlet using direct contractions between the two vectors.

Let $Q_f$ act by~\eqref{eq:bmnsplit} on formal traces modulo graded cyclicity and~\eqref{eq:reflection}. Metric pairings span all even cochains and reduce to trace products by following index loops. Before slot projection the pairings are independent through length eight, with all relations at length nine generated by a $9\times9$ determinant~\cite[theorem~3.4]{Lehrer:2012}. Slot projection is exact in characteristic zero. Writing $\mathcal R$ for the projected scalar relations, we claim
\begin{equation}
  0\longrightarrow H_{\rm formal}\longrightarrow H^+_4(\Phi,1)
  \xrightarrow{\ [w]\mapsto Q_f w\ }\mathcal R\longrightarrow 0\,.
  \label{eq:singlet-sequence}
\end{equation}
At lengths seven and eight there are no finite-colour identities, so both complexes have the same incoming image, contained in $\ker Q_f$. At length eight, closure in eight colours means $Q_f w\in\mathcal R$. This gives the map and identifies its kernel with formal cohomology.

For surjectivity construct a right inverse $h$ on products of scalar traces of total length nine. Each contains an odd-length trace $T_w$. Reverse $w$ by moving its first letter to the end by adjacent swaps, then repeating on the remaining prefix. For each swap $uXYv\to uYXv$ record $T_{u\psi_{XY}v}$ with antisymmetric bilinear $\psi$ given by
\begin{equation*}
 \psi_{yz}=a\,,\qquad \psi_{zx}=b\,,\qquad \psi_{xy}=c\,,\qquad
 Q_f\psi_{XY}=[X,Y]\,.
\end{equation*}
The variations telescope to $T_w-T_{\mathrm{rev}\,w}=2T_w$. Halve the sum, retain the other factors and average over cyclic origins, orientations (minus on reversal) and odd-length factors with multiplicity. This well-defined flavour-equivariant $h$ splits~\eqref{eq:singlet-sequence} on $\mathcal R$.

To count the relations before projection, pair the eighteen indices by rows of a $(2^9)$ tableau. Row symmetrisation rescales this matching and column antisymmetrisation yields a nonzero multiple of the formal determinant. Its orbit spans all relations, giving the irreducible Specht module $(2^9)$.

Twisting by sign transposes the diagram to $(9,9)$ and converts skewness within each letter to symmetry without changing whole-letter permutations. Schur--Weyl duality identifies $(9,9)$ with the $\mathrm{SL}_2$ invariants in $(\C^2)^{\otimes18}$. Symmetrising each pair gives $\mathrm{Sym}^2\C^2$, the vector of $\mathrm{SO}(3,\C)$. Symmetrising identical scalars leaves invariants of three vectors at tridegree $(3,3,3)$~\cite{GoodmanWallach,Macdonald}.

The generators are the Gram entries $g_{ij}$ and triple product $\tau$, with $\tau^2=\det g$. Every nonsingular symmetric Gram matrix occurs. Thus the entries are independent and the basis at tridegree $(3,3,3)$ consists of $\tau$ times
\begin{equation*}
 g_{11}g_{22}g_{33}\,,\quad g_{11}g_{23}^2\,,\quad
 g_{22}g_{31}^2\,,\quad g_{33}g_{12}^2\,,\quad g_{12}g_{23}g_{31}\,.
\end{equation*}
Hence $\dim\mathcal R=5$. Taking flavour transformations before weight selection, the only singlet is $\tau\det g=\tau^3$ by transitivity of $\mathrm{SL}_3$ on invertible triples of fixed determinant.

We next count the trace monotones. For $V=\C^3$, scalar and one-fermion traces of even lengths $r,\ell$ give $\mathrm{Sym}^r V$ and $S_{(\ell,1)}V$, respectively, by~\eqref{eq:trace-count}. In the latter, subtracting $\mathrm{Sym}^{\ell+1} V$ from $\mathrm{Sym}^{\ell}V\otimes V$ gives multiplicity $\#\{i:q_i>0\}-1$ at weight $q$ of size $\ell+1$. Dressing with complementary scalar traces gives $78,48,12,2$ classes at $\ell=2,4,6,8$, hence $140$ formal and $145$ finite classes.

For an independent count order trace products modulo cyclicity and signed reversal, discarding monomials fixed with negative sign. Apply the graded product rule, including the field-strength variation at length seven. At equal weights both Dynkin labels vanish, so the kernel of $E=(E_{12},E_{23})$ selects singlets. Each $E_{i,i+1}$ sends $\phi_{i+1}$ to $\phi_i$, $\psi_i$ to $-\psi_{i+1}$ and $f$ to zero. The formal ranks are
\begin{equation}
\begin{array}{c|rrr}
 2J &2&1&0\\
 L &7&8&9\\ \hline
 \dim C^{\rm formal}_L &918&936&237\\
 \operatorname{rank}Q_f &559&237&0\\
 \operatorname{rank}E &889&902&219\\
 \operatorname{rank}(E,Q_f)&905&920&219\\ \hline
 \dim\ker E &29&34&18\\
 \operatorname{rank}(Q_f|_{\ker E}) &16&18&0
\end{array}
\label{eq:formal-singlet-ranks}
\end{equation}
Subtracting the rank of $E$ from the joint rank gives the last line, hence $34-16-18=0$ formal singlet classes. Evaluating the $237$ scalar trace products on $260$ integer skew triples gives rank $232$ modulo both $1\,000\,003$ and $998\,244\,353$. Either lower bound matches the upper bound from the five relations. Only the outgoing rank changes, giving $936-559-237=140$ formal and $936-559-232=145$ finite classes.

The absence of formal singlets also follows from the width-three diagram $(3,3,3)$. All trace lengths would have to be two, but the complement $(3,2,1)$ of $(2,1)$ is absent from $\mathrm{Sym}^3(\mathrm{Sym}^2V)=S_{(6)}V\oplus S_{(4,2)}V\oplus S_{(2,2,2)}V$~\cite{Macdonald,Miao:2026zyl}. Thus the singlet in $\mathcal R$ gives the unique finite one.

Consider a product of two separately closed one-vector colour singlets. Each integral must supply eight fields without empty contractions. At length eight this forces four singleton slots in each factor, with no trace dressing. The product of four scalars with three scalars and one fermion lies in an image of $\mathrm{Sym}^4 V\otimes\mathrm{Sym}^3 V\otimes V^*$. A singlet requires $V$ in the first two factors, i.e.\ the degree-seven diagram $(3,2,2)$. Pieri gives only $(7),(6,1),(5,2),(4,3)$. Thus the exclusion of Pfaffian pairs~\cite[section~7.3]{Miao:2026zyl} covers every product of two separately closed one-vector colour singlets.

To attain the bound, multiply $I_4(\prod_i M_{A_i})$ by the integral of
\begin{equation*}
  \sum_{i=1}^4 M_{\psi_{XB_i}}\prod_{j\ne i}M_{B_j}
       -P_X\prod_{i=1}^4 M_{B_i}\,.
\end{equation*}
Crossing the odd endpoint gives $QM_\psi=-M_{Q\psi}$. The two joins of $P_X$ with $M_Y$ give $-2M_{XY}=-M_{[X,Y]}$, cancelling this variation by the relative minus sign. The self-join gives $T_X=0$. Thus the second factor closes separately. Take $(A,X,B)$ in order
\begin{equation*}
 (xxyy,x,yzzz)\,,\quad (xxyy,y,xzzz)\,,\quad
 (xxyz,x,yyzz)\,,\quad (xxyz,y,xyzz)\,.
\end{equation*}
Expand the volumes over the $8!$ signed bijections and apply $Q_f$. Removing the sign of~\eqref{eq:slotorder} and dividing by $64$ gives the minor
\begin{equation*}
\begin{array}{r}
 T_{xx}T_{xyz}T_{yy}T_{zz}\\
 T_{xy}^2 T_{xyz}T_{zz}\\
 T_{xx}T_{xyz}T_{yz}^2\\
 T_{xyz}T_{xz}^2T_{yy}
\end{array}
\quad
\begin{pmatrix}
 0&0&0&2\\
 0&0&-2&2\\
 0&6&0&2\\
 -6&0&2&1
\end{pmatrix}.
\end{equation*}
Its determinant $144$ proves independence modulo trace monotones by~\eqref{eq:singlet-sequence}, bringing the count to $140+4=144$.

We now construct a rational representative of the singlet. Following ref.~\cite[section~7.4]{Miao:2026zyl}, number the indices of $xxxyyyzzz$ from $1$ to $18$, row before column. For $|U|=9$ let $R_U$ contract by the determinant of metric pairings between $U$ and its complement, both ordered increasingly. Take
\begin{align*}
 U_1&=\{1,4,6,10,11,15,16,17,18\}\,,&
 U_2&=\{1,4,7,10,13,14,15,16,18\}\,,\\
 U_3&=\{1,2,6,8,9,10,11,12,15\}\,,&
 U_4&=\{1,4,7,9,11,12,13,17,18\}\,,\\
 U_5&=\{1,2,3,7,9,10,11,14,15\}\,.
\end{align*}
The five $R_{U_i}$ have rank five. Define
\begin{equation}
 32R=-15R_{U_1}+15R_{U_2}+60R_{U_3}+60R_{U_4}+90R_{U_5}
 \,,\qquad C_8=h(R)\,.
 \label{eq:singlet-primitive}
\end{equation}
Expansion gives $207$ nonzero trace coordinates for $R$ and $E_{12}R=E_{23}R=0$. The average $h$ gives $699$ terms for $C_8$ with common denominator seven. Direct expansion over $\Q$ (section~\OtherRef{sec:checks}{S6}) verifies $EC_8=0$ and $Q_f C_8=R$. Since $Q_f\mathcal O_8=-R$ in ref.~\cite[eq.~(7.23)]{Miao:2026zyl}, $C_8+\mathcal O_8$ is a formal singlet cycle, hence a boundary by~\eqref{eq:formal-singlet-ranks}. Thus $[C_8]=-[\mathcal O_8]$. The prescribed primitive $h(R)$ allows us to lift its variation determinant by determinant.

To separate this class, let $d_1,\ldots,d_5$ be the coefficients in a formal scalar variation, after cyclicity and signed reversal, of
\begin{equation}
 \begin{gathered}
 T_{xx}T_{xyyyz}T_{zz}\,,\quad T_{xx}T_{xyz}T_{yz}^2\,,\quad
 T_{xy}^2T_{xyz}T_{zz}\,,\\
 T_{xy}T_{xyz}T_{xz}T_{yz}\,,\quad T_{xyyyz}T_{xz}^2\,.
 \end{gathered}
 \label{eq:five-coefficients}
\end{equation}
The functional $\sigma=[2(d_1+d_2+d_3)-d_4-d_5]/192$ vanishes on the four product variations and gives $-15/8$ on $Q_f C_8$. Trace monotones have zero formal variation.

A restriction to six colours shows how many empty contractions the singlet requires. For $\mathbb J_{ij}=E_{ij}-E_{ji}$ in colour space and an odd parameter $\eta$ set
\begin{equation*}
 x=\mathbb J_{12}\,,\quad y=\mathbb J_{34}\,,\quad z=\mathbb J_{56}\,,
 \quad a=\eta\mathbb J_{12}\,,\quad b=c=f=0\,.
\end{equation*}
Every boundary vanishes here by~\eqref{eq:bmnsplit}. Only two terms survive,
\begin{equation}
 5T_{ax}T_{xx}T_{yy}T_{zz}-12T_{axxx}T_{yy}T_{zz}
   =(5\cdot16-12\cdot8)\eta=-16\eta\,.
 \label{eq:singlet-cartan}
\end{equation}
This is the negative of the value in ref.~\cite[eqs.~(7.15) and~(7.24)]{Miao:2026zyl}. Every nonempty word uses only the first six coordinates. To saturate components seven and eight of both vectors, any two-vector lift must therefore contribute at least two $m_{12}$ factors at zero antifields. This remains necessary with trace dressings. Adding trace monotones cannot evade the test, since flavour-singlet projection removes them and preserves the restriction on empty contractions.

For a direct count, contract all sixteen letter indices with two ordered volumes. If $j$ letters are internal to each, $8-2j$ cross. With fermion $a$ the multiplicities of $x,y,z,a$ are $3,2,2,1$, with two more cases by permutation. For multiplicity $d$, assigning $r,t$ letters to the respective volumes and the remainder across gives the count
\begin{equation*}
 3[u^jv^j]P_3P_2^2P_1\,,\qquad
 P_d=\sum_{\substack{r,t\ge0\\r+t\le d}}u^r v^t\,.
\end{equation*}
The counts $3,45,171,207,48$ at $j=0,\ldots,4$ include separately closed products in the last group. Allow arbitrary cancellations by taking all $474$ formal variations as columns of $A$ and the five relations $R_{U_i}$ as columns of $B$. Signed expansion and rational elimination give
\begin{equation*}
 \operatorname{rank}A=16\,,\qquad
 \operatorname{rank}B=5\,,\qquad
 \operatorname{rank}(A\ B)=17\,.
\end{equation*}
Closure at eight colours requires $Ad=Be$. The system has nullity $474+5-17=462$, but its projection to the relation space has dimension $\dim(\Img A\cap\Img B)=16+5-17=4$. Thus direct contractions give just the four known directions modulo traces.

We can realise the singlet with two auxiliary vectors. For $n=8$ put $Z_0=\mu^8\widetilde C_8/8!$. To apply~\eqref{eq:T} to~\eqref{eq:singlet-primitive}, polarise the nine metrics in $Q_G\widetilde C_8=\widetilde R$ by substituting
\begin{equation*}
 G=\tfrac12\sum_{r=1}^9 t_r
 (S_{2r-1}\otimes S_{2r}+S_{2r}\otimes S_{2r-1})
\end{equation*}
and extracting $[t_1\cdots t_9]/9!$. With $U=(u_i)$ and complement $(v_j)$, assign the pairs $(2r-1,2r)$ bijectively to the $u_i$, orienting each as $(d_i,e_i)$. Pair $u_i$ with $d_i$ and sum signed matchings of the $e_i$ to the $v_j$. This gives
\begin{equation}
 \frac{1}{2^9\,9!}\sum_{\text{assignments and orientations}}
   \left(\prod_{i=1}^9 x_{u_i d_i}\right)\det X\,,
 \qquad X_{ji}=x_{v_j e_i}\,.
 \label{eq:coupled-polarisation}
\end{equation}
Define $K_U$ by replacing $\det X$ with $H_X$ from~\eqref{eq:minorprimitive}. Since the nine spectator pairings commute with $\Delta$, for $(c_i)=(-15,15,60,60,90)$
\begin{equation*}
 Z_1=-\frac{1}{32\cdot 8!}\sum_{i=1}^5 c_i K_{U_i}\,,
 \qquad \Delta Z_1=-Q_G Z_0\,,\qquad Q_G Z_1=0\,,
\end{equation*}
after projection and restoration of slots as in section~\ref{sec:oddcomplete}. This rational lift places $[C_8]$ in $\Img_4^{(2)}$, accounting for the last of the $145$ classes.

Restricting to the upper $7\times7$ block gives $C_7$ and preserves the boundary identity for $C_8+\mathcal O_8$. This relates the additional $\mathrm{SO}(7)$ singlet of ref.~\cite{Gadde:2025yoa} to the triality multiplet~\cite[sections~7.2--7.6]{Miao:2026zyl}. Equation~\eqref{eq:singlet-cartan} still gives $-16\eta$.

Differentiate the formal lift $Z^{(8)}=Z_0+Z_1$ in $\mu$. There are no empty antifield modes, so joins create neither $\mu$ nor empty loops. Joins involving $\mu$ have $\mu$-independent coefficients. Hence $\partial_\mu$ commutes with $D$, whose rule is dimension independent here, and lowers both flavour weights by one. Thus
\begin{equation}
 Z^{(7)}=\partial_\mu Z^{(8)}\,,\qquad
 Z^{(7)}_0=\frac{\mu^7}{7!}\widetilde C_7\,,\qquad
 I_{\mathrm{pair},7} Z^{(7)}=C_7\,.
 \label{eq:seven-colours}
\end{equation}
Here $I_{\mathrm{pair},n}$ integrates in colour dimension $n$ with sign $(-1)^{n(n+1)/2}$, positive at seven and eight. Equivalently $\widehat Z^{(n)}=n!Z^{(n)}$ gives $\widehat Z^{(7)}=\partial_\mu\widehat Z^{(8)}/8$. The lift is classical. The seven-colour singlet pairs at one loop~\cite{Choi:2025bhi}.

\subsection{A one-vector obstruction with zero Cartan restriction}
\label{sec:O24three}

For $\Om$ of section~\ref{sec:level24}, the Cartan restriction vanishes, so~\eqref{eq:D1} gives no lower bound. We prove
\begin{equation}
  \Img_2^{(1)}((4,4,4),5)=0,\qquad 3\le k_{\min}(\Om)\le 11\,.
  \label{eq:O24}
\end{equation}
Equation~\eqref{eq:oddcomplete} gives the upper bound. The first correction exists, but full closure requires a singlet at five antifields. We show it is absent. Section~\OtherRef{sec:checks}{S6} identifies the integer certificates for this calculation.

Only the bottom $A$ contributes to the integral. At weight two it has two $M$ factors and any number of traces. Distributing seven letters at $\Phi=(4,4,4)$, $2J=5$ modulo graded cyclicity and reversal gives $37\,083$ monomials. The first join can cancel $QA$ precisely when $\ell QA=0$ for every $\ell$ with $\ell\Delta=0$. By~\eqref{eq:schouten} these forms are dual to the physical odd space at length eight. The two simple-factor complexes give the dimensions and outgoing ranks
\begin{equation*}
 \begin{array}{c|rrrrr}
 L&4&5&6&7&8\\ \hline
 \dim \mathcal A_2^- &1&13&255&1170&2667\\
 \operatorname{rank} Q&1&12&239&930&\text{--}
 \end{array}
\end{equation*}
The join image at length seven has dimension $37\,083-1\,170=35\,913$. Incoming $Q$-images add $239$ directions modulo joins, and $930$ of the $2\,667$ tests on $QA$ are independent. Thus
\begin{equation}
 \dim H^{-5}(U_2^{\rm bot},Q)
   =37\,083-(35\,913+239)-930=1\,.
 \label{eq:threshold-bottom-count}
\end{equation}

To construct the bottom representative, write $O_0$ as sixteen ordered products $[ABC](DE)(FG)$ of one alternating triple and two adjoint scalar products. Use
\begin{equation*}
 B(X,Y)=-\tr_4(XY)\,,\qquad E(X,Y)=\epsilon_{ijkl}X_{ij}Y_{kl}\,.
\end{equation*}
In the basis of self-dual and anti-self-dual quaternion generators divided by two, $B$ is the sum of the ideal scalar products and $E$ twice their difference. Evaluate $B_j,E_j$ on $([A,B]_{\rm gr},C),(D,E),(F,G)$ in order, using the bracket as cross product. Taking the difference of products of $(B_j\pm E_j/2)/2$ gives
\begin{equation*}
 \frac18(E_1B_2B_3+B_1E_2B_3+B_1B_2E_3)
 +\frac1{32}E_1E_2E_3\,.
\end{equation*}
Reduce the last two volumes by $\epsilon_I\epsilon_J=\det(\delta_{I_aJ_b})$ and realise each remaining $E(X,Y)$ by integrating $(-1)^{|X|+|Y|}M_XM_Y$ as in~\eqref{eq:slotorder}. The resulting expression for $A$ has $68$ terms. Substitution of all $42$ component variables checks $I_2 A=\Om$ on $516$ monomials and $I_2 QA=0$. Thus $A$ represents the nonzero bottom class.

The first three relative closure conditions are
\begin{equation}
 QA+\Delta y_1=0\,,\qquad Qy_1+\Delta y_2=0\,,\qquad
 Qy_2+\Delta y_3=0\,.
 \label{eq:three-steps}
\end{equation}
Forms $\ell_i$ on these targets annihilating relative relations, with $\ell_2\Delta=0$ and $\ell_i\Delta=-\ell_{i+1}Q$ for $i=0,1$, eliminate the unknown corrections. The necessary test $\ell_0QA=0$ descends to bottom cohomology by $Q^2=0$ and $\ell_0Q\Delta B=-\ell_0\Delta QB=\ell_1Q^2B=0$. Section~\OtherRef{app:field-equations}{S5.4} uses such a test for the cubic field strength. For $\Om$ we test all five antifield levels without locating the first failure.

Let $\mathfrak a$ be the ideal in the formal trace algebra generated by a homogeneous flavour-equivariant choice of positive-length formal single-trace cohomology representatives. For $K=K_2$ put $\overline K=K/\mathfrak a K$. A representative $T$ is closed and endpoint free, so $Q,\Delta$ pass through it with sign $(-1)^{|T|}$ and the relative relations persist. This gives a quotient complex. At fixed antifield number $i$,
\begin{equation}
 H^g(\overline K^{(i)},Q)=0\quad(g\ne-i).
 \label{eq:top-concentration}
\end{equation}
Indeed split trace generators into representatives and pairs $u,Qu$. After quotienting, the derivation $Qu\mapsto u$ divided by the number of paired factors contracts their graded symmetric algebra to constants.

Filter oriented open words by expanding $a,b,c,f$ to $zy,zx,yx,zyx$ and ordering lexicographically with $x<y<z$. The leading terms of~\eqref{eq:bmnsplit} split a decreasing block, e.g.\ $-ax$ and $zc$ in $Qf$ preserve $zyx$. Other terms lower the string. Every division into decreasing blocks occurs uniquely, with forced cuts at weak ascents and optional cuts at strict descents. The leading differential inserts an optional cut with coefficient $\pm1$. Undoing a chosen cut when present, with inverse incidence sign, contracts any string with a descent. Other cuts cancel by $Q^2=0$. The remaining sorted scalars are actual cocycles and the filtration is finite at fixed charge.

For several oriented labelled paths, the endpoint relations act only on endpoint labels and empty contractions. Impose permutations and reversals on the original complexes by exact coinvariants over $\C$. This proves~\eqref{eq:top-concentration} for any vector count without requiring reversal invariance of the filtration.

In a lift $Z=\sum_{i=0}^5 Z_i$ we have $\Delta\overline Z_5=-Q\overline Z_4$. If $[\overline Z_5]_Q$ is a join boundary, subtract $D$ of a $Q$-closed six-antifield preimage in the quotient. Remove the now $Q$-exact top by a second $D$-boundary. Each remaining highest component is $Q$-closed in degree $-5\ne-i$, so~\eqref{eq:top-concentration} removes it in turn. Lifting this primitive to $K$ would express the integral modulo boundaries as a closed sum $\sum T_\nu v_\nu$ with reflection-odd cochains $v_\nu$ that need not close separately.

Restrict to the self-dual ideal by $r_+$. A component functional $\omega$ kills incoming boundaries and satisfies $\omega r_+\Om=1$. The formal single-trace counts over all spins and flavours are
\begin{equation*}
\begin{array}{c|rrrrr}
 L&1&2&3&4&5\\ \hline
 \dim C_L^{\rm tr}&0&25&56&313&1680\\
 \operatorname{rank}(Q|_{C_L^{\rm tr}})&0&8&48&216&1464\\
 \dim H_L^{\rm tr}&0&17&0&49&0
\end{array}
\end{equation*}
Longer traces leave too few letters for an odd factor. For products of the chosen closed traces with arbitrary complementary odd cochains, a single functional $\lambda$ satisfies
\begin{equation}
   \omega r_+(Tv)=\lambda(Q(Tv))\,.
   \label{eq:trace-separator}
\end{equation}
Column counts include exact traces at relevant degrees and a redundant check on pairs of quadratic traces,
\begin{equation*}
\begin{array}{l|rrr}
 2J\text{ of }T&0&1&2\\ \hline
 \text{length two}&261&500&231\\
 \text{length four, cohomology}&0&12&19\\
 \text{length four, exact}&0&12&36\\
 \text{two length-two factors}&0&0&55
\end{array}
\end{equation*}
The $129$ integer entries of the functional give the stated identity on all $1\,126$ columns (section~\OtherRef{sec:checks}{S6}). Summing on a closed combination gives zero, contradicting $\omega r_+\Om=1$. Thus a lift requires a nonzero class in $H_5(\Delta,H_Q(\overline K))$.

The two simple raising operators acting on $O_0$ give $258$ and $306$ component terms at $(5,3,4)$ and $(4,5,3)$ respectively, both in incoming spans of rank $28$ by rational elimination. With equal flavour degrees this proves the class is a singlet. Averaging a lift over $\mathrm{SU}(3)$ therefore requires a top singlet.

Let $C_i(n)$ consist of ordered products of $M_A,P_A,R_A$ in twelve commuting scalar letters with $\#M-\#R=n$ and $\#P+2\#R=i$. Each monomial $A$ is nonempty, of odd degree in $M_A$ and even degree in $R_A$. Only $P_A$ is odd. On matter cohomology the one-vector space is $C_i(2)/\rho C_{i-1}(3)$, with
\begin{align*}
  \rho M_A&=-4P_A,\qquad \rho P_B=2R_B,\qquad
  \Delta(M_A R_C)=-4P_{AC},\\
  \Delta(M_A P_B)&=-2M_{AB},\qquad
  \Delta(P_B R_C)=2R_{BC}.
\end{align*}
Here $B$ has even degree in the displayed nonzero operations. Self-joins give traces and the two cross terms on a pair of $P$'s cancel.

At each weight write $c_i=\dim C_i(2)$ and $r_i,j_i$ for the ranks of $\rho,[\rho\ \Delta]$ into this space. Subtracting the incoming and outgoing quotient ranks $j_5-r_5,j_4-r_4$ from $c_5-r_5$ gives $h=c_5-j_5-j_4+r_4$. Integer elimination gives
\begin{equation*}
 \begin{array}{c|rrrrr}
 \Phi &444&543&642&633&552\\ \hline
 c_5 &5692&4885&3043&3731&3418\\
 j_5 &3325&2853&1766&2175&1987\\
 j_4-r_4 &2361&2026&1273&1550&1427\\
 h &6&6&4&6&4
 \end{array}
\end{equation*}
The Weyl alternant extracts the multiplicity of $\det^4$ as
\begin{equation*}
 h_{444}-2h_{543}-h_{642}+h_{633}+h_{552}=6-12-4+6+4=0\,.
\end{equation*}
Thus the required singlet is absent, proving~\eqref{eq:O24} by reflection parity. Three separately closed nonconstant factors fail the length test of section~\ref{sec:level24}, and a vacuum pair leaves one vector. A coupled three-vector lift remains open.

\subsection{How many vectors are needed for powers of the field strength?}
\label{sec:field-summary}

On one colour plane at $\Phi=(m,m,m)$ and $2J=2m$ all $m$ letters have degree three. Only $f^m$ survives, with $F=f\mathbb J$. For positive odd $m$, separate lifts give $\mu_m=k_{\min}([f^m])\le m$, improving the spin bound $4m+1$.

The derivations of section~\OtherRef{sec:fieldstrengthmin}{S5} take $f^3$ to $6ybf$, detected by~\eqref{eq:D1}. Thus $\mu_3=3$. On one vector the first two equations in~\eqref{eq:three-steps} admit a solution, but~\OtherEq{eq:cubic-dual}{S5.8} obstructs the third. For the quintic on three vectors the first join has rank $73$ on $74$ bottoms and~\OtherEq{eq:fifth-change}{S5.11} solves the first two equations with prescribed bottom. Hence $\mu_5\in\{3,5\}$ remains undecided.

Contracting two field strengths and adjoining two lifts of $f$ give, respectively,
\begin{equation}
 \mu_m\le\mu_{m+2}\le\mu_m+2\,.
 \label{eq:power-summary}
\end{equation}
Thus $m-\mu_m$ cannot decrease. Repeating a three-vector quintic lift on disjoint labels, if possible, would give $\lim_{m\to\infty,\ m\ {\rm odd}}\mu_m/m\le3/5$. Section~\OtherRef{sec:fieldstrengthmin}{S5} proves the limit formula and a necessary condition on the top antifield component.

\section{Discussion}
\label{sec:discussion}

A state can survive perturbatively well before the multiplicity in its window stabilises. The waves~\eqref{eq:brane-pair} survive even on one colour plane. Their windows reach dimensions fourteen and eight only at $N=4$, where the first-order map has rank nine on cochains and zero on cohomology (section~\OtherRef{app:pair-ranks}{S1.2}). The third-order example in section~\ref{sec:which-pair} makes the role of Cartan restriction particularly clear. Flavour and Lorentz symmetries allow a pairing, but the target is detected on the Cartan and the perturbative image vanishes there.

The oscillator correspondence fixes the grading and the leading slots. Operators of equal charge can still mix. For example, closure fixes the one-slot correction to the two-slot operator $\cX_N$ of section~\ref{sec:XN}. Its class survives for $N\ge2$ even though the window still lacks one of its 180 stable states at $N=7$. Normalised two- and three-point functions could probe this mixing~\cite{Aharony:2002nd}. Extending perturbative survival in the holomorphic twist to physical composite operators requires the quantisation assumption of section~\ref{sec:survival}. Nonperturbative protection remains open. The finite-coupling constraints of ref.~\cite[footnote~4]{Kibe:bounds} apply to multi-traces and exclude these Pfaffian invariants.

The choice of continuation in rank affects the classification of finite-rank states~\cite{Chang:2024zqi,Choi:2026faq}. For the level-24 $\mathrm{SO}(8)$ doublet~\cite{QuantumLifts}, the odd triality difference continues in the single-Pfaffian covering and its even partner is a product of two odd tensors, by~\OtherEq{eq:trial-match}{S2.8} and~\OtherEq{eq:trial-even-product}{S2.10}. Odd excess excludes such a continuation for the seven-letter $\mathrm{SO}(4)$ class. A classical lift alone also leaves the quantum question open. On restriction to seven colours the coupled $\mathrm{SO}(8)$ singlet retains its classical lift but pairs at one loop~\cite{Choi:2025bhi}.

The restriction of section~\ref{sec:gm} detects a ground slot in the linear coefficient and the family $F_N$ in the cubic coefficient. Contracting two volume tensors in $F_N$ gives a one-vector expression that closes after integration. The one-plane obstruction rules out any formally closed one-vector representative. Yet the three factors exist uniformly at all ranks and their product survives perturbatively. Failure of one continuation therefore does not establish fortuity for every prescription.

Table~\ref{tab:minima} compares the spin bound with the smallest known constructions. Appendix~\ref{sec:unitary} computes the first possible obstruction before imposing the matter symmetries. Which obstructions persist for skew letters? The single-vector result at $p=1$ in the odd sector suggests that the spin bound can be sharpened.

\begin{table}[htbp]
\centering
\begin{tabular}{@{}lccc@{}}
\toprule
Class & $p=2J$ & $2p+\varepsilon$ & $k_{\min}$ or remaining possibilities\\
\midrule
$C_8$ in $\mathrm{SO}(8)$ &1&2&2\\
$f$ in $\mathrm{SO}(2)$ &2&5&1\\
$F_N$ in $\mathrm{SO}(2N)$ &3&7&3\\
$\Om$ in $\mathrm{SO}(4)$ &5&11&$3,5,7,9$ or $11$\\
$f^3$ in $\mathrm{SO}(2)$ &6&13&3\\
$f^5$ in $\mathrm{SO}(2)$ &10&21&3 or 5\\
\bottomrule
\end{tabular}
\caption{Classical representatives and their minimum numbers of auxiliary vectors. The third column gives the uniform bound. Here $\varepsilon=0$ for $C_8$ and $\varepsilon=1$ in all other rows. The minimum for $F_N$ also holds for the nonzero trace dressings of section~\ref{sec:dressings}. Section~\OtherRef{sec:fieldstrengthmin}{S5} derives the constraints on the field-strength powers.}
\label{tab:minima}
\end{table}

In the BMN sector, does every closed one-vector integral arise from a closed family in the covering? It suffices to test weak stability at the finitely many ranks in~\eqref{eq:weak-finite}. Equation~\eqref{eq:weak-defect} bounds the discrepancy. Sections~\OtherRef{app:weak-tests}{S4.4} and~\OtherRef{app:finite-tests}{S4.5} establish weak stability in two charge ranges and in the sectors tested.

\begin{samepage}
Can three coupled vectors produce $f^5$ on one plane? The first two closure equations admit a solution, but the cubic example shows why later equations can decide the minimum. Interpreting the minimum vector count as a physical brane number would require a dynamical account of the interactions between the vectors.
\par
\end{samepage}

\acknowledgments
\addcontentsline{toc}{section}{Acknowledgments}

The work of Z.M. is supported in part by NSF grant PHY-2609419 and by the Dr.~Hyo Sang Lee Graduate Fellowship from the College of Arts and Sciences at Lehigh University. The work of Y.T. is supported by the National Natural Science Foundation of China under grant No.~12647102.

The ancillary material gives the finite-rank checks and describes the accompanying data in section~\OtherRef{sec:checks}{S6}. The level-24 triality comparison uses the trace polynomial of ref.~\cite{QuantumLifts}.

\paragraph*{AI assistance.}
The authors used several large language models (Claude Opus 5.5, Fable 5.2 and OpenAI Codex (GPT-6)) to assist with writing, editing, and checking calculations in this paper. The authors have carefully reviewed all such contributions and take full responsibility for the content, accuracy, and conclusions of the work. 

\appendix

\section{Differential and evaluation of the single-Pfaffian covering}
\label{app:tc}

\subsection{Open words and the odd translation}
\label{app:signs}

To extend the BMN calculation~\cite{Miao:2026zyl} to derivatives, take a nonconstant monomial $e=(z^+)^{k_+}(z^-)^{k_-}\theta_S$ in the algebra $A$ of section~\ref{sec:pfaffian-reps}. Since $|e|=|S|\bmod 2$ and $\Psi_e$ has opposite parity, $e\Psi_e=\Psi_e e$. Moving $e'$ past $\Psi_{e''}$ in~\eqref{eq:Q0} gives
\begin{equation}
 Q_0\Psi_e=\sum_{e'e''=\varsigma e}(-1)^{|e'|(|e''|+1)}\varsigma\,\Psi_{e'}\Psi_{e''}\,.
 \label{eq:Q0-components}
\end{equation}
Sum over ordered nonconstant factors, omitting repeated $\theta_i$ and taking $\varsigma=\pm1$ from sorting the rest. The sum is finite and preserves all five degrees. Associativity gives $Q_0^2\Psi=\Psi^2\Psi-\Psi\Psi^2=0$, and $(\Psi^2)^T=-(\Psi^T)^2=-\Psi^2$ preserves skewness. Both checks extend by the graded product rule.

In the graded dual the second coefficient functional crosses $e'$ in the tensor pairing. Thus the reduced coproduct dual to multiplication is
\begin{equation}
 \bar\Delta e^\vee=\sum_{e'e''=\varsigma e}(-1)^{|e'||e''|}\varsigma\,e'^\vee\otimes e''^\vee\,.
\end{equation}
The odd cobar inclusion $\jmath$ satisfies $d\jmath=-\jmath\star\jmath$~\cite{LodayVallette:2012}. Applying $\jmath\otimes\jmath$ to this coproduct before concatenation adds $(-1)^{|e'|}$, so $\Psi_e\mapsto-\jmath(e^\vee)$ identifies the differentials. In section~\ref{sec:faithful} reversing the odd coordinates absorbs the pairing sign, since $s(e)=(-1)^{|S|(|S|-1)/2}$ obeys $s(e)s(e')s(e'')=(-1)^{|e'||e''|}$.

Dualising adjacent multiplication in the bar resolution degree by degree computes $\mathrm{Ext}_A(\Q,\Q)$ for the augmentation at the origin. Equivalently tensor the five one-variable free resolutions over $\Q$~\cite{Priddy:1970}. For $z$ use multiplication by $z$ once (injective with cokernel $\Q$), and for $\theta$ repeat multiplication by $\theta$ indefinitely (kernel and image both $(\theta)$). In homological degree $j$ the generator has Taylor degree $j$ and internal parity $j$ times that of the coordinate. K\"unneth gives exactness and $\operatorname{Hom}_A(-,\Q)$ kills all differentials. Thus each multidegree gives one class at length equal to its total degree if both $z^\pm$ degrees are at most one, and none otherwise. Adding homological to internal parity makes $\lambda_\pm$ odd and $\phi_i$ even.

For distinct coordinates $e'<e''$ in the order $z^+,z^-,\theta_1,\theta_2,\theta_3$, the two splittings give
\begin{equation}
 Q_0\Psi_{e'e''}=[\Psi_{e'},\Psi_{e''}]_{\rm gr}\,,\qquad
 Q_0\Psi_{(z^\pm)^2}=\lambda_\pm^2\,.
\end{equation}
For example $Q_0\Psi_{(1,0);i}=[\lambda_+,\phi_i]$. Since $\theta_i^2=0$ there is no corresponding relation on $\phi_i^2$. Thus $\pi_K$ kills all variations by graded commutativity at weight two and by a higher coefficient in each splitting above weight two. Ordered primitive words lift every target monomial to a cycle, proving~\eqref{eq:Ashriek} by the dimension count.

Restore the ghost $c=\Psi_{0;\emptyset}$ and allow constant factors in~\eqref{eq:Q0-components}, denoting the extended objects by a superscript $+$. In $\mathsf T_1^+\Psi^+=\partial_{\theta_1}\Psi^+$ the left derivative removes the first index, whereas the odd coefficient action crosses $\theta_S$. Hence
\begin{equation}
 \mathsf T_1^+\Psi_{k;S}=
 \begin{cases}
 (-1)^{|S|}\Psi_{k;S\cup\{1\}},&1\notin S,\\
 0,&1\in S.
 \end{cases}
\end{equation}
This squares to zero and respects transposition. Since $Q_0^+\mathsf T_1^+\Psi^+=-\partial_{\theta_1}(\Psi^+)^2=-\mathsf T_1^+Q_0^+\Psi^+$, the full actions anticommute. For a nonconstant letter $L$, translate $Q_0^+L=Q_0L+[c,L]_{\rm gr}$ before setting $c=0$. The term $\mathsf T_1^+c=\phi_1$ leaves $\{Q_0,\mathsf T_1\}L=-[\phi_1,L]$, proving~\eqref{eq:translation} by derivation.

\subsection{The Pfaffian identity and faithfulness at one rank}

For even skew $B_s$ and $X=\sum_s t_sB_s$, the $N!/(N-k)!$ slot assignments give $[t_1\cdots t_k]\Pf(\phi_1+X)=2^{-N}\mathcal E_N(B_1,\ldots,B_k;1)$, zero for $k>N$. In $\Pf(\phi_1)Z(X)$ from~\eqref{eq:formal-Z} the cycle origins and cycle orderings cancel the logarithmic and exponential denominators as in~\eqref{eq:iota}. For each odd slot substitute $B_s=\zeta_s b_s$ with independent odd $\zeta_s$ and even skew $b_s$. Ordering the parameters from cycle to slot order cancels $\kappa(\pi)$. This tests the full multilinear identity since the entries of distinct $b_s$ are independent. Specialising to $\bar\omega_s$ and multiplying by $M_N$ proves~\eqref{eq:tc-a}. Alternatively, with sources of the slots' own parities and $h$ odd slots, moving all sources to the left gives the common sign $[t_1\cdots t_k]Z(X)=(-1)^{h(h-1)/2}\iota(B_1,\ldots,B_k;1)$.

The matrix differential $\widehat Q_0 L_{ij}=(\mathrm{ev}_N Q_0 L)_{ij}$ annihilates $\phi_1,v$ and hence acts only on marked slots and traces. Thus
\begin{equation}
 \widehat Q_0\mathcal E_N(a)=\mathcal E_N(\delta a)=2^N\Pf(\phi_1)\,\mathrm{ev}_N\bigl(\iota(\delta a)\bigr)\,.
 \label{eq:tc-b}
\end{equation}
Localisation loses no polynomial identities since $\det\phi_1$ acts injectively on each exterior coefficient over the even polynomial ring.

For faithfulness on the two supports of section~\ref{sec:threshold:covering}, specialise only $\phi_1$~\cite[appendix~C.1]{Miao:2026zyl}. Independent rescalings fix the multiplicities of all letters except $\phi_1,v$. Polarise $j$ occurrences of $L$ by extracting $[u_1\cdots u_j]$ after $L\mapsto\sum_a u_a L_a$, with commuting sources and equally graded copies. Setting all $L_a=L$ recovers $j!$ times the original. Extracting ordered exterior parameters as above now converts odd labels to even ones invertibly, since cyclic shifts, reversal and trace permutations give precisely the Koszul signs on reordering. This leaves $d'\le d$ distinct skew matrices $B_i$ used once each, including independent derivatives of $\phi_1$.

Put $\phi_1=\bigoplus_j x_j\mathbb J$ as in section~\ref{sec:threshold:restrict}, with independent nonzero $x_j$. In a complex eigenbasis only opposite eigenvalues $\alpha_\nu=\pm\mathrm i x_j$ can pair by skewness. Normalise the pairing of $\nu=(j,\pm)$ and $\bar\nu=(j,\mp)$ to one. Lowering an index gives independent skew entries $(B_i)^\nu{}_\mu=b^{(i)}_{\bar\nu\,\mu}$. For integral gap powers (negative for $v$) and $\nu_{m+1}=\nu_1$,
\begin{equation}
 \tr(\phi_1^{n_1}B_1\cdots\phi_1^{n_m}B_m)
 =\sum_{\nu_1,\ldots,\nu_m}\prod_{g=1}^m
 \alpha_{\nu_g}^{n_g}\, b^{(g)}_{\bar\nu_g\,\nu_{g+1}}\,.
\end{equation}
Assign all $d'$ gaps of a mixed product to distinct planes, choose their signs and extract the corresponding monomial in upper-triangular entries. Each labelled edge meets two index ends, with exactly two opposite ends on each plane. Any contraction giving this monomial must join those ends, recovering the cycles up to orientation. For $m\ge3$ the neighbours of each edge are distinct, so orientation fixes every signed direction. The Laurent powers then determine the $n_g$ up to reversal~\eqref{eq:reflection}.

For $m=1$ the two directions give $\alpha^{n_1}(1-(-1)^{n_1})$ up to sign, detecting exactly the permitted odd powers. For $m=2$ exchanging planes negates both eigenvalues and reverses both skew entries, giving
$\alpha^{n_1}\beta^{n_2}+(-1)^{n_1+n_2}\alpha^{n_2}\beta^{n_1}$
up to sign. Exchanging powers implements reversal, and equal powers add.

Pure factors $\tr\phi_1^m=2\mathrm i^m\sum_j x_j^m$ have even nonzero exponents by reversal and positive pure-slot excess. At $N\ge d+r$, select $r$ unused planes $y_b$. Up to scaling and constants over the remaining variables, the $r$ factors are power sums with Jacobian $(\prod_a m_a)\det(y_b^{m_a-1})$. Distinct exponents give distinct permutation monomials, hence algebraic independence in characteristic zero. In each extracted coefficient the pure products therefore separate first, leaving the mixed Laurent coefficients just distinguished. For $d'=0$ extract the constant entry monomial, and for $r=0$ omit the power sums.

Finally the first fundamental theorem~\cite{LehrerZhangSO} gives spanning by metrics and volumes at every rank. Skew projection of index pairs and graded symmetrisation of repeated letters preserve spanning. Odd parity leaves one volume after reducing pairs, hence open paths and traces as in~\eqref{eq:rank-evaluation}~\cite{Miao:2026zyl}. By~\eqref{eq:tc-b}, faithfulness on variations now identifies closure with $\iota(\delta a)=0$. If $\mathcal E_N(a)=\widehat Q_0w$, lift $w=\mathcal E_N(b)$ by spanning. Faithfulness at the original degree gives $\iota(a-\delta b)=0$, proving~\eqref{eq:MTbound} without a preceding-degree bound.

\subsection{Stabilisation of cochain dimensions by branching}
\label{app:branching}

Fix excess $k\ge0$ and the multiset $\mathcal M$ of $m\le B$ letters other than $\phi_1$. Exactly $k-t_1$ letters lack $\theta_1$, so $0\le k-t_1\le m$. For $N\ge m$ increasing rank only adds ground scalars. With $V=\C^{2N}$ the odd dimension is the orthogonal determinant multiplicity in
\begin{equation}
 \mathrm{Sym}^{N+k-m}(\Lambda^2V)\otimes R_{\mathcal M}\,,
 \label{eq:cochains}
\end{equation}
where $R_{\mathcal M}$ tensors the symmetric or exterior powers of $\Lambda^2V$ for each even or odd species respectively, of order its multiplicity. Each polynomial summand $S_\lambda V$ contributes once precisely for
\begin{equation}
 \lambda=(1^{2N})+2\gamma,\qquad \gamma\vdash k,\quad \ell(\gamma)\le2N .
\end{equation}
Indeed tensoring by the self-dual orthogonal determinant adds a box to each of $2N$ rows including zeros, and the singlet criterion requires even resulting rows~\cite{GoodmanWallach,Lewis-Brown:2018dje}. Thus every original row is positive and odd, giving $(3,1^{2N-1})$ for $k=1$.

The first factor in~\eqref{eq:cochains} contains once each $\mu$ of size $2(N+k-m)$ with even columns~\cite{Macdonald}. The multiplicities $a_\nu$ of $\nu\vdash2m$ in $R_{\mathcal M}$ are stable since $2m\le2N$. Transposing Littlewood--Richardson coefficients gives the count
\begin{equation}
 \sum_{\lambda,\mu,\nu}a_\nu c^\lambda_{\mu\nu}
 =\sum_{\lambda,\mu,\nu}a_\nu c^{\lambda'}_{\mu'\nu'} .
\end{equation}
For $\mu'\subseteq\lambda'$ write $h=\gamma'_1$ (zero for $k=0$). Then
\begin{equation}
 \lambda'=(2N,h,h,\gamma'_2,\gamma'_2,\ldots),\qquad \mu'=(2N-e,\vartheta).
 \label{eq:shapes}
\end{equation}
The skew shape has $2m$ boxes, $e$ in row one. Thus $0\le e\le2m$ is even and $\vartheta$ partitions $2k-2m+e$ into even parts. For $2N-e\ge h$ the first skew row is isolated. Moving it right preserves weak row and strict column inequalities and the right-to-left, top-to-bottom word of each filling of content $\nu'$. The prefix inequalities $\#i\ge\#(i+1)$ are unchanged. Equivalently the skew Schur function factors as $h_e$ times the fixed lower skew function.

If $N\ge m+\lfloor k/2\rfloor$, then $2N-e\ge2\lfloor k/2\rfloor$. Failure of separation requires odd $k$, $h=k$ and $e=2m$. All skew boxes would then lie in row one, forcing $\vartheta=(k,k)$ contrary to evenness. Nor can a new $\gamma$ first fit at the next rank, since $2N\ge2m+k-1$ would force $m=0$, $k=2N+1$, $\gamma=(1^k)$ with the same contradiction. For $m=0$ odd $k$ is excluded altogether by even columns. Summing over $\mathcal M$ gives stability for
\begin{equation}
 N\ge B+\lfloor k/2\rfloor,
\end{equation}
yielding~\eqref{eq:stab} by section~\ref{sec:threshold:restrict}.

\section{The homology needed for the spin bound}
\label{sec:unitary}

We prove~\eqref{eq:oddtruncated} for the one-sided join~\eqref{eq:oddslots}, with $p\ge1$ auxiliary pairs, $s\ge0$ slots per side and colour dimension $n\ge1$ (including odd $n$ in section~\ref{sec:twopf}). Only barred flavours have antifields. For column width at most $p$ we use the one-sided polynomial homotopy of refs.~\cite{LLCbranes,BGtwo}, which works in every positive degree. We then use the determinantal resolution to locate the first possible obstruction for wider diagrams. We work over $\C$ throughout.

\subsection{Integration and the determinant character}

Let $U,V$ label rows and columns, $E,F$ the barred and unbarred flavours of dimension $p$, and $S=\operatorname{Sym}(U\otimes V)$. In the algebra on $x\,;\,m,b\,;\,\alpha,\beta$,
\[
 S\otimes\operatorname{Sym}\bigl((E\otimes F)\oplus(U\otimes E^*)\bigr)
 \otimes\Lambda\bigl((E\otimes V)\oplus(U\otimes F)\bigr),
\]
take the $\det^n E\otimes\det^n F$ component $W$, fixing flavour volumes. The join contracts dual indices equivariantly for all four groups and lowers $\deg b$ by one. Flavour rescaling gives
\[
 \deg m+\deg\alpha-\deg b=np=\deg m+\deg\beta,\qquad
 s=\deg x+\deg\alpha=\deg x+\deg b+\deg\beta .
\]
Thus each label degree is finite and the chain modules are $S$-free since $x$ is flavour neutral.

Evaluation $x_{ij}=R_iS_j$ ranges over matrices of rank at most $n$. Its image ring is $A=S/I_{n+1}$, where $I_{n+1}$ is generated by the $(n+1)$-minors. Indeed, Cauchy decomposition~\cite{Macdonald} gives one copy of $\mathbb S_\lambda U\otimes\mathbb S_\lambda V$ per fitting partition. Its highest vector is the product of leading minors of sizes $\lambda'_j$ (column lengths). For height $\ell(\lambda)>n$ it belongs to $I_{n+1}$ by Laplace expansion. Otherwise it survives on a diagonal matrix with $\min(n,\dim U,\dim V)$ ones. Equivariance tests the entire summand.

At $\deg b=0$ the pair integral reduces dual volume tensors to determinants of deltas. Extended by zero in positive degree it gives an $S$-linear chain map $I:W\to A[0]$, since each $\partial_{\bar\xi}\partial_u$ integrates to zero. In the interlaced order of section~\ref{sec:buildchain}, each colour in $\exp(\sum T_{ab}m_{ab})$ contributes $\det T$ by signed matching. Hence~\cite{LLCbranes,BGtwo}
\[
 I((\det m)^n)=(\det\partial_T)^n(\det T)^n
 =Z_p(n)=\prod_{a=0}^{p-1}\frac{(n+a)!}{a!}.
\]
Indeed covariance makes $(\det\partial_T)(\det T)^r$ a multiple of $(\det T)^{r-1}$. At $T=1$ each cycle of the differentiating permutation must hit one common factor. The signs cancel, giving the multiplier $\sum_{\sigma\in\mathfrak S_p} r^{c(\sigma)}=r(r+1)\cdots(r+p-1)$, since the last symbol starts a cycle or follows an earlier symbol. Iterate from $r=n$ to $1$. Multiplying the normalised vacuum by polynomials in $x$ proves $H_0(I)$ surjective.

\subsection{A contraction for the narrow diagrams}

Polarise both sets of $s$ labels. Tensoring over the two symmetric groups with $U^{\otimes s},V^{\otimes s}$ recovers the polynomial functors exactly by semisimplicity~\cite{GoodmanWallach}. Fix a column type $\lambda$ of width $\lambda_1\le p$.

Localise at $\det m$ and divide by $(\det m)^n$. Under $(g,h)$ the arrays transform as $(gmh^T,g\alpha,bg^{-1},\beta h^T)$. Setting $h^T=m^{-1}$ leaves $m=1$ and $\eta=\beta m^{-1}$. The residual $\mathrm{GL}(E)$ pairs $\alpha$ with $b,\eta$. Its first fundamental theorem~\cite{GoodmanWallach} and exterior projection give spanning products of
\[
 x_{ij},\qquad y_{ij}=\eta_i\alpha_j,\qquad h_{ij}=b_i\alpha_j.
\]
A permutation $\sigma$ matches rows $i$ to columns $\sigma(i)$. Mark rows $X,Y,H$ respectively and put $\mathcal B=Y\cup H$. In row order only $h$ is odd, giving incidence sign $\epsilon_i=(-1)^{n_i}$ with $n_i=\#\{j\in H:j<i\}$.

Split $\Delta=\Delta_x+\Delta_m$ by whether the join differentiates $\alpha$ or $m$. The former fixes $|Y|=\deg\beta$, the latter raises it by one. Indeed $\partial_b$ leaves this degree unchanged and differentiation of the determinant and inverse gives, with left odd derivatives,
\[
 (\det m)^{-n}\sum_e\beta_{ie}\partial_{m_{ae}}
 \bigl((\det m)^n f(x,b,\eta,\alpha)\bigr)
 =n\eta_{ia} f-\sum_{j,c}\eta_{ic}\eta_{ja}\partial_{\eta_{jc}}f .
\]

On free marked permutations the part $\Delta_x^{(i)}$ removing $b$ at $i\in H$ changes $h$ to $x$ and right-multiplies $\sigma$ by
\[
 \epsilon_i(p-J_i^{\mathcal B\setminus\{i\}}),\qquad J_i^D=\sum_{j\in D}(ij).
\]
Hitting the same $\alpha$ closes a loop of weight $p$. Hitting another swaps columns with sign $-\epsilon_i$. For $j>i$, moving $\alpha_i$ into the vacancy cancels the signs of crossing intermediate odd factors (including $\eta_j$ if present), leaving the crossing of $h_i$. For $j<i$ the exponent $n_j+\mathbf1_{j\in Y}+\#\{k\in H:j<k<i\}$ differs from $n_i$ by one modulo two.

For each marking, the left column action is regular, with commuting right action of dual type $\lambda^*=\lambda$. Order $D$ first, then $i$. Branching removes boxes, so the Jucys--Murphy eigenvalue of $J_i^D$, the column minus row of the box containing $i$~\cite[theorem~5.8]{VershikOkounkov}, is at most $\lambda_1-1<p$. This is the only width constraint. For $p=1,s=2$, $\Delta_x^{(1)}(h_{11}h_{22})=x_{11}h_{22}-x_{12}h_{21}$ illustrates how $1-(12)$ acts by two on $(1,1)$ and zero on $(2)$.

For $i\in X$ insert $h$ in place of $x$ with right factor $\epsilon_i(p-J_i^{\mathcal B})^{-1}$, using the marks before insertion. Sum over $i$ and divide by $s-|Y|$ to obtain $S_x$, zero on all-$y$ terms. To verify this choice change basis by right multiplication with
\[
 G_{\mathcal B}=\sum_{\sigma\in\mathfrak S_{\mathcal B}}
 \mathrm{sgn}(\sigma)p^{c(\sigma)}\sigma
 =G_D(p-J_i^D),\qquad D=\mathcal B\setminus\{i\}.
\]
Inserting $i$ as a fixed point contributes $p$, otherwise a negative transposition. This proves the factorisation and invertibility by induction from $G_\varnothing=1$. Since $J_i^D$ commutes with permutations of $D$, removal followed by $G_D$ gives $\epsilon_i\sigma G_\mathcal B$. The transformed operations are signed deletion and insertion. Distinct rows cancel in the anticommutator, each row outside $Y$ contributing once. Thus $\Delta_xS_x+S_x\Delta_x=1-\pi_Y$, where $\pi_Y$ retains all-$y$ terms including the empty product.

Neither localisation nor freeness of the permutation expressions is needed for the resulting operator. Row degrees in $x,\beta,b$ distinguish marks. Let $e_i=\sum_{a,j}b_{ia}\alpha_{aj}\partial_{x_{ij}}$. It inserts $h$ with sign $\epsilon_i$, so on the new row $e_i\Delta_x^{(i)}$ acts by $p-J_i^\mathcal B$ with the old $\mathcal B$. Interpolate $q(t)=1/t$ on $1,\ldots,p+s-1$ for $s>0$. These include all eigenvalues in the narrow types. Diagonalisability gives, for $|Y|<s$,
\[
 S_x=(s-|Y|)^{-1}\sum_{i\in X} q(e_i\Delta_x^{(i)})e_i .
\]
This polynomial formula realises the insertion on every spanning expression, preserves flavour character and commutes with column permutations. Hence it respects all relations, without requiring individual assignment transpositions to do so. The homotopy descends since $\det m$ acts injectively on the free exterior module over the even variables.

In a $\Delta$-cycle, the lowest $|Y|$ part $w$ is $\Delta_x$-closed. Unless $|Y|=s$, subtracting $\Delta S_x w$ removes it and affects only larger $|Y|$. In positive degree a mark $h$ is required, so iteration leaves nothing. In degree zero the remainder has neither $x$ nor $b$. Exterior Cauchy pairs $\lambda$ on $V$ with $\lambda'$ on $E$. To reach $\det^n E$, $m$ must have the rotated complement of $\lambda'$ in $(n^p)$, by duality and determinant twist. This requires $\ell(\lambda)\le n$. Symmetric Cauchy gives the same complement on $F$, forcing row type $\lambda$ on $\beta$. Each pairing occurs once, bounding the multiplicities by those in $A$. Surjectivity now proves injectivity.

\subsection{The homology of wider diagrams}

The cone $C=\operatorname{Cone}(I)$ has $A$ in degree zero, $W_{i-1}$ in degree $i>0$ and maps $-\Delta$ followed by $I$. Thus $H_0(C)=0$, $H_1(C)=\ker H_0(I)$ and $H_{i+1}(C)=H_i(W)$ for $i>0$. Only widths $>p$ remain. Reduce modulo $(x_{ij})$ by the Koszul resolution of $\mathbf k=S/(x_{ij})$, with terms $S\otimes\Lambda^a(U\otimes V)$ and signed deletion multiplying by the corresponding $x_{ij}$. Taking cone homology first gives
\[
 E^2_{a,b}=\operatorname{Tor}^S_a(H_b(C),\mathbf k)
 \Longrightarrow H_{a+b}(C\otimes_S^{\mathbf L}\mathbf k).
\]
This first-quadrant calculation is finite in each internal degree (Koszul generators have degree one). Littlewood--Richardson only adds boxes to column types, so the abutment still has width $>p$. All width projections are on $\mathrm{GL}(V)$-representations degree by degree, not on free $S$-modules.

Alternatively, in the cone exact sequence $\operatorname{Tor}^S_i(A,\mathbf k)\to H_i(C\otimes_S^{\mathbf L}\mathbf k)$ is flanked by $H_i$ and $H_{i-1}$ of $W\otimes_S\mathbf k$ because $W$ is bounded below and termwise free. At $x=0$ only $\alpha$ carries columns, of width at most $p$ by exterior Cauchy. Thus the displayed map identifies the abutment with the width-$>p$ part of $\operatorname{Tor}^S_i(A,\mathbf k)$.

Apply the characteristic-zero resolution of Lascoux~\cite{Lascoux:1978} to the generic rectangular matrix before any matter projection. For $\rho\vdash i>0$ let $r$ be its Durfee square side and insert $n$ rows of length $r$ after row $r$ to form $T_n(\rho)$. In Roberts' notation~\cite[section~II, pp.~357--358]{Roberts:1981} take minor size $n+1$, spaces $U,V^*$ and initial partition $\rho'$. Adding $n$ boxes to its first $r$ rows and transposing gives $T_n(\rho)$. The dual formula on p.~358 replaces those additions by $n$ rows of length $r$, giving $T_n(\rho')$ on $V$. Minimality kills the differentials at $x=0$, hence
\[
 \operatorname{Tor}^S_i(A,\mathbf k)=
 \bigoplus_{\rho\vdash i}\mathbb S_{T_n(\rho)}U\otimes\mathbb S_{T_n(\rho')}V
 \quad\text{in degrees } i+nr .
\]
Keep only $\ell(\rho)\le\dim U-n$, $\rho_1\le\dim V-n$ (no terms if $A=S$). At $i=1$ both factors are columns of height $n+1$. For $\rho=(3,2)$ the shapes are $(3,2^{n+1})$ and $(2^{n+2},1)$. The column width $T_n(\rho')_1=\ell(\rho)\le i$ and degree zero is trivial. Thus the abutment vanishes through $p$.

If $b\le p$ were the first nonzero cone homology degree, its least internal degree would survive in $E^2_{0,b}=H_b(C)/(x_{ij})H_b(C)$. No differential leaves column zero, and sources $(r,b-r+1)$ of incoming $d_r$ vanish. This contradicts the abutment. Undoing the cone shift proves~\eqref{eq:oddtruncated}.

To see where exactness can first fail before projection, consider total degree $p+1$. In this degree only $E^2_{0,p+1}$ contributes and survives. Only $\rho=(1^{p+1})$ has height $>p$, so
\[
 H_p(W)/(x_{ij})H_p(W)
 \simeq\Lambda^{n+p+1}U\otimes\mathbb S_{(p+1,1^n)}V .
\]
Induction on internal degree gives vanishing below $s=n+p+1$. There the alternating row type and choice of the $p$ entries right of the hook corner give multilinear dimension $\binom{n+p}{p}$. For $n=1,p=2$ this gives three at $s=4$. This proves sharpness for unrestricted slots, including $n=2N$, but leaves the optimal matter bound open. For even $n,p$ the first $s$ is odd, whereas $s=2(L+i)$ for matter. Even an admissible class must survive projection and arise from varying the preceding correction.

\subsection{An explicit first correction}
\label{sec:minor-correction}

For one pair~\cite{LLCbranes}, expand the polarised first variation in $(n+1)$-minors times spectator pairings, which commute with $\Delta$. Relabel one minor $X=(x_{ij})_{1\le i,j\le n+1}$ and put $\mu=m_{11}$. On these rows $\Delta=\sum_i\partial_{b_i}L_i$ with
\[
 L_i=\sum_j x_{ij}\partial_{\alpha_j}+\beta_i\partial_\mu,\qquad
 \gamma_i=\sum_j(X^{-1})_{ji}\alpha_j,\qquad \tau=\sum_i\gamma_i\beta_i .
\]
Initially invert $X$. Since $L_i\gamma_j=\delta_{ij}$ and $L_i\mu=L_i\tau=\beta_i$, applying $\Delta$ to $\sum_i b_i\gamma_i P(\mu,\tau)$ gives $(n+1)P-\tau(\partial_\mu+\partial_\tau)P$. For $P=\sum_{a=0}^n\mu^{n-a}\tau^a$ each $a>0$ coefficient is $(n+1-a)-(n-a+1)=0$. Thus
\begin{equation}
 H_X=\frac{\det X}{n+1}\sum_i b_i\gamma_i
       \sum_{a=0}^n\mu^{n-a}\tau^a,\qquad
 \Delta H_X=\mu^n\det X .
 \label{eq:minorprimitive}
\end{equation}
In $\prod_b\gamma_{i_b}$ the coefficient of ordered $\prod_a\alpha_{j_a}$ is the inverse minor $\det((X^{-1})_{j_a i_b})$. By Jacobi it is a signed complementary minor divided by one $\det X$, cancelled above. The missing rows occur once in $b,\beta$ and columns once in $\alpha$. This proves multilinearity and validity at singular $X$.

Restore spectators, the negative vacuum factor of~\eqref{eq:ladder} and the slot projection of section~\ref{sec:buildchain}, including graded averages for repetitions. For example take $n=2N$, $s=n+2$, distinct letters, and $P$ skewing consecutive lower pairs, alternating the first $n$ upper slots for $\vartheta$ and symmetrising the last two for $G$. Then
\[
 \Delta\!\left[-\frac{(-1)^N}{n!}P(H_X x_{ss})\right]
 =-\frac{(-1)^N}{n!}\mu^nP(\det X\,x_{ss}).
\]
The first $n$ slots already have the required symmetries. Of the four final pair assignments only the unswapped one contains $(1\ n+1)$ fixing $s$, with averaged coefficient $-1/4$. Thus the formal relation is nonzero. One pair (three vectors with the orientation) solves the first equation at any length and the whole recursion at $p=1$.

For $p>1$ project to the common character by averaging the two unitary flavour groups against its inverse. This projection $\mathcal P$ commutes with $\Delta$ and preserves the interlaced integral. In $m$ alone the character occurs once, so $\mathcal P(\prod_a m_{aa}^n)=(n!)^p(\det m)^n/Z_p(n)$ by integration. The extra factors have neither antifields nor barred flavour one. Hence
\[
 \Delta\!\left[\frac{1}{(n!)^p}\mathcal P
       \left(H_X\prod_{a=2}^p m_{aa}^n\right)\right]
   =\frac{(\det m)^n}{Z_p(n)}\det X .
\]
The sign of~\eqref{eq:ladder} and orientation of $C_0$ now give $C_1$ in the same complex as all later corrections.

\clearpage
\phantomsection
\addcontentsline{toc}{section}{References}

\bibliographystyle{JHEP}
\bibliography{references}

\providecommand{\href}[2]{#2}\begingroup\raggedright\begin{thebibliography}{1}

\bibitem{Miao:2026zyl}
Z.~Miao and Y.~Tang, \emph{{The Pfaffian sector of $\mathrm{SO}(2N)$ BPS
  cohomology: brane excitations, triality and fortuity}},
  \href{https://arxiv.org/abs/2611.23173}{{\ttfamily 2611.23173}}.

\bibitem{QuantumLifts}
B.~Li, \emph{{Fortuitous Q-cohomology and quantum lifting: computational
  results}}.
\newblock
  {\href{https://github.com/lbotao399-stack/quantum-lifts-results/blob/d4608bf0270b7692dff90f154241ac44db9538f0/algorithms/perturbative_cartan_targets.md}{All-order
  Cartan argument} and
  \href{https://github.com/lbotao399-stack/quantum-lifts-results/tree/d4608bf0270b7692dff90f154241ac44db9538f0/algorithms/dual_singlets_20261118/so8_level24}{level-24
  trace calculation}, GitHub, commit \texttt{d4608bf} (2026)}.

\bibitem{Li:2026eub}
B.~Li, K.~Liu and C.-M.~Chang, \emph{{Holomorphic Feynman diagrams in four
  dimensions and the quantum BPS ring}},
  \href{https://arxiv.org/abs/2611.24160v2}{{\ttfamily 2611.24160}}
  (version~2), with
  \href{https://github.com/lbotao399-stack/All-loop-holomorphic-kernels/tree/dce551d92bb68944579064e256fbc07a797deca6}{source
  and calculations}, commit \texttt{dce551d}.

\bibitem{Aslaksen:1995}
H.~Aslaksen, E.-C.~Tan and C.-B.~Zhu, \emph{{Invariant theory of special
  orthogonal groups}},
  \href{https://doi.org/10.2140/pjm.1995.168.207}{\emph{Pacific J. Math.}
  {\bfseries 168} (1995) 207}.

\bibitem{LehrerZhangSO}
G.I.~Lehrer and R.~Zhang, \emph{Invariants of the special orthogonal group and
  an enhanced {Brauer} category},
  \href{https://doi.org/10.4171/LEM/63-1/2-6}{\emph{Enseign. Math.} {\bfseries
  63} (2017) 181} [\href{https://arxiv.org/abs/1612.03998}{{\ttfamily
  1612.03998}}].

\bibitem{VershikOkounkov}
A.M.~Vershik and {A.Yu.~Okounkov}, \emph{{A new approach to the representation
  theory of the symmetric groups. II}},
  \href{https://doi.org/10.1007/s10958-005-0421-7}{\emph{J. Math. Sci.}
  {\bfseries 131} (2005) 5471}
  [\href{https://arxiv.org/abs/math/0503040}{{\ttfamily math/0503040}}].

\end{thebibliography}\endgroup

\end{document}